\documentclass[twocolumn]{aastex701}

\usepackage{bm}
\usepackage{amsmath}
\usepackage{pifont}
\usepackage{bbm}

\usepackage{xcolor}
\definecolor{ratecolor}{HTML}{75AECA}    
\definecolor{mucolor}{HTML}{1F78B4}
\definecolor{logsigcolor}{HTML}{33A02C}
\definecolor{kappacolor}{HTML}{E31A1C}

\newcommand{\Rgp}{\bm{\mathfrak{R}}}
\newcommand{\ugp}{\bm{\mathfrak{u}}}
\newcommand{\ogp}{\bm{\mathfrak{o}}}

\newcommand{\Kgp}{\bm{\mathfrak{K}}}
\newcommand{\Rgpnb}{{\mathfrak{R}}}
\newcommand{\ugpnb}{{\mathfrak{u}}}
\newcommand{\ogpnb}{{\mathfrak{o}}}
\newcommand{\Kgpnb}{{\mathfrak{K}}}

\makeatletter
\@booleanfalse\force@deferlist@sw
\makeatother

\graphicspath{{./}{figures/}}

\newcommand{\MuChiTwentyMedian}{0.05}
\newcommand{\MuChiTwentyLowerError}{0.03}
\newcommand{\MuChiTwentyUpperError}{0.03}
\newcommand{\MuChiSixtyMedian}{0.02}
\newcommand{\MuChiSixtyLowerError}{0.03}
\newcommand{\MuChiSixtyUpperError}{0.03}
\newcommand{\MuChiProbPositiveSlope}{90}
\newcommand{\SigChiSixtyUpperLim}{0.069}
\newcommand{\SigChiTwentyUpperLim}{0.067}
\newcommand{\SigChiThirtyLowerLimLocation}{25}
\newcommand{\SigChiThirtyLowerLim}{0.20}

\newcommand{\ClusterTOneMeanM}{2.8}
\newcommand{\ClusterTOneMeanQ}{0.89}
\newcommand{\ClusterTOneWidthLogM}{0.29}
\newcommand{\ClusterTOneWidthQ}{0.24}
\newcommand{\ClusterTOneCorrelation}{0.15}

\newcommand{\ClusterTTwoMeanM}{17.2}
\newcommand{\ClusterTTwoMeanQ}{0.90}
\newcommand{\ClusterTTwoWidthLogM}{0.21}
\newcommand{\ClusterTTwoWidthQ}{0.24}
\newcommand{\ClusterTTwoCorrelation}{-0.21}

\newcommand{\ClusterTThreeMeanM}{60.1}
\newcommand{\ClusterTThreeMeanQ}{0.96}
\newcommand{\ClusterTThreeWidthLogM}{0.17}
\newcommand{\ClusterTThreeWidthQ}{0.18}
\newcommand{\ClusterTThreeCorrelation}{0.24}

\newcommand{\ClusterMOneMeanM}{7.5}
\newcommand{\ClusterMOneMeanQ}{0.20}
\newcommand{\ClusterMOneWidthLogM}{0.32}
\newcommand{\ClusterMOneWidthQ}{0.18}
\newcommand{\ClusterMOneCorrelation}{-0.20}

\newcommand{\ClusterMTwoMeanM}{31.1}
\newcommand{\ClusterMTwoMeanQ}{0.39}
\newcommand{\ClusterMTwoWidthLogM}{0.18}
\newcommand{\ClusterMTwoWidthQ}{0.17}
\newcommand{\ClusterMTwoCorrelation}{0.09}

\newcommand{\ClusterMThreeMeanM}{91.2}
\newcommand{\ClusterMThreeMeanQ}{0.58}
\newcommand{\ClusterMThreeWidthLogM}{0.16}
\newcommand{\ClusterMThreeWidthQ}{0.13}
\newcommand{\ClusterMThreeCorrelation}{0.07}

\newcommand{\ClusterTOneMeanMMedian}{0.014}
\newcommand{\ClusterTOneMeanMLowError}{0.055}
\newcommand{\ClusterTOneMeanMHighError}{0.050}

\newcommand{\ClusterTOneSigmaUpperLimit}{0.15}

\newcommand{\ClusterTTwoMeanMMedian}{0.029}
\newcommand{\ClusterTTwoMeanMLowError}{0.018}
\newcommand{\ClusterTTwoMeanMHighError}{0.021}

\newcommand{\ClusterTTwoSigmaUpperLimit}{0.06}

\newcommand{\ClusterTThreeMeanMMedian}{0.013}
\newcommand{\ClusterTThreeMeanMLowError}{0.020}
\newcommand{\ClusterTThreeMeanMHighError}{0.020}

\newcommand{\ClusterTThreeSigmaUpperLimit}{0.06}

\newcommand{\ClusterMOneMeanMMedian}{-0.007}
\newcommand{\ClusterMOneMeanMLowError}{0.087}
\newcommand{\ClusterMOneMeanMHighError}{0.056}

\newcommand{\ClusterMOneSigmaUpperLimit}{0.15}

\newcommand{\ClusterMTwoMeanMMedian}{0.018}
\newcommand{\ClusterMTwoMeanMLowError}{0.065}
\newcommand{\ClusterMTwoMeanMHighError}{0.065}

\newcommand{\ClusterMTwoSigMMedian}{0.22}
\newcommand{\ClusterMTwoSigMLowError}{0.11}
\newcommand{\ClusterMTwoSigMHighError}{0.30}

\newcommand{\ClusterMThreeMeanMMedian}{0.012}
\newcommand{\ClusterMThreeMeanMLowError}{0.078}
\newcommand{\ClusterMThreeMeanMHighError}{0.063}

\newcommand{\ClusterMThreeSigMMedian}{0.23}
\newcommand{\ClusterMThreeSigMLowError}{0.15}
\newcommand{\ClusterMThreeSigMHighError}{0.49}

\newcommand{\ClusterTOneEventAName}{GW170817}
\newcommand{\ClusterTOneEventAProb}{0.99}
\newcommand{\ClusterTOneEventBName}{GW190425\_081805}
\newcommand{\ClusterTOneEventBProb}{0.87}

\newcommand{\ClusterMOneEventAName}{GW190426\_152155}
\newcommand{\ClusterMOneEventAProb}{0.94}
\newcommand{\ClusterMOneEventBName}{GW190917\_114630}
\newcommand{\ClusterMOneEventBProb}{0.97}
\newcommand{\ClusterMOneEventCName}{GW200105\_162426}
\newcommand{\ClusterMOneEventCProb}{0.99}
\newcommand{\ClusterMOneEventDName}{GW200115\_042309}
\newcommand{\ClusterMOneEventDProb}{0.95}
\newcommand{\ClusterMOneEventEName}{GW230529\_181500}
\newcommand{\ClusterMOneEventEProb}{0.79}

\newcommand{\ClusterMTwoEventAName}{GW190412\_053044}
\newcommand{\ClusterMTwoEventAProb}{0.94}
\newcommand{\ClusterMTwoEventBName}{GW190512\_180714}
\newcommand{\ClusterMTwoEventBProb}{0.56}
\newcommand{\ClusterMTwoEventCName}{GW190828\_065509}
\newcommand{\ClusterMTwoEventCProb}{0.74}
\newcommand{\ClusterMTwoEventDName}{GW231114\_043211}
\newcommand{\ClusterMTwoEventDProb}{0.80}
\newcommand{\ClusterMTwoEventEName}{GW231118\_005626}
\newcommand{\ClusterMTwoEventEProb}{0.63}
\newcommand{\ClusterMTwoEventFName}{GW240507\_041632}
\newcommand{\ClusterMTwoEventFProb}{0.62}
\newcommand{\ClusterMTwoEventGName}{GW240527\_230910}
\newcommand{\ClusterMTwoEventGProb}{0.83}
\newcommand{\ClusterMTwoEventHName}{GW240920\_073424}
\newcommand{\ClusterMTwoEventHProb}{0.63}
\newcommand{\ClusterMTwoEventIName}{GW240921\_201835}
\newcommand{\ClusterMTwoEventIProb}{0.68}
\newcommand{\ClusterMTwoEventJName}{GW240930\_035959}
\newcommand{\ClusterMTwoEventJProb}{0.90}
\newcommand{\ClusterMTwoEventKName}{GW241011\_233834}
\newcommand{\ClusterMTwoEventKProb}{1.00}
\newcommand{\ClusterMTwoEventLName}{GW241110\_124123}
\newcommand{\ClusterMTwoEventLProb}{0.70}

\newcommand{\ClusterMThreeEventAName}{GW170729}
\newcommand{\ClusterMThreeEventAProb}{0.59}
\newcommand{\ClusterMThreeEventBName}{GW190519\_153544}
\newcommand{\ClusterMThreeEventBProb}{0.72}
\newcommand{\ClusterMThreeEventCName}{GW190620\_030421}
\newcommand{\ClusterMThreeEventCProb}{0.56}
\newcommand{\ClusterMThreeEventDName}{GW190706\_222641}
\newcommand{\ClusterMThreeEventDProb}{0.63}
\newcommand{\ClusterMThreeEventEName}{GW191109\_010717}
\newcommand{\ClusterMThreeEventEProb}{0.58}
\newcommand{\ClusterMThreeEventFName}{GW241127\_061008}
\newcommand{\ClusterMThreeEventFProb}{0.67}
\newcommand{\ClusterMThreeEventGName}{GW241225\_082815}
\newcommand{\ClusterMThreeEventGProb}{0.60}

\newcommand{\ClusterNoneEventAName}{GW151012}
\newcommand{\ClusterNoneEventAProb}{0.62}
\newcommand{\ClusterNoneEventBName}{GW190517\_055101}
\newcommand{\ClusterNoneEventBProb}{0.65}
\newcommand{\ClusterNoneEventCName}{GW190521\_030229}
\newcommand{\ClusterNoneEventCProb}{1.00}
\newcommand{\ClusterNoneEventDName}{GW190602\_175927}
\newcommand{\ClusterNoneEventDProb}{0.54}
\newcommand{\ClusterNoneEventEName}{GW190701\_203306}
\newcommand{\ClusterNoneEventEProb}{0.65}
\newcommand{\ClusterNoneEventFName}{GW190708\_232457}
\newcommand{\ClusterNoneEventFProb}{0.85}
\newcommand{\ClusterNoneEventGName}{GW190814\_211039}
\newcommand{\ClusterNoneEventGProb}{1.00}
\newcommand{\ClusterNoneEventHName}{GW190925\_232845}
\newcommand{\ClusterNoneEventHProb}{0.88}
\newcommand{\ClusterNoneEventIName}{GW200225\_060421}
\newcommand{\ClusterNoneEventIProb}{0.76}
\newcommand{\ClusterNoneEventJName}{GW230601\_224134}
\newcommand{\ClusterNoneEventJProb}{0.53}
\newcommand{\ClusterNoneEventKName}{GW230624\_113103}
\newcommand{\ClusterNoneEventKProb}{0.62}
\newcommand{\ClusterNoneEventLName}{GW230704\_212616}
\newcommand{\ClusterNoneEventLProb}{0.57}
\newcommand{\ClusterNoneEventMName}{GW230708\_230935}
\newcommand{\ClusterNoneEventMProb}{0.51}
\newcommand{\ClusterNoneEventNName}{GW230922\_040658}
\newcommand{\ClusterNoneEventNProb}{0.52}
\newcommand{\ClusterNoneEventOName}{GW230927\_153832}
\newcommand{\ClusterNoneEventOProb}{0.93}
\newcommand{\ClusterNoneEventPName}{GW231005\_021030}
\newcommand{\ClusterNoneEventPProb}{0.61}
\newcommand{\ClusterNoneEventQName}{GW231014\_040532}
\newcommand{\ClusterNoneEventQProb}{0.77}
\newcommand{\ClusterNoneEventRName}{GW231028\_153006}
\newcommand{\ClusterNoneEventRProb}{1.00}
\newcommand{\ClusterNoneEventSName}{GW231029\_111508}
\newcommand{\ClusterNoneEventSProb}{0.51}
\newcommand{\ClusterNoneEventTName}{GW231102\_071736}
\newcommand{\ClusterNoneEventTProb}{0.55}
\newcommand{\ClusterNoneEventUName}{GW231108\_125142}
\newcommand{\ClusterNoneEventUProb}{0.65}
\newcommand{\ClusterNoneEventVName}{GW231110\_040320}
\newcommand{\ClusterNoneEventVProb}{0.68}
\newcommand{\ClusterNoneEventWName}{GW231123\_135430}
\newcommand{\ClusterNoneEventWProb}{1.00}
\newcommand{\ClusterNoneEventXName}{GW231231\_154016}
\newcommand{\ClusterNoneEventXProb}{0.73}
\newcommand{\ClusterNoneEventYName}{GW240428\_225440}
\newcommand{\ClusterNoneEventYProb}{0.87}
\newcommand{\ClusterNoneEventZName}{GW240513\_183302}
\newcommand{\ClusterNoneEventZProb}{0.70}
\newcommand{\ClusterNoneEventAAName}{GW240515\_005301}
\newcommand{\ClusterNoneEventAAProb}{0.80}
\newcommand{\ClusterNoneEventBBName}{GW240531\_040326}
\newcommand{\ClusterNoneEventBBProb}{0.76}
\newcommand{\ClusterNoneEventCCName}{GW241113\_163507}
\newcommand{\ClusterNoneEventCCProb}{0.61}
\newcommand{\ClusterNoneEventDDName}{GW241230\_233618}

\newcommand{\ClusterTTwoCounts}{54}
\newcommand{\ClusterTThreeCounts}{136}
\newcommand{\ClusterTTwoCountsStrong}{45}
\newcommand{\ClusterTThreeCountsStrong}{57}

\newcommand{\MOneWindowA}{4.7}
\newcommand{\MOneWindowB}{5.9}
\newcommand{\MOneWindowC}{9.4}
\newcommand{\MOneWindowD}{11.9}

\newcommand{\MTwoWindowA}{19.6}
\newcommand{\MTwoWindowB}{24.7}
\newcommand{\MTwoWindowC}{39.1}
\newcommand{\MTwoWindowD}{49.3}

\newcommand{\MThreeWindowA}{57.5}
\newcommand{\MThreeWindowB}{72.4}
\newcommand{\MThreeWindowC}{114.8}
\newcommand{\MThreeWindowD}{144.5}

\newcommand{\TOneWindowA}{1.8}
\newcommand{\TOneWindowB}{2.3}
\newcommand{\TOneWindowC}{3.6}
\newcommand{\TOneWindowD}{4.5}

\newcommand{\TTwoWindowA}{10.9}
\newcommand{\TTwoWindowB}{13.7}
\newcommand{\TTwoWindowC}{21.7}
\newcommand{\TTwoWindowD}{27.3}

\newcommand{\TThreeWindowA}{37.9}
\newcommand{\TThreeWindowB}{47.7}
\newcommand{\TThreeWindowC}{75.7}
\newcommand{\TThreeWindowD}{95.3}

\newcommand{\TOneProbPeak}{66}
\newcommand{\TOneProbRising}{80}
\newcommand{\TOneProbFalling}{85}

\newcommand{\TTwoProbPeak}{83}
\newcommand{\TTwoProbRising}{95}
\newcommand{\TTwoProbFalling}{87}

\newcommand{\TThreeProbPeak}{98}
\newcommand{\TThreeProbRising}{98}

\newcommand{\MOneProbPeak}{69}
\newcommand{\MOneProbRising}{84}
\newcommand{\MOneProbFalling}{84}

\newcommand{\MTwoProbPeak}{87}
\newcommand{\MTwoProbRising}{89}
\newcommand{\MTwoProbFalling}{97}

\newcommand{\MThreeProbPeak}{62}
\newcommand{\MThreeProbRising}{68}
\newcommand{\MThreeProbFalling}{93}

\newcommand{\GapOneWindowA}{0.25}
\newcommand{\GapOneWindowB}{0.45}
\newcommand{\GapOneWindowC}{0.75}
\newcommand{\GapOneWindowD}{0.95}

\newcommand{\GapTwoWindowA}{0.35}
\newcommand{\GapTwoWindowB}{0.50}
\newcommand{\GapTwoWindowC}{0.70}
\newcommand{\GapTwoWindowD}{0.85}

\newcommand{\GapThreeWindowA}{0.55}
\newcommand{\GapThreeWindowB}{0.65}
\newcommand{\GapThreeWindowC}{0.75}
\newcommand{\GapThreeWindowD}{0.85}

\newcommand{\GapOneProbMin}{72}
\newcommand{\GapOneProbFalling}{79}
\newcommand{\GapOneProbRising}{87}

\newcommand{\GapTwoProbMin}{68}
\newcommand{\GapTwoProbFalling}{69}
\newcommand{\GapTwoProbRising}{99}

\newcommand{\GapThreeProbMin}{51}
\newcommand{\GapThreeProbFalling}{56}
\newcommand{\GapThreeProbRising}{93}

\newcommand{\MeanLogEllLogM}{1.2}
\newcommand{\SigmaLogEllLogM}{4.5}
\newcommand{\MeanLogEllQ}{-0.7}
\newcommand{\SigmaLogEllQ}{4.5}
\newcommand{\SigmaSig}{1.2}
\newcommand{\SigmaRatioLogM}{1.5}
\newcommand{\SigmaRatioQ}{10.6}

\begin{document}

\title{Global Structure of the Compact Binary Population: The Twin and Mixed Sequences}


\author[0000-0001-9892-177X,sname='Callister',gname='Tom']{T. A. Callister}
\affiliation{Williams College, Williamstown, MA 01267, USA}
\email[show]{tac7@williams.edu}  

\author[0009-0003-0706-762X,gname='Celine', sname='Mayer']{C. C. A. Mayer} 
\affiliation{Williams College, Williamstown, MA 01267, USA}
\email{cm48@williams.edu}

\author{E. Flanagan}
\affiliation{Gravity Exploration Institute, Cardiff University, 5 The Parade, Cardiff, CF24 3AA, United Kingdom}
\email{FlanaganE1@cardiff.ac.uk}

\author[0000-0003-3138-6199]{F. Antonini}
\affiliation{Gravity Exploration Institute, Cardiff University, 5 The Parade, Cardiff, CF24 3AA, United Kingdom}
\email{AntoniniF@cardiff.ac.uk}

\begin{abstract}
The growing number of gravitational-wave signals detected by the LIGO, Virgo, and KAGRA experiments is unveiling an increasingly detailed portrait of the compact binary landscape.
Current datasets are indicative of complex structure in the distributions of compact binary masses, spins, and redshifts, as well as intrinsic and possibly high-dimensional astrophysical correlations between these quantities.
Amongst this preponderance of data, however, the global structure of the compact binary population remains uncertain:
It is not necessarily clear which observational results are driven by data and which by modeling choices, nor how to reconcile myriad observational results into a unified understanding of compact binary demographics.
In this paper, we employ a new method -- inference of Gaussian processes via Random Fourier Features -- to flexibly and globally infer the rates, effective spins, and redshifts of compact binary mergers over the two-dimensional plane of binary masses.
Consider binary black holes, binary neutron stars, and neutron star-black hole binaries together as a single population, we find evidence that the compact binary population is concentrated along two overarching structures in the mass plane: a ``\textit{twin sequence}'' of binaries with nearly equal masses, and a parallel ``\textit{mixed sequence}'' of binaries exhibiting a mixture of unequal masses.
We find that effective spin distributions strongly and systematically vary along and between the twin and mixed sequences, but identify no evidence for mass-dependent evolution in the binary merger rate with redshift.
The morphologies of the twin and mixed sequences provide a framework with which to unify most observed features of the compact binary population, including pairwise correlations between binary black hole masses, mass ratios, and effective spins.
\end{abstract}

\section{Introduction}
\label{sec:intro}

Expanding catalogs of gravitational-wave detections from the LIGO, Virgo, and KAGRA experiments~\citep{aasi_advanced_2015, acernese_advanced_2015, akutsu_overview_2021} are contributing to an ever-more complex narrative surrounding the demographics of merging compact binaries~\citep{gwtc5-intro, gwtc5-observations, gwtc5-rnp}.
Early studies of the binary black hole population~\citep[e.g., ][]{gwtc12-rnp, gwtc2-rnp} focused on the one-dimensional, marginal distributions of compact binary properties (\textit{What is the overall binary mass distribution? What is the overall spin distribution? etc.}).
More recently, the predominant focus has shifted towards searching for identifiable subpopulations or correlated trends among these properties: structure within the compact binary population that could offer deeper physical insight into black hole and neutron star formation mechanisms and/or indicate the simultaneous presence of multiple evolutionary pathways.

\begin{figure*}
    \centering
    \includegraphics[width=0.9\textwidth]{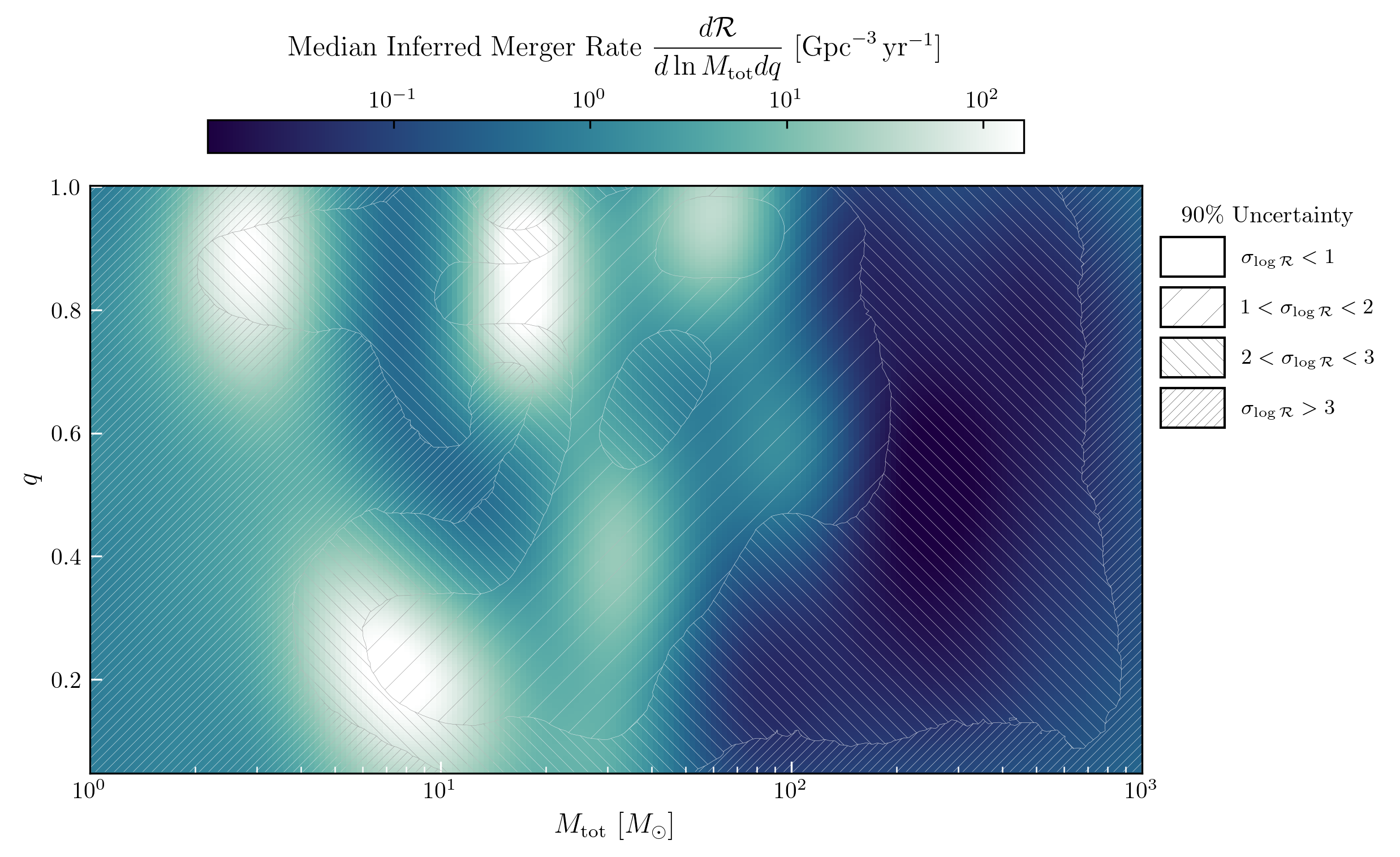}
    \caption{
    Measurement of the compact binary merger rate across the complete two-dimensional space of total masses $M_\mathrm{tot}$ and mass ratios $q$, using the RFF GP technique introduced in this paper and the GWTC-5.0 catalog from the LIGO-Virgo-KAGRA Collaboration~\citep{gwtc5-intro,gwtc5-observations}.
    All above-threshold compact binary mergers are included in this measurement, regardless of their nominal classification as binary neutron stars, neutron star-black hole binaries, or binary black holes.
    The colormap indicates the median inferred rate at every point, while density of hatching indicates $90\%$ credible uncertainties in the logarithmic rate (in units of $\mathrm{Gpc}^{-3}\,\mathrm{yr}^{-1}$).
    We find that the full compact binary population primarily separates into a series of distinctive overdensities.
    At equal mass ratios, the merger rate is maximized near $M_\mathrm{tot} \approx 3\,M_\odot$, $20\,M_\odot$, and $60\,M_\odot$.
    We refer to this series of clusters as the ``\textit{twin sequence}.''
    At unequal mass ratios, we see another distinctive and co-linear series of overdensities at $M_\mathrm{tot} \approx 8\,M_\odot$, $30\,M_\odot$, and $100\,M_\odot$.
    We refer to this as the ``\textit{mixed sequence}.''
    As explored further in this paper, different locations along both of these sequences exhibit a diversity of effective spin distributions. 
    See Fig.~\ref{fig:m1-m2-plane} for this result presented instead in the $m_1$-$m_2$ plane of primary and secondary masses, and Fig.~\ref{fig:m1-q-plane-rate} for the plane of primary masses and mass ratios.
    }
    \label{fig:mtot_q_2d}
\end{figure*}

Present-day data indeed seems to suggest the existence of richer, correlated structure among the masses, spins, and redshifts of binary black holes.
Spin properties may systematically vary across binary black holes of different primary masses~\citep[e.g.,][]{Wang2022,Li2023,Godfrey2023,Heinzel2024,Pierra2024,Antonini2025b,Antonini2025,Antonini2025c,Sadiq2025,Guttman2025,Li2025b, Plunkett2026, Flanagan2026a, Flanagan2026b, Hussain2026a, Tong2025, Farah2026, AlvarezLopez2026, Cheng2026, Galaudage2026, Banagiri2026, gwtc4-rnp, gwtc5-rnp}.
The prevalence of equal- or unequal-mass pairings may similarly evolve over primary mass~\citep{Wang2022,Sadiq2023,Farah2024,Tong2026,gwtc4-rnp, gwtc5-rnp, Flanagan2026b, Banagiri2026, Colloms2025}.
Black hole spins may differ for binaries of different mass ratios~\citep{Callister2021, Adamcewicz2022, Adamcewicz2023, gwtc3-rnp, Heinzel2024, Heinzel2025, Li2025b, gwtc4-rnp, gwtc5-rnp, Vijaykumar2026}, and/or spins may be a function of redshift, with distributions that vary over cosmic time~\citep{Biscoveanu2022, Heinzel2024, Heinzel2025, Farah2026, gwtc4-rnp, gwtc5-rnp}.
Taken together, there is an emerging consensus that the binary black hole population likely exhibits complex and correlated structure in the combined space of $m_1$, $m_2$, spins, and redshift, but the exact nature of this structure is unclear, with different studies claiming evidence that binary black holes separate into two~\citep{Godfrey2023, Li2026}, three~\citep{Banagiri2026, Ray2026, Hussain2026b, Cheng2026, DeRenzis2026,Sridhar2025}, four~\citep{Ray2026b, Guttman2026}, or possibly more~\citep{Zeeshan2026, Galaudage2026, Tiwari2026} distinct subpopulations.

Reconciliation of these findings into a single, unified narrative is made difficult for two reasons.
First, many of the above studies employ \textit{strongly parametrized} models for the compact binary population.
In this approach, the compact binary demographics are mathematically described using a functional form chosen in advance.
Although data then inform the free parameters controlling this function, different models ultimately prescribe different possible observational outcomes.
Second, whatever the complex structure underlying the compact binary population may be, it is fundamentally high-dimensional, manifesting as correlated structure or multiple populations spread throughout the joint space of black hole masses, spins, and redshifts.
At best, studies that allow only for correlations between limited sets of parameters may capture only a low-dimensional shadow of a richer higher-dimensional structure; at worst, mismodelling of such correlated structure could yield systematically biased or spurious results~\citep{RomeroShaw2022,Cheng2023,Guttman2025,Owen2026}.

This paper has two goals, one methodological and one observational:
\begin{enumerate}
\item First, we present a new approach that may better enable flexible measurements of the compact binary population and its correlated features across an arbitrary number of dimensions.
The technique, the construction of Gaussian processes (GPs) via Random Fourier Features~\citep[RFFs;][]{Rahimi2007}, avoids harsh scaling of computational complexity as we simultaneously correlate an increasing number of compact binary parameters.
\item Second, as an initial demonstration of the RFF method, we explore how the merger rate, effective spins, and redshift distribution of compact binaries mutually and simultaneously vary across the two-dimensional space of binary masses.
Rather than considering only the binary black hole population, we analyze in unison all observed compact binaries, regardless of putative source classes.
\end{enumerate}

Figure~\ref{fig:mtot_q_2d} frames our main finding.
This figure presents our measurement of the compact binary merger rate as a function of total binary mass $M_\mathrm{tot} = m_1 + m_2$ and mass ratio $q = m_2/m_1$ (here, $m_1$ and $m_2$ are the binary's individual component masses, with $m_1\geq m_2$), using data from the Fifth Gravitational-Wave Transient Catalog, GWTC-5.0~\citep{gwtc5-intro, gwtc5-observations, gwtc5-rnp}.
We find that gravitational-wave observations strongly support the presence of organized two-dimensional structures across the mass plane.
Among equal-mass binaries ($q\approx 1$), data suggest that mergers preferentially occur along a series of overdense regions near $M_\mathrm{tot} \approx 3\,M_\odot$, $20\,M_\odot$, and $60\,M_\odot$.
We refer to this as the ``\textit{twin sequence},'' given the preference for ``twin'' pairings of like masses.
At the same time, we also see a distinctive and approximately co-linear sequence of total masses ($M_\mathrm{tot}\approx 8\,M_\odot$, $30\,M_\odot$, and $100\,M_\odot$) along which binaries frequently merge with \textit{unequal} mass ratios.
We call this the ``\textit{mixed sequence},'' as binary mergers along this sequence comprise mixtures of unequal-mass objects.

The global patterns represented by twin and mixed sequences each contain categorically diverse source classes.
The twin sequence comprises binary neutron stars at low masses and binary black holes at high masses, and the mixed sequence similarly transitions from nominal neutron star-black hole binaries to high-mass binary black holes.
Our goal in this work is to provide an accurate and astrophysically agnostic description of the global compact binary population, however, and so we do not claim that the twin and mixed sequences themselves necessarily represent coherent or unified astrophysical processes.

The twin and mixed sequences are also closely associated with transitions between different spin morphologies.
Spin morphologies vary systematically between sequences, and also at different mass scales \textit{along} both sequences themselves.
Data remain consistent, however, with a common degree of redshift evolution in the merger rate across all mass scales.

The remainder of this paper is organized as follows.
In Sect.~\ref{sec:rff-methods}, we describe the RFF construction of Gaussian processes and our application of this method to compact binary population inference.
In Sects.~\ref{sec:results-alltypes} through \ref{sec:blobs}, we then present and discuss our results along several complementary directions:
    \begin{itemize}
        \item In Sect.~\ref{sec:results-alltypes}, we present our global measurements of the rates, spins, and redshifts of compact binaries and how each varies over the two-dimensional space of binary masses, including further discussion of Fig.~\ref{fig:mtot_q_2d}.
        \item In Sect.~\ref{sec:bbh-tomography}, we further hone in on the population of nominal binary black hole mergers, studying in greater detail how the natures of their spins and redshifts vary systematically as we scan across binaries of different mass ratios.
        \item In Sect.~\ref{sec:blobs}, we specifically investigate the six apparent overdense regions that appear along the twin and mixed sequences in Fig.~\ref{fig:mtot_q_2d}, quantifying to what degree the data quantitatively support the existence of local maxima and minima at and between these features.
        We additionally present spin and redshift distributions averaged across each of these possible features.
        \item Finally, in Sect.~\ref{sec:events}, identify individual gravitational-wave events that are strongly associated with these features, as well as highlight outlier events that \textit{cannot} be clearly identified with localized features along either the twin or mixed sequence.
    \end{itemize}
We conclude in Sect.~\ref{sec:conclusions} by discussing how our global measurements of the compact binary population relate to other findings in the recent literature, along with some remaining limitations of our methodology and directions for future improvement.

\section{Random Fourier Features and Model Construction}
\label{sec:rff-methods}

\subsection{Random Fourier Features}

As gravitational-wave catalogs grow in size and complexity, flexible ``weakly-parametric'' techniques for characterizing the compact binary population have become increasingly central.
Unlike ``strongly-parametric'' models, in which the distributions of compact binary properties (masses, spins, redshifts, etc.) are assumed to follow pre-prescribed functional forms, weakly-parametric approaches seek to allow the data to determine for themselves which shapes to follow.
Weakly-parametrized approaches must always still entail \textit{some} modeling assumptions, but these are nominally ``lighter touch'' constraints on the continuity and regularization of the compact binary population.
Examples of weakly-parametrized models applied to the compact binary population include splines~\citep[e.g.,][]{Edelman2022,Golomb2022,Godfrey2023}, KDE methods~\citep{Sadiq2021}, dense piecewise-constant functions~\citep{Mandel2017,gwtc3-rnp, Ray2023, Heinzel2024a, AlvarezLopez2025}, piecewise power laws~\citep{Toubiana2023}, Gaussian mixture models~\citep{DelPozzo2018, Tiwari2021}, Delaunay triangulation~\citep{Tenorio2025}, and stochastic processes~\citep{Callister2024}.

Gaussian processes are another popular and promising tool for building flexible models~\citep{Rasmussen2006}.
A Gaussian process (GP) specifies a family of functions whose values $f(\mathbf{x})$ probabilistically follow a Gaussian distribution:
    \begin{equation}
    f(\mathbf{x}) \sim N(\mu, \bm{\Sigma}).
    \end{equation}
Here, $\mu$ is the function's mean and $\bm{\Sigma} = \bm{\Sigma}(\mathbf{x},\mathbf{x}')$ is a ``kernel'' describing the covariance between $f(\mathbf{x})$ and $f(\mathbf{x}')$; this covariance enforces the extent to which the function fluctuates and the length scales over which it does so.
Gaussian processes have been employed in several different ways to flexibly measure the distributions of compact binary masses, spins, and/or redshifts.
Gaussian processes may be used as a regularizing prior when describing the compact binary merger rate as a dense grid of piecewise constant values~\citep{Mandel2017,gwtc3-rnp,Ray2023, Heinzel2024a, Heinzel2024, Heinzel2025, Ray2026b}.
One can leverage a Gaussian process to flexibly measure how some quantity (like the average compact binary spin) varies across binary parameter space~\citep{Antonini2025b,Flanagan2026a,Flanagan2026b}.\footnote{\citet{Plunkett2026}, \citet{AlvarezLopez2026}, and \citet{Heinzel2024} adopt a similar strategy but using flexible splines.}
Or, one can directly model the compact binary merger rate itself as a Gaussian process over binary masses, spins, and/or redshifts~\citep{Farah2024b,Antonini2025b,Flanagan2026b}.\footnote{Formally, the autoregressive process model of \citet{Callister2024} is also a special case of this approach.}

Despite their success and utility, standard Gaussian process modeling becomes computationally intractable in the limit of large and/or high-dimensional datasets. 
Consider a scenario in which we want to draw from a Gaussian process over $N$ points, $\{\mathbf{x}_i\}_{i=1}^N$, residing in $\mathbf{x} \in \mathbb{R}^d$.
When measuring the compact binary population, for example, we may have $\sim 10^2$ gravitational-wave observations, each providing $\sim 10^4$ posterior samples on their source properties, yielding $N \sim 10^6$.
And in a minimal population model characterizing the masses, spins, and redshifts of compact binaries, we expect each posterior sample to be of dimension $d \geq 4$.
Gaussian process generation normally proceeds in one of two ways.
In the \textit{brute-force approach}, we directly draw function values $\{f(\mathbf{x}_i)\}_{i=1}^N$.
This, however, requires inversion or Cholesky decomposition of an $N\times N$ covariance matrix, with cost that scales as $\mathcal{O}(N^3)$.
In the \textit{gridded approach}, one can instead generate a Gaussian process over some number $n_\mathrm{grid} \ll N$ of grid points and then interpolate onto the $N$ datapoints of interest.
Although this approach avoids the harsh $\mathcal{O}(N^3)$ penalty above, it runs into the even crueler curse of dimensionality.
Taking $n_\mathrm{grid}$ reference points along each of our $d$ dimensions yields $n_\mathrm{grid}^d$ points in total; evaluation of a Gaussian process then scales as $\mathcal{O}(n_\mathrm{grid}^{3d})$, although the use of sparse precision matrices can reduce this somewhat~\citep{Heinzel2024a,AlvarezLopez2025}.
The gridded approach can be highly effective for functions of one dimension, but may become prohibitively expensive when $d \gtrsim 2$ or $3$.

Random Fourier Features (RFFs) offer a simple and scalable alternative for constructing Gaussian processes in high dimensions~\citep{Rahimi2007, Liu2021}.
Given locations $\{\mathbf{x}\}$ (i.e. a set of masses, mass ratios, and redshifts at which we want to know the compact binary merger rate), a sample $f(\mathbf{x})$ from a Gaussian process can be generated as follows:
    \begin{enumerate}
    \item Draw a set of $M$ random wavevectors $\{\mathbf{k}_i\}_{i=1}^M$ over the space of $\mathbf{x}$. These represent, effectively, a \textit{Fourier basis} over our space of interest.
    \item Draw two sets of $M$ scalar coefficients, $\{a_i\}_{i=1}^M$ and $\{b_i\}_{i=1}^M$, from unit normal distributions.
    \item Construct the function
        \begin{equation}
        f(\mathbf{x}) = \frac{\sigma}{\sqrt{M}}
            \sum_i \left[
                a_i \cos(\mathbf{k}_i \cdot \mathbf{x})
                + b_i \sin(\mathbf{k}_i \cdot \mathbf{x})
                \right].
        \label{eq:intro-rff}
        \end{equation}
    \end{enumerate}
Equation~\eqref{eq:intro-rff} is a draw from a Gaussian process.
Which \textit{kind} of Gaussian process is determined by the probability distribution from which the wavevectors $\{\mathbf{k}_i\}$ are drawn.
Different stationary Gaussian process kernels (squared exponential, Mat\'ern, etc.) all correspond to different distributions $p(\mathbf{k})$.
In the limit that the number $M$ of wavevectors in use is large, the covariance of functions generated by Eq.~\eqref{eq:intro-rff} approximate arbitrarily well the target covariance kernel.
More information about the RFF construction and convergence towards target kernels is given in Appendix~\ref{app:rff}.

The RFF construction circumvents the limitations inherent in standard brute-force or gridded Gaussian process construction.
In these standard approaches, the model parameters to be inferred from data are the function values $f(\mathbf{x})$ themselves (as defined on either the $N$ datapoints or the $n_\mathrm{grid}^d$ grid points).
In the RFF approach, the model parameters are instead the $2M$ Fourier coefficients $\{a_i\}$ and $\{b_i\}$.
The number of these coefficients is tied neither to the amount of data nor the dimensionality of the data's parameter space;
instead, function generation via the RFF method remains of complexity $\mathcal{O}(MNd)$, linear in both the size of our dataset and the dimensionality of our data.

\subsection{RFF GPs and the compact binary population}

\begin{figure*}
    \centering
    \includegraphics[width=0.75\textwidth]{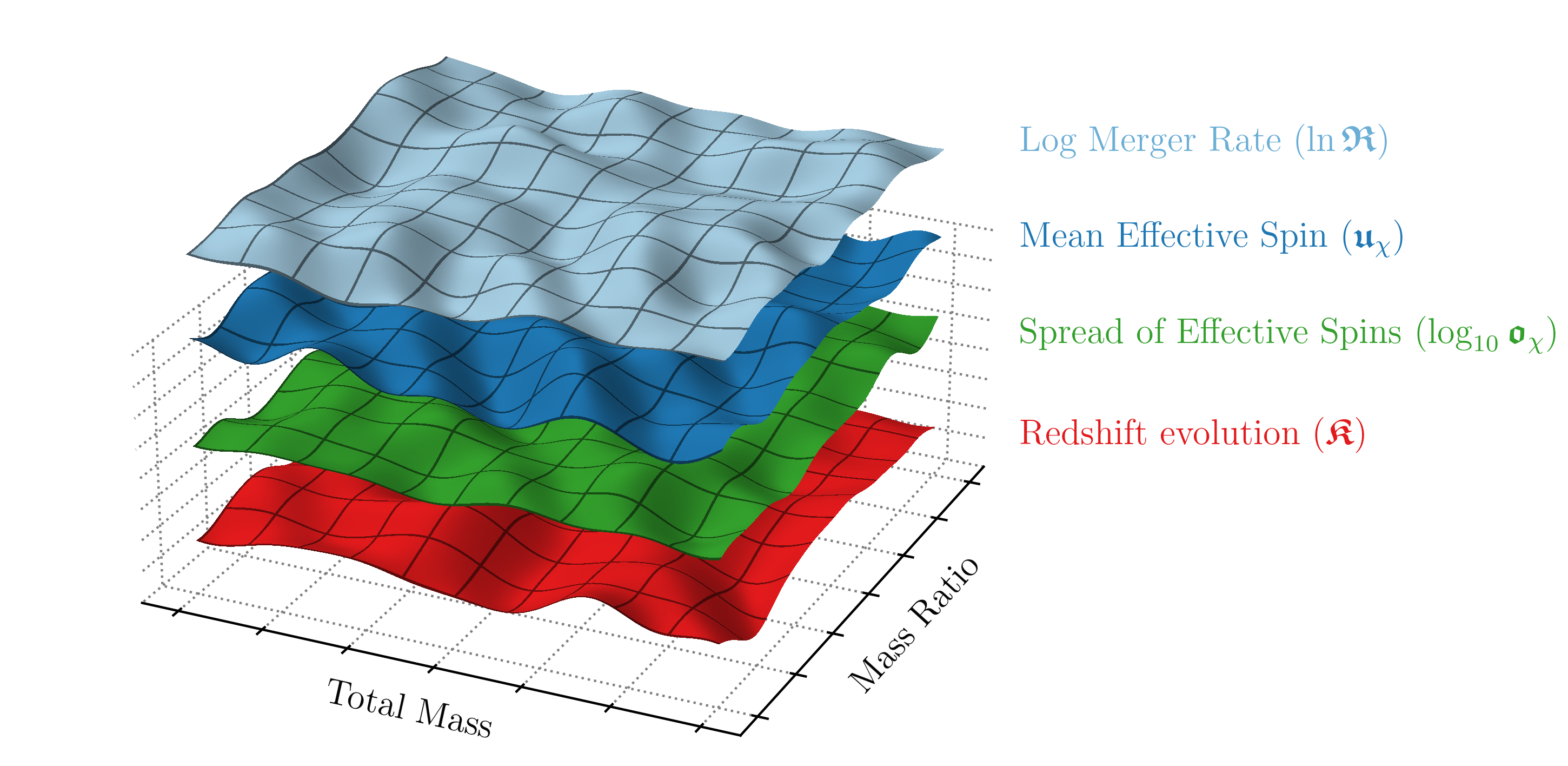}
    \caption{
    Cartoon illustrating our approach to modeling  the compact binary population in this work.
    We describe the population of compact binary mergers via a set of four flexible functions defined across the space of binary total masses and mass ratios.
    These four functions define, in turn, the binary merger rate density $\Rgp$, the mean effective spin $\ugp_\chi$, the width $\ogp_\chi$ of the effective spin distribution, and the power-law index $\Kgp$ governing redshift evolution of the binary merger rate; see Eq.~\eqref{eq:merger-rate-rffs}.
    All four functions are modeled as Gaussian processes using Random Fourier Features~\citep{Rahimi2007}, and are fit simultaneously using data from the GWTC-5.0 catalog~\citep{gwtc5-intro,gwtc5-observations}.
    }
    \label{fig:cartoon}
\end{figure*}

The goal of gravitational-wave population inference (see~\citealt{Vitale2020} and~\citealt{Callister2024b} for introductory and methodological reviews) is to measure the binary merger rate density,
    \begin{equation}
    \mathcal{R}(\lambda; z) \equiv \frac{dN}{dV_c dt_s d\lambda} (\lambda; z),
    \label{eq:merger-rate-first}
    \end{equation}
the number $dN$ of binary mergers occurring per unit comoving volume $dV_c$, per unit source-frame time $dt_s$, and per unit volume $d\lambda$ of binary parameter space.
Here, $\lambda$ is used as shorthand to signify a vector of compact binary masses and spins.
The merger rate density is likely a function of source parameters $\lambda$.
It also very likely varies as a function of redshift $z$.
The rate density, however, is not a \textit{density} over $z$; redshift is offset with a semicolon in Eq.~\eqref{eq:merger-rate-first} to indicate this.

In this work, we adopt a simple model for the compact binary merger rate density as a function of total binary mass $M_\mathrm{tot}$, mass ratio $q$, and effective inspiral spin $\chi_\mathrm{eff}$:
    \begin{equation}
    \begin{aligned}
    &\mathcal{R}(\ln M_\mathrm{tot}, q, \chi_\mathrm{eff}; z) \\
    &\hspace{1cm}= 
        \Rgp\,
           N_{[-1, 1]}(\chi_\mathrm{eff}|\ugp_\chi, \ogp_\chi)\,
           \left(\frac{1+z}{1+0.2}\right)^{\Kgp}.
    \end{aligned}
    \label{eq:merger-rate-rffs}
    \end{equation}
Here, $\Rgp$ is the compact binary merger rate density, integrated over effective spin and evaluated at a reference redshift of $z=0.2$.
The effective inspiral spin is defined as the mass-weighted average of a binary's dimensionless component spin vectors, $\bm{S}_i$, projected parallel to its Newtonian orbital angular momentum $\hat{\bm{L}}$~\citep{Racine2008, Ajith2011},
    \begin{equation}
    \chi_\mathrm{eff} = \frac{(m_1 \bm{S}_1 + m_2 \bm{S}_2) \cdot \hat{\bm{L} }}{m_1+m_2},
    \end{equation}
and is typically the combination of spins best measured from gravitational-wave data~\citep{Vitale2017}.
We assume that effective inspiral spins are Gaussian distributed, with mean $\ugp_\chi$ and standard deviation $\ogp_\chi$, and truncated to the interval $-1 \leq \chi_\mathrm{eff} \leq 1$.
The merger rate density itself is allowed to evolve as a power law in redshift, with power-law index $\Kgp$.
Other spin degrees of freedom beyond effective spin are assumed to follow an isotropic prior, conditioned on $\chi_\mathrm{eff}$.
This assumption is not strictly correct but unlikely to bias our results, given the very little information available about these other degrees of freedom~\citep{Vitale2022,Miller2024,Wolfe2026}.

The boldface quantities appearing in Eq.~\eqref{eq:merger-rate-rffs} are not constants, however, are each regarded as flexible functions of $\ln M_\mathrm{tot}$ and $q$.
Specifically, each quantity is modeled using a two-dimensional RFF Gaussian process.
Our approach is conceptually sketched in Fig.~\ref{fig:cartoon}: Our model of the compact binary population is entirely defined by a set of four RFF GPs, fit simultaneously across the total mass-mass ratio plane.

We adopt this hybrid approach for several reasons.
First, it provides a compromise between flexibility and interpretability.
Strongly parametric models for the compact binary population are easily interpretable but inflexible.
Weakly methods are extremely flexible but difficult to interpret.
A hybrid approach, in which model parameters themselves vary flexibly, preserves the expressivity of flexible models while remaining directly and concretely interpretable.
Second, Bayesian inference with two-dimensional Gaussian process models is a useful testing ground for our new RFF method.
We are ultimately interested in modeling the compact binary merger rate $\mathcal{R}(\ln M_\mathrm{tot}, q, \chi_\mathrm{eff}; z)$ as a single RFF GP over the higher-dimensional space of masses, component spins, and redshifts, but this work is ongoing.
Finally, in contemporaneous work, \citet{Miller2026} also demonstrate that hybrid approaches minimize measurement biases, relative to cases in which the merger rate itself is treated as a weakly-parametrized function.

We adopt squared exponential kernels for each of our four RFF GP surfaces.
Define $\mathbf{m} = (\ln M_\mathrm{tot}, q)$ as shorthand for a point in the $\ln M_\mathrm{tot}$-$q$ plane.
Then our squared exponential kernel is of the form
    \begin{equation}
    \begin{aligned}
    &\Sigma\left(\mathbf{m}_i, \mathbf{m}_j\right) \\
        &= \sigma^2 \mathrm{exp}\left[
            -\frac{1}{2}(\mathbf{m}_i-\mathbf{m}_j)^T
                \begin{pmatrix}
                1/\ell_{\ln M}^2 & 0 \\
                0 & 1/\ell_q^2
                \end{pmatrix}
                (\mathbf{m}_i-\mathbf{m}_j)
            \right] \\
        &= \sigma^2 \mathrm{exp}\left[
            -\frac{1}{2}\left(
                \frac{(\ln M_{\mathrm{tot},i} - \ln M_{\mathrm{tot},j})^2}{\ell_{\ln M}^2}
                + \frac{(q_i - q_j)^2}{\ell_q^2}
                \right)
            \right].
    \end{aligned}
    \end{equation}
Here, $\sigma^2$ is the overall variance of the process, controlling the magnitude of allowed fluctuations, while $\ell_{\ln M}$ and $\ell_q$ are the length scales in the $\ln M_\mathrm{tot}$ and $q$ directions over which function values remain strongly correlated.
As discussed further in Appendix~\ref{app:rff}, this covariance kernel is achieved by drawing Fourier features $\mathbf{k} = (\mathrm{k}_{\ln M}, \mathrm{k}_q)^T$ with components
    \begin{equation}
    \mathrm{k}_{\ln M} \sim N(0, 1/\ell^2_{\ln M})
    \end{equation}
and
    \begin{equation}
    \mathrm{k}_{q} \sim N(0, 1/\ell^2_q).
    \end{equation}
For all analyses shown in this paper, we draw $M=400$ Fourier features $\{\mathbf{k}\}$, although we have verified that results are not sensitive to this choice.

\begin{figure*}
    \centering
    \includegraphics[width=\textwidth]{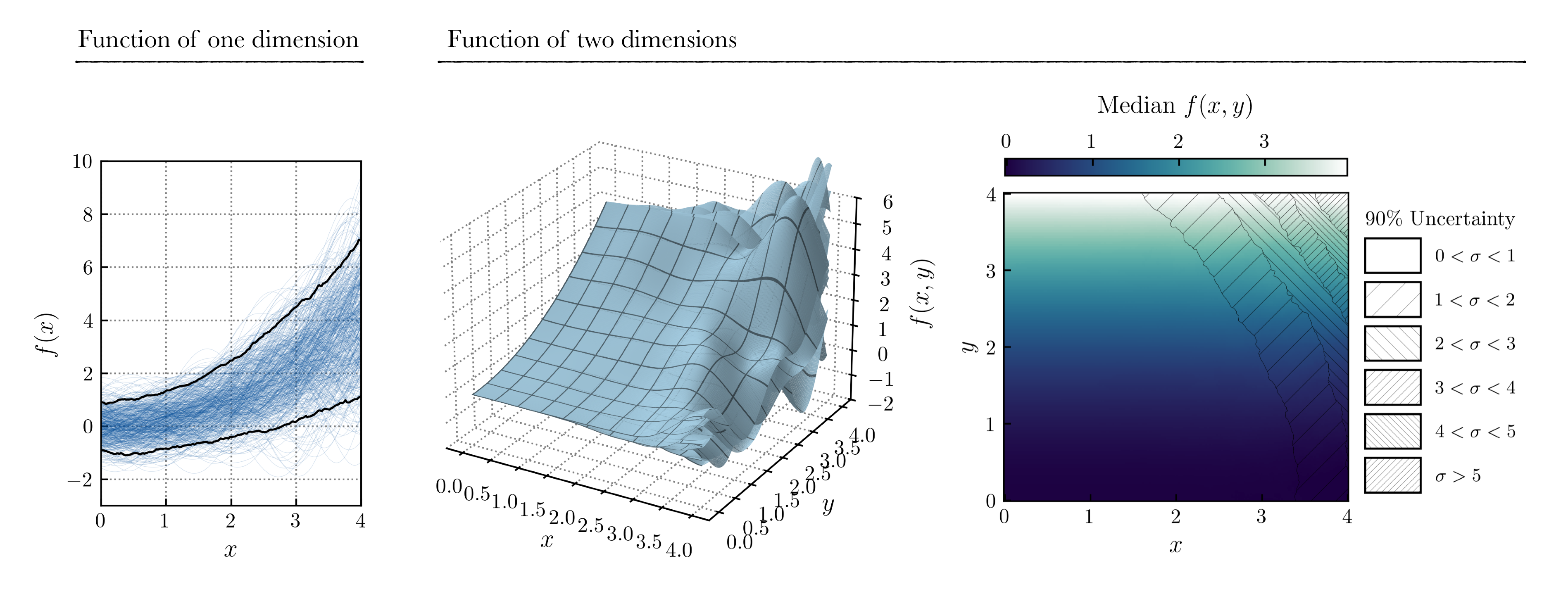}
    \caption{
    Schematic illustrating plotting conventions used in this work.
    \textit{Left:} Typical illustration of a posterior on an uncertain function $f(x)$ of one dimension.
    By plotting an ensemble of posterior samples on $f(x)$ (the ensemble of light blue traces), we can directly assess relative uncertainties and the corresponding degree of confidence in specific features of interest (such as the systematic increase of $f(x)$ with $x$).
    \textit{Middle:}
    A higher-dimensional analog, in which each surface illustrates a posterior sample on a function $f(x, y)$ of two variables.
    This is clearly no longer a functional depiction of the posterior; it appears as if the $f(x,y)$ is an increasing function of $y$, but it is not evident whether this reflects a real trend or simply elevated uncertainty at large $x$ and $y$.
    \textit{Right:}
    Graphical scheme by which we instead present posteriors on two-dimensional surfaces throughout this work.
    Median inferred posterior values are illustrated via color, while $90\%$ credible uncertainties about these medians are denoted via overlaid hatching.
    In this example, we see that the increase in $f(x,y)$ with $y$ is a robust and confident trend in the upper left-hand quadrant, but is instead dominated by elevated variance in the upper-right hand quadrant.
    }
    \label{fig:demo}
\end{figure*}

Once our Fourier features are chosen, the RFF GP construction described in Eq.~\eqref{eq:intro-rff} generically produces an unbounded function on the interval $-\infty < f(\mathbf{x}) < \infty$.
This means that the RFF GPs we use to define the merger rate $\Rgp$, effective spin mean $\ugp_\chi$ and standard deviation $\ogp_\chi$, and redshift evolution $\Kgp$ must be rescaled to enforce both physical constraints (like the positivity of the merger rate) and reasonable prior bounds on parameter values.
Let $\Psi(\mathbf{m}| \sigma, \ell_{\ln M}, \ell_q, \mu)$ be an RFF GP defined over the $\ln M_\mathrm{tot}$-$q$ plane with variance $\sigma^2$, correlation lengths $\ell_{\ln M}$ and $\ell_q$, and mean $\mu$.
We then define
    \begin{align}
    &\Rgp(\mathbf{m}\,|\,\sigma^\Rgpnb, \ell_{\ln M}, \ell_q, \mu^\Rgpnb) \nonumber\\
    &\qquad= \exp\!\big[\Psi(\mathbf{m}\,|\,\sigma^\Rgpnb, \ell_{\ln M}, \ell_q, \mu^\Rgpnb)\big]
        \label{eq:gp-R}\\[6pt]
    &\ugp_\chi(\mathbf{m}\,|\,\sigma^\ugpnb, \ell_{\ln M}, \ell_q, \mu^\ugpnb) \nonumber\\
    &\qquad= 2\,\mathrm{expit}\big[\Psi(\mathbf{m}\,|\,\sigma^\ugpnb, \ell_{\ln M}, \ell_q, \mu^\ugpnb)\big] - 1
        \label{eq:gp-u}\\[6pt]
    &\log_{10}\ogp_\chi(\mathbf{m}\,|\,\sigma^\ogpnb, \ell_{\ln M}, \ell_q, \mu^\ogpnb) \nonumber\\
    &\qquad= 2\,\mathrm{expit}\big[\Psi(\mathbf{m}\,|\,\sigma^\ogpnb, \ell_{\ln M}, \ell_q, \mu^\ogpnb)\big] - 1.5
        \label{eq:gp-o}\\[6pt]
    &\Kgp(\mathbf{m}\,|\,\sigma^\Kgpnb, \ell_{\ln M}, \ell_q, \mu^\Kgpnb) \nonumber\\
    &\qquad= \Psi(\mathbf{m}\,|\,\sigma^\Kgpnb, \ell_{\ln M}, \ell_q, \mu^\Kgpnb),
        \label{eq:gp-K}
    \end{align}
where
    \begin{equation}
    \mathrm{expit}(x) = \frac{1}{1+e^{-x}}.
    \end{equation}
The result is to restrict the merger rate density to positive values, the mean effective inspiral spin to $-1 \leq \ugp_\chi \leq 1$, and the log-standard deviation of effective spins to $-1.5 \leq \log_{10}\ogp_\chi \leq 0.5$.
The redshift evolution parameter $\Kgp$ is left unbounded.
As notated in Eqs.~\eqref{eq:gp-R}--\eqref{eq:gp-K}, the four RFF GPs each possess their own variance and mean, but share common lengthscales.
These parameters are all inferred from data, along with the RFF GPs themselves.
In total, this model has $10$ parameters controlling the statistical behavior of the RFF GPs, and $4 \times 2M = 2400$ parameters serving as the unknown Fourier coefficients of Eq.~\eqref{eq:intro-rff}, yielding $2410$ parameters in total.
Further details, including the priors placed on these parameters, are given in Appendix~\ref{app:inference}.

\subsection{Data analyzed}
\label{sec:rff-methods:data}

Using the model defined in Eq.~\eqref{eq:merger-rate-rffs}, we measure the astrophysical mass distribution, spin distribution, and redshift evolution of compact binary mergers using the latest GWTC-5.0 catalog from the LIGO-Virgo-KAGRA Collaboration~\citep{gwtc5-intro,gwtc5-observations,gwtc5-opendata}.
Unless stated otherwise, we include all compact binaries detected during scheduled observing runs with false alarm rates below $1\,\mathrm{yr}^{-1}$, regardless of their nominal classification as binary black holes, binary neutron stars, or neutron star-black hole mergers.
In order self-consistently correct for observational selection effects, we neglect events like GW230518\_125908 detected during periods of active detector commissioning~\citep{gwtc4}, when instrumental calibration and selection effects are not well understood.
This leaves a total of $267$ events that comprise our dataset.
This list includes events like GW190814~\citep{gw190814}, GW190917\_114630~\citep{gwtc2p1}, and GW230529\_181500~\citep{gw230529} that are often neglected as population outliers~\citep{Essick2021,gwtc3-rnp,gwtc4-rnp,gwtc5-rnp}.

At times, we focus deliberately on the bulk population of binary black holes.
In such cases, we neglect eight events (GW170817, GW190425, GW190426\_152155, GW190814, GW190917\_114630, GW200105\_162426, GW200115\_042309, and GW230529\_181500) as likely binary neutron stars~\citep{gw170817, gw190425}, neutron star-black hole binaries~\citep{gwtc2, gwtc2p1,gw200105}, or outliers with respect to the bulk binary black hole population~\citep{gw190814, gw230529}, leaving $259$ events in our bulk binary black hole ensemble.
More details about exact data selection and posterior samples used are provided in Appendix~\ref{app:inference}.

We correct for observational selection effects following standard practice, using a set of mock signals injected into and successfully recovered from instrumental data.
We use the latest set of LIGO-Virgo-KAGRA injection data appropriate for GWTC-5.0~\citep{Essick2023,Essick2025,gwtc5-observations}, available online from Zenodo~\citep{LVK2026_GWTC5_CumulativeSensitivity, LVK2026_GWTC5_O4abSensitivity}.
Further detail is again available in Appendix~\ref{app:inference}.

\subsection{Visualizing uncertainties in three dimensions}
\label{sec:visual}

Besides the curse of dimensionality, non-parametric inference of $d\geq 2$-dimensional functions faces another difficult problem: it is hard to visualize the results.
The scenario is sketched in Fig.~\ref{fig:demo}.
The left-most panel shows how one might typically inspect a posterior on some function $f(x)$ of one dimension.
By plotting an ensemble of individual posterior samples on $f(x)$, we can visually see both recovered features in $f(x)$ and the scale of our posterior uncertainty, leaving it less ambiguous which features are required by data and which due to elevated variance.

The scenario is more challenging in higher dimensions.
The central panel of Fig.~\ref{fig:demo} illustrates an analogous set of individual posterior samples on some function $f(x,y)$, now of two dimensions.
This figure is not useful.
Instead, when plotting posteriors on higher-dimensional functions, one is generally forced to compress the available information, such as plotting a posterior median (or some other summary statistic) as a colormap over the two-dimensional space of interest.
The median $f(x,y)$ values, taken over the various surface samples in the central panel of Fig.~\ref{fig:demo}, for example, yield the colormap in the right-hand panel.
In this representation, however, we have lost important information about the \textit{uncertainty} of our reconstruction: it is not obvious which features in the colormap are real, and which are simply regions of elevated uncertainty.

Throughout this paper, we attempt to improve upon this ambiguity by overlaying colormaps (indicating median posteriors) with regions of hatching indicating differing degrees of $90\%$ credible uncertainty.
Denser hatching indicates increasingly elevated uncertainty.
In the right-most panel of Fig.~\ref{fig:demo}, for example, we can see that the rise in $f(x, y)$ with increasing $y$ is real and robust in the range $x \lesssim 2$.
At the same time, the upper right-hand corner of the figure is subject to sharply rising uncertainties.
Thus the rise in $f(x,y)$ in this region may only reflect growing variance and not reality.
An alternative strategy, which we employ in Sects.~\ref{sec:bbh-tomography} and \ref{sec:blobs}, is to inspect function values along one-dimensional ``slices'' through the higher-dimensional space, allowing for a more direct visualization of uncertainties.

\section{Structure across the mass plane}
\label{sec:results-alltypes}

\begin{figure*}
    \centering
    \includegraphics[width=0.9\textwidth]{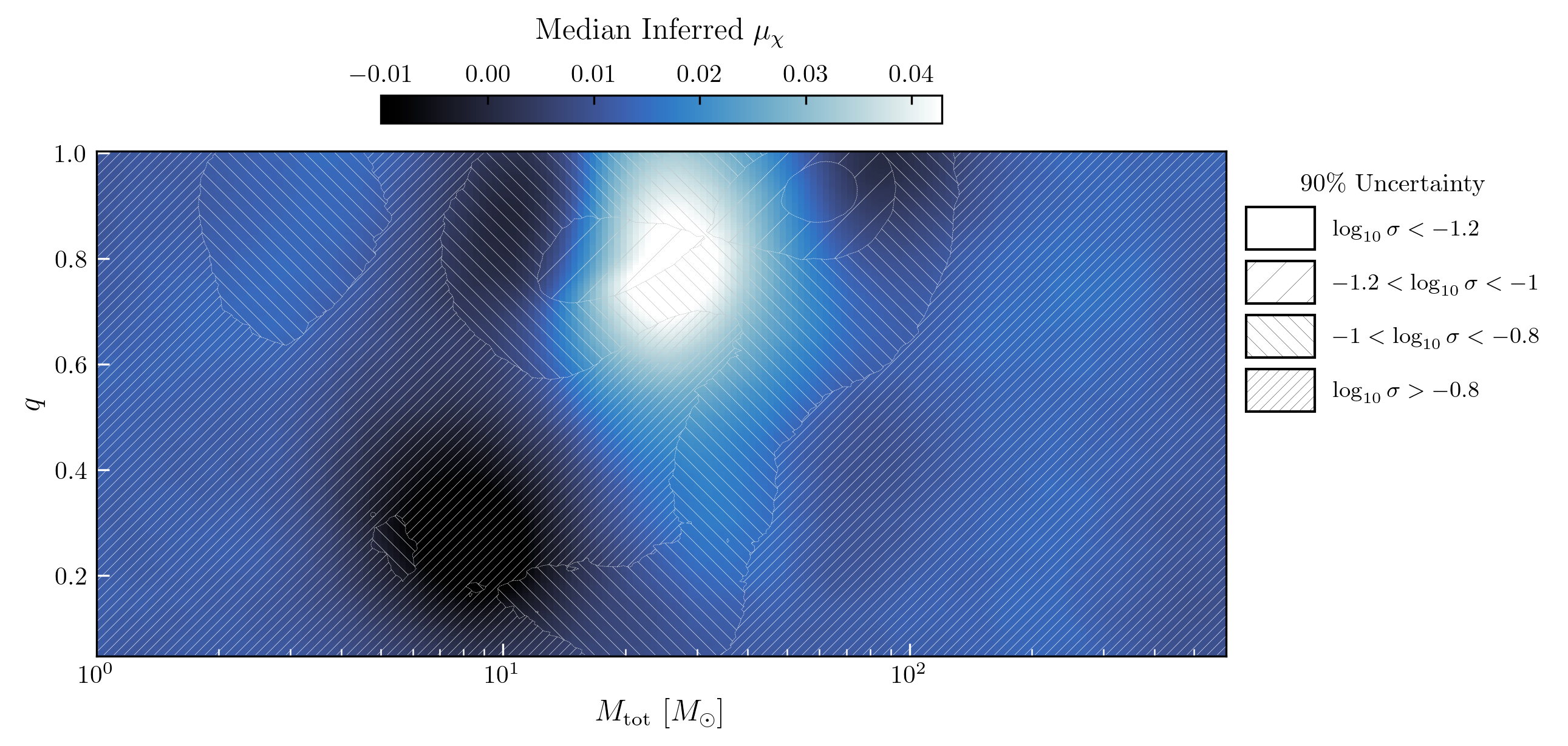}
    \caption{
    The mean effective spin of compact binary mergers, $\ugp_\chi$, mapped across the two-dimensional plane of total masses and mass ratios.
    Median inferred posterior values are indicated via color, while density of hatching corresponds to our degree of uncertainty in $\ugp_\chi$.
    At high mass ratios and total masses $M_\mathrm{tot} \approx 3\,M_\odot$ and $60\,M_\odot$, mean spins are constrained to be small and consistent with zero with higher precision.
    Near $20\,M_\odot$, mean spins remain small but are instead confidently positive.
    These three locations correspond to the peaks of the ``twin sequence'' identified in Fig.~\ref{fig:mtot_q_2d} and discussed in Sect.~\ref{sec:results-alltypes:masses}.
    Also visible are regions of increased precision at lower mass ratios, identified with peaks in the ``mixed sequence'' of low mass-ratio binaries. 
    See Fig.~\ref{fig:m1-m2-plane} for results in the $m_1$-$m_2$ plane.
    }
    \label{fig:muChi_mtot_q_2d}
\end{figure*}
\begin{figure*}
    \centering
    \includegraphics[width=0.9\textwidth]{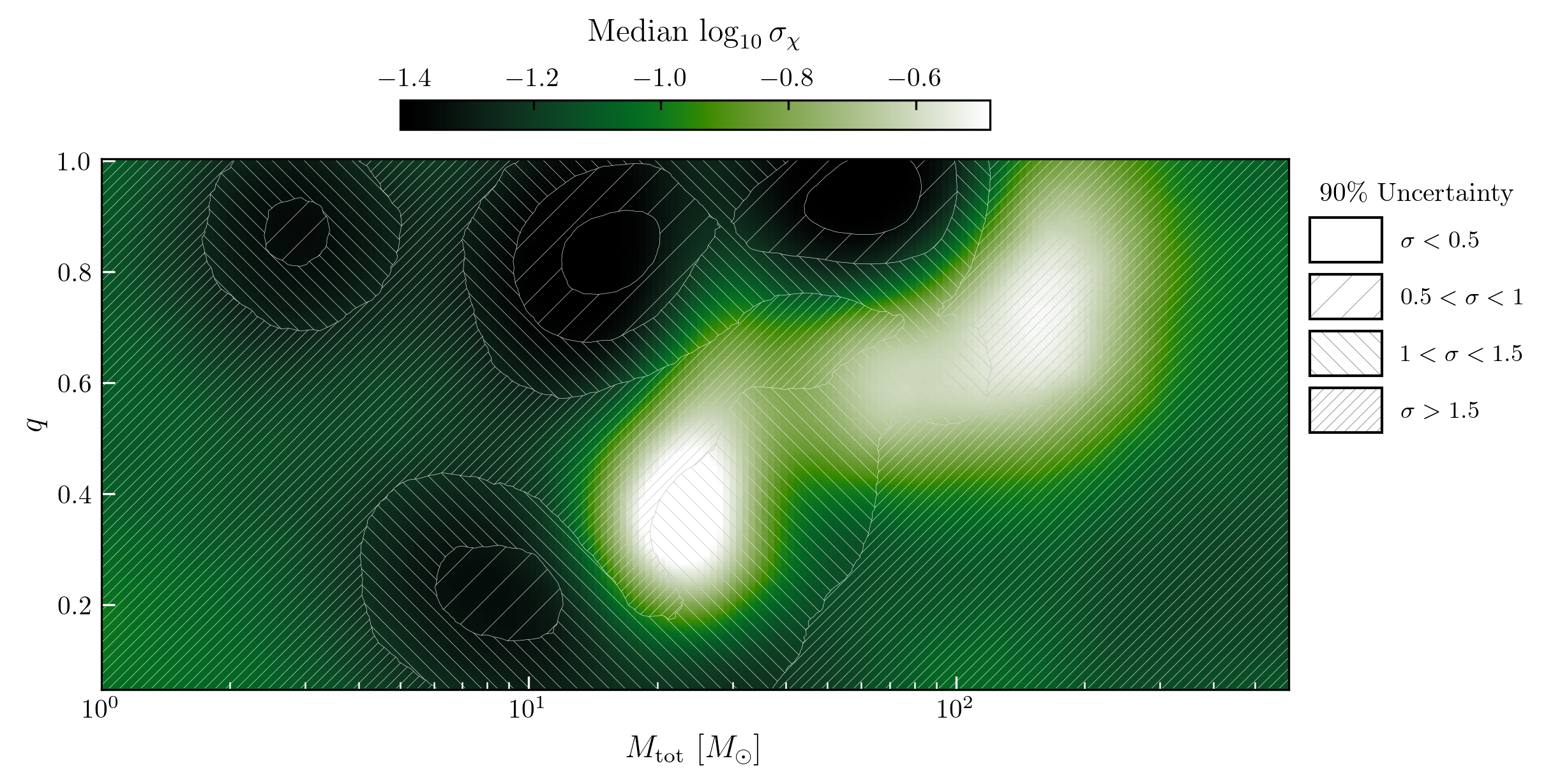}
    \caption{
    Standard deviation of the effective spin distribution, $\ogp_\chi$, mapped across the plane of total binary masses and mass ratios.
    The colormap indicates median inferred values of $\log_{10}\ogp_\chi$, while hatching corresponds to our uncertainty on this logarithmic quantity.
    We see several distinct regions of high-precision measurements.
    At high mass ratios, each of the three peaks in the twin sequence are constrained to have narrow effective spin distributions.
    The same is true of the $M_\mathrm{tot}\approx 8\,M_\odot$ peak appearing in the unequal-mass mixed sequence, corresponding to events typically identified as neutron star-black hole mergers.
    In contrast, higher-mass features along the mixed sequence at $M_\mathrm{tot} \gtrsim 30\,M_\odot$ exhibit broader effective spin distributions, although the spins of the highest-mass binaries are subject to increasingly large uncertainties. 
    See Fig.~\ref{fig:m1-m2-plane} for results in the $m_1$-$m_2$ plane.
    }
    \label{fig:logsigChi_mtot_q_2d}
\end{figure*}

\begin{figure*}
    \centering
    \includegraphics[width=0.9\textwidth]{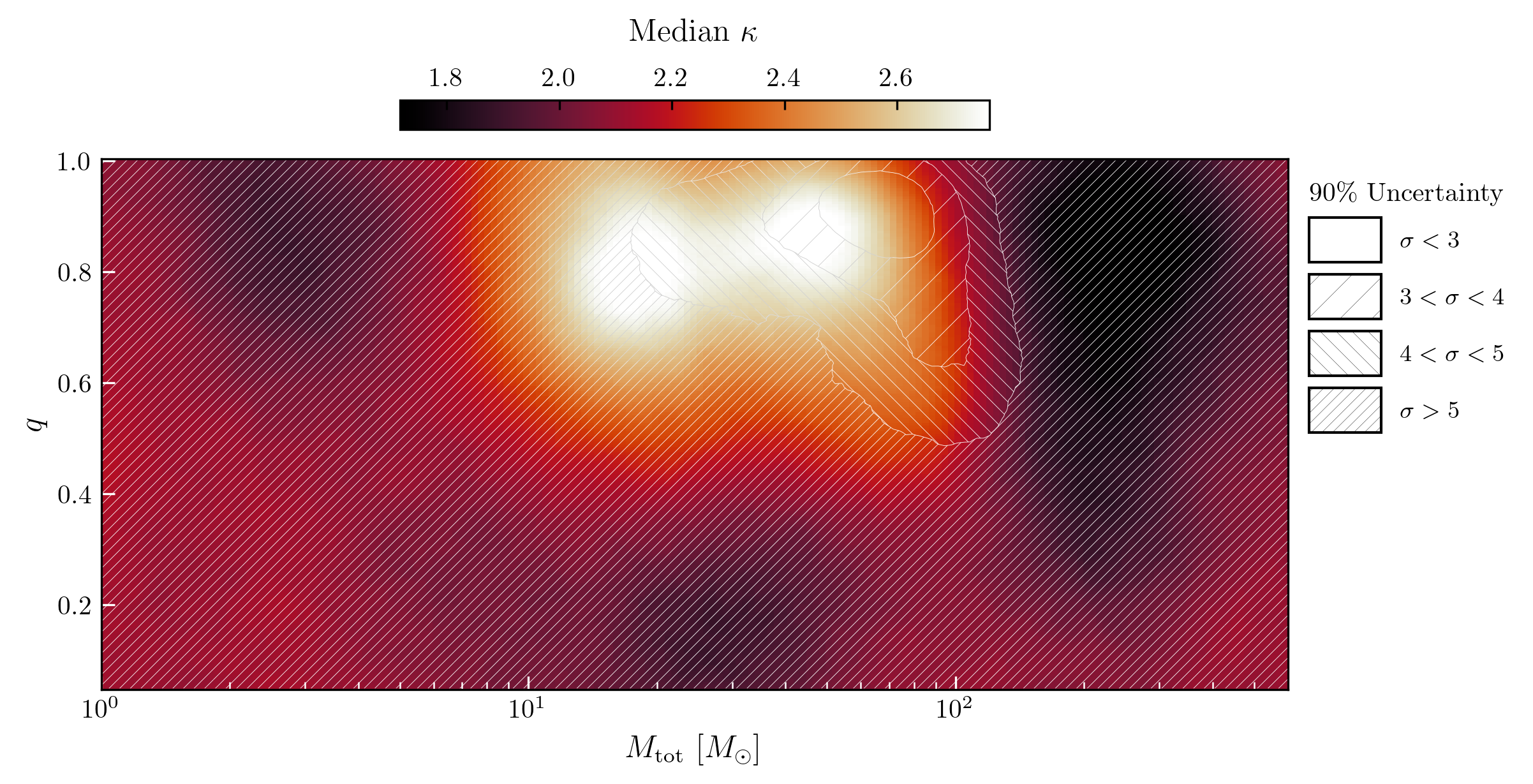}
    \caption{
    Posterior on the power-law index $\Kgp$ controlling the growth of the compact binary merger rate with redshift, mapped over the plane of binary total masses and mass ratios.
    In our analysis, it is assumed that the source-frame binary merger rate density evolves with redshift $z$ as $(1+z)^{\Kgp}$.
    As elsewhere, the colormap indicates our median inferred value of $\Kgp$, while density of hatching illustrates our $90\%$ credible uncertainties.
    We see that GWTC-5.0 data provide minimal constraints on the redshift evolution of the binary merger rate.
    Uncertainties dominate everywhere except for preferentially equal mass binaries in the upper portion of the $M_\mathrm{tot}$--$q$ plane.
    Even in this region, the only high precision measurement occurs in the $60\,M_\odot \lesssim M_\mathrm{tot} \lesssim 70\,M_\odot$ region, in which the binary merger rate is inferred to grow consistently with cosmic star formation~\citep{Madau2014}.
    We see no evidence for mass dependence in the evolution of the binary merger rate.
    See Fig.~\ref{fig:m1-m2-plane} for results presented in the $m_1$-$m_2$ plane.
    }
    \label{fig:kappa_mtot_q_2d}
\end{figure*}

\subsection{Masses}
\label{sec:results-alltypes:masses}

Figure~\ref{fig:mtot_q_2d} shows our measurement of the complete compact binary merger rate density $\Rgp(\ln M_\mathrm{tot}, q)$ as a function of binary mass ratio and total mass, and evaluated at a reference redshift of $z=0.2$.
As discussed in Sect.~\ref{sec:visual}, the colormap indicates the median inferred merger rate, while density of hatching indicates $90\%$ credible uncertainty on the logarithmic rate.

As summarized in Sect.~\ref{sec:intro}, the compact binary population appears to separate into a pair of overdense sequences spanning the two-dimensional mass plane.
The \textit{twin sequence} of overdensities at high mass ratios contains most compact binary mergers.
At low mass ratios, the twin sequence is paralleled by the \textit{mixed sequence}, containing binaries with a mixture of distinct and unequal component masses.

The main features of the twin sequence are well-known.
The cluster of events with $M_\mathrm{tot} \approx 3\,M_\odot$ is usually identified with binary neutron star mergers~\citep{Fishbach2020,Landry2021,Farah2022,gwtc3-rnp}.
At higher masses, the overdensities at $M_\mathrm{tot} \approx 20\,M_\odot$ and $60\,M_\odot$ correspond to the long-studied peaks in the primary mass distribution of binary black holes at $m_1 \approx 10\,M_\odot$ and $35\,M_\odot$~\citep[e.g.,][]{Tiwari2020,Tiwari2021,gwtc2-rnp,Sadiq2021,Edelman2022,Payne2022,Farah2023,Callister2024,gwtc3-rnp}.
Within the mixed sequence, the lowest-mass cluster of mergers corresponds to nominal neutron star-black hole mergers.
However, we additionally see the emergence of possible overdensities at $M_\mathrm{tot} \approx 30$ and $100\,M_\odot$.
Some past works have reported tentative evidence for features in these locations in the marginal distribution of primary masses~\citep{Tiwari2020,Edelman2023,gwtc4-rnp,Toubiana2023,Legred2026,Mould2026,Sridhar2025}.
To our knowledge, this precise arrangement of features in the two-dimensional mass plane was first directly identified by~\citet{Guttman2026}.
First using a maximum-likelihood population analysis and then a targeted strongly-parametrized model, they measured four excesses of binary black holes, two near equal mass ratios and two with unequal mass ratios, that we identify here as the upper-mass portions of the twin and mixed sequences.
Our results independently corroborate this structure.

\subsection{Spins}

Figures~\ref{fig:muChi_mtot_q_2d} and \ref{fig:logsigChi_mtot_q_2d} show the mean effective inspiral spin, $\ugp_\chi(\mathbf{m})$, and the log width of the effective spin distribution, $\log_{10}\ogp_\chi(\mathbf{m})$, over the plane of compact binary masses.
As elsewhere, colormaps indicate our median posterior measurement of these quantities, while hatching indicates the degree of uncertainty.

Mean effective spins are inferred to be small but otherwise uncertain across the total mass--mass ratio plane.
The exceptions are isolated regions of decreased uncertainty that coincide with possible peaks in the twin and mixed sequences, as identified in Fig.~\ref{fig:mtot_q_2d}.
In almost all of these regions, mean effective spins are consistent with zero.
Figure~\ref{fig:muChi_mtot_q_2d} does, however, exhibit a region near $M_\mathrm{tot}\approx 25\,M_\odot$ and $q \approx 0.8$ with a positive mean spin.
This is consistent with previously-identified preferences for slightly positive effective spins at low black hole masses~\citep{Tong2025, Antonini2025, Antonini2025b, Plunkett2026,Flanagan2026a, Flanagan2026b, AlvarezLopez2026, Sadiq2025}.
Note that this localized swing towards positive effective spins does not exactly coincide with any of the overdensities along the twin sequence, but instead is possibly situated \textit{between} the middle and upper peaks.
This shift towards positive effective spins is robust and not due to elevated uncertainties; see Sect.~\ref{sec:bbh-tomography} below. 

Diverse spin properties along the twin and mixed sequences are seen much more starkly in Fig.~\ref{fig:logsigChi_mtot_q_2d}.
At high mass ratios, the entire twin sequence is associated with very narrow effective spin distributions.
Along the low-$q$ mixed sequence, the lowest-mass feature associated with neutron star-black hole mergers also exhibits a narrow spin distribution.
The situation is categorically different as we move along the mixed sequence towards higher masses.
The feature near $M_\mathrm{tot} \approx 30\,M_\odot$ and $q\approx 0.4$ is associated with a sharp and localized increase in $\log_{10}\ogp_\chi(\mathbf{m})$ to approximately $-0.5$.
As illustrated further in Sect.~\ref{sec:bbh-tomography}, this increase in width is \textit{required} by observational data, not simply allowed.
This increase persists, although with increasingly elevated uncertainty, as we move further along the mixed sequence towards $100\,M_\odot$.
We note that the preference for an elevated standard deviation persists \textit{past} the final $M_\mathrm{tot} \approx 100\,M_\odot$ feature seen in Fig.~\ref{fig:mtot_q_2d}.
This preference is informed by a small but non-zero set of high-mass binary black holes that do not favor association with either the twin or mixed sequence, to be studied further in Sect.~\ref{sec:events} below.
The broadening of effective spins along the mixed sequence is consistent with and serves to explain previously-observed correlations between effective spin and primary mass~\citep{Tong2025, Antonini2025, Antonini2025b, Plunkett2026,Flanagan2026a, Flanagan2026b, AlvarezLopez2026, Sadiq2025}.

\subsection{Redshifts}

Figure~\ref{fig:kappa_mtot_q_2d} analogously shows our constraints on the power-law index $\Kgp(\mathbf{m})$ governing evolution in the compact binary merger rate.
Compared to our constraints on the merger rates and spins of compact binaries, we glean very little information about $\Kgp(\mathbf{m})$ and its variation across the plane of compact binary masses.
Our posteriors are entirely prior-dominated everywhere except for the high masses along the twin sequence, with $q\gtrsim 0.8$ and $M_\mathrm{tot} \gtrsim 10\,M_\odot$, where the data prefer $\Kgp(\mathbf{m}) \approx 2.5$.
Even within this region, uncertainties are small only in a narrow mass range between $60\,M_\odot \lesssim M_\mathrm{tot} \lesssim 70\,M_\odot$, corresponding to the $35\,M_\odot$ peak in the black hole primary mass distribution where most detections lie.
Uncertainties also shrink slightly in the highest mass portion of the mixed sequence, near $M_\mathrm{tot} \approx 100\,M_\odot$ and $q\approx 0.6$.
In this region, we again recover $\Kgp(\mathbf{m}) \approx 2.5$.
We find no evidence for any systematic evolution of $\Kgp(\mathbf{m})$ anywhere in the mass plane.
This is consistent with other recent studies that also report null results regarding redshift-dependence among the compact binary population (\citealt{Lalleman2025,Gennari2025, Liu2026, Sadiq2025b, Heinzel2025}, although see \citealt{Cheng2026, Farah2026}).

Although results in this section have been discussed as a function of $M_\mathrm{tot}$ and $q$, in Appendix~\ref{app:m1-m2} we alternatively present our constraints on the compact binary merger rates, spin distribution, and redshift evolution transformed onto the $m_1$-$m_2$ and $m_1$-$q$ planes.

\section{Binary Black Hole Tomography}
\label{sec:bbh-tomography}

In Sect.~\ref{sec:results-alltypes} we presented global maps of the compact binary merger rate density $\Rgp$, the mean effective spin $\ugp_\chi$, the spread of effective spins $\ogp_\chi$, and the redshift evolution parameter $\Kgp$, each across the two-dimensional plane of total binary masses and mass ratios.
A complementary view of these results is given by inspecting ``tomographic slices'' through these posteriors at different mass ratios.
Many studies primarily report one-dimensional trends in binary spins, mass ratios, or redshift evolution with mass; the tomographic slices below illustrate how such trends arise from the fundamentally two-dimensional structure described in Sect.~\ref{sec:results-alltypes}.
They will also allow us to inspect the precision of our posteriors more closely than two-dimensional maps permit.

\begin{figure*}
    \centering
    \includegraphics[width=0.95\textwidth]{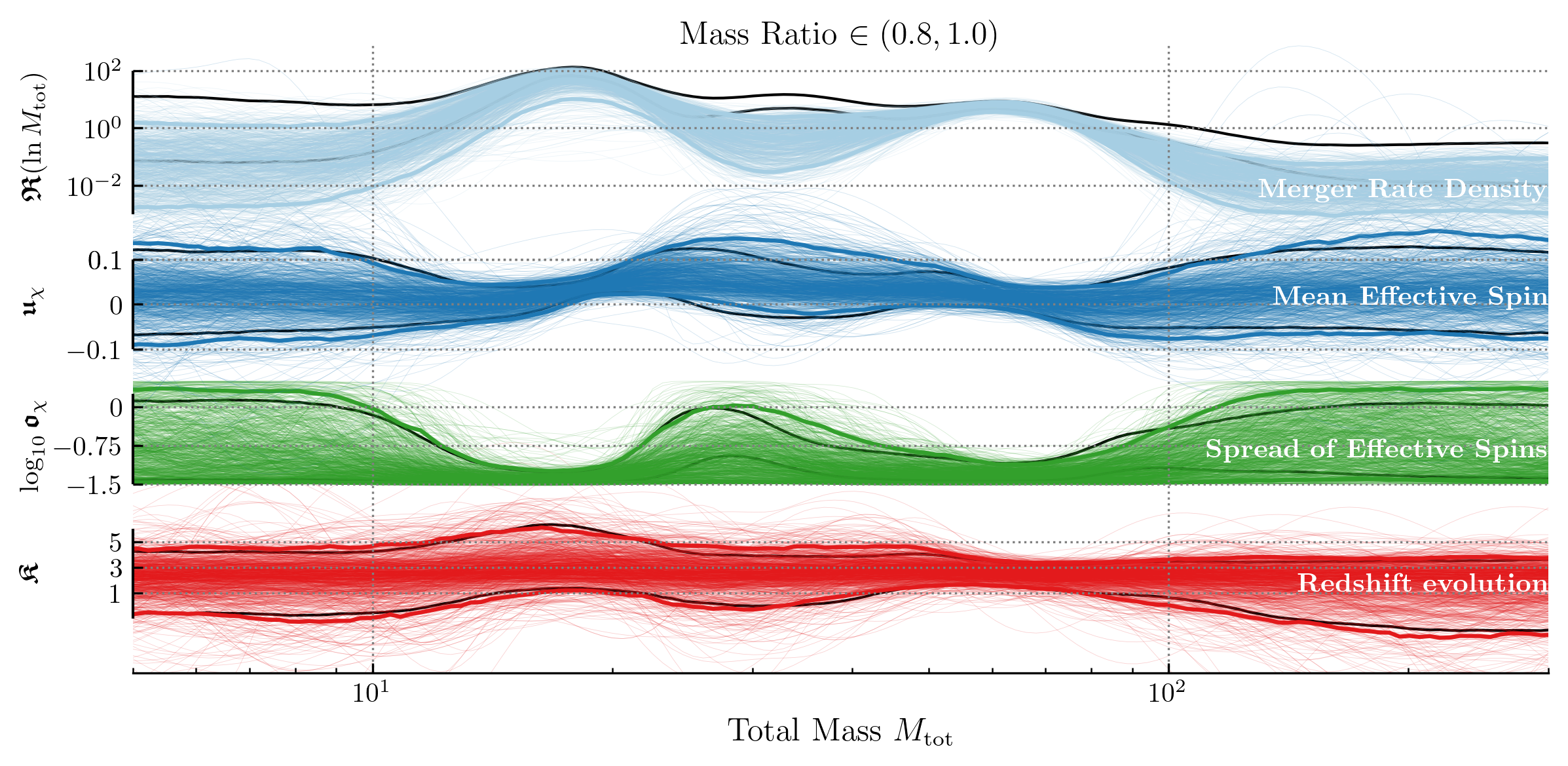}
    \caption{
    The binary merger rate density, mean effective spin, standard deviation of effective spins, and degree of redshift evolution in the merger rate, for binary black holes with mass ratios above $q=0.8$ and presented as a function of total mass.
    The merger rate is obtained by integrating Fig.~\ref{fig:mtot_q_2d} (after rerunning our hierarchical analysis with non-binary black holes excluded) over $0.8\leq q \leq 1$.
    The values of $\ugp_\chi$, $\ogp_\chi$, and $\Kgp$ shown are obtained by taking weighted averages of Figs.~\ref{fig:muChi_mtot_q_2d}--\ref{fig:kappa_mtot_q_2d} (regenerated with non-black holes excluded) over the same mass-ratio interval, weighted by the black hole merger rate at each point.
    Each thin colored trace shows the result of a single draw from our posterior, while thick traces indicate $90\%$ credible bounds as a function of total mass.
    For reference, solid black lines correspond to $90\%$ credible bounds integrating or averaging over \textit{all} mass ratios.
    }
    \label{fig:qA}
\end{figure*}
\begin{figure*}
    \centering
    \includegraphics[width=0.95\textwidth]{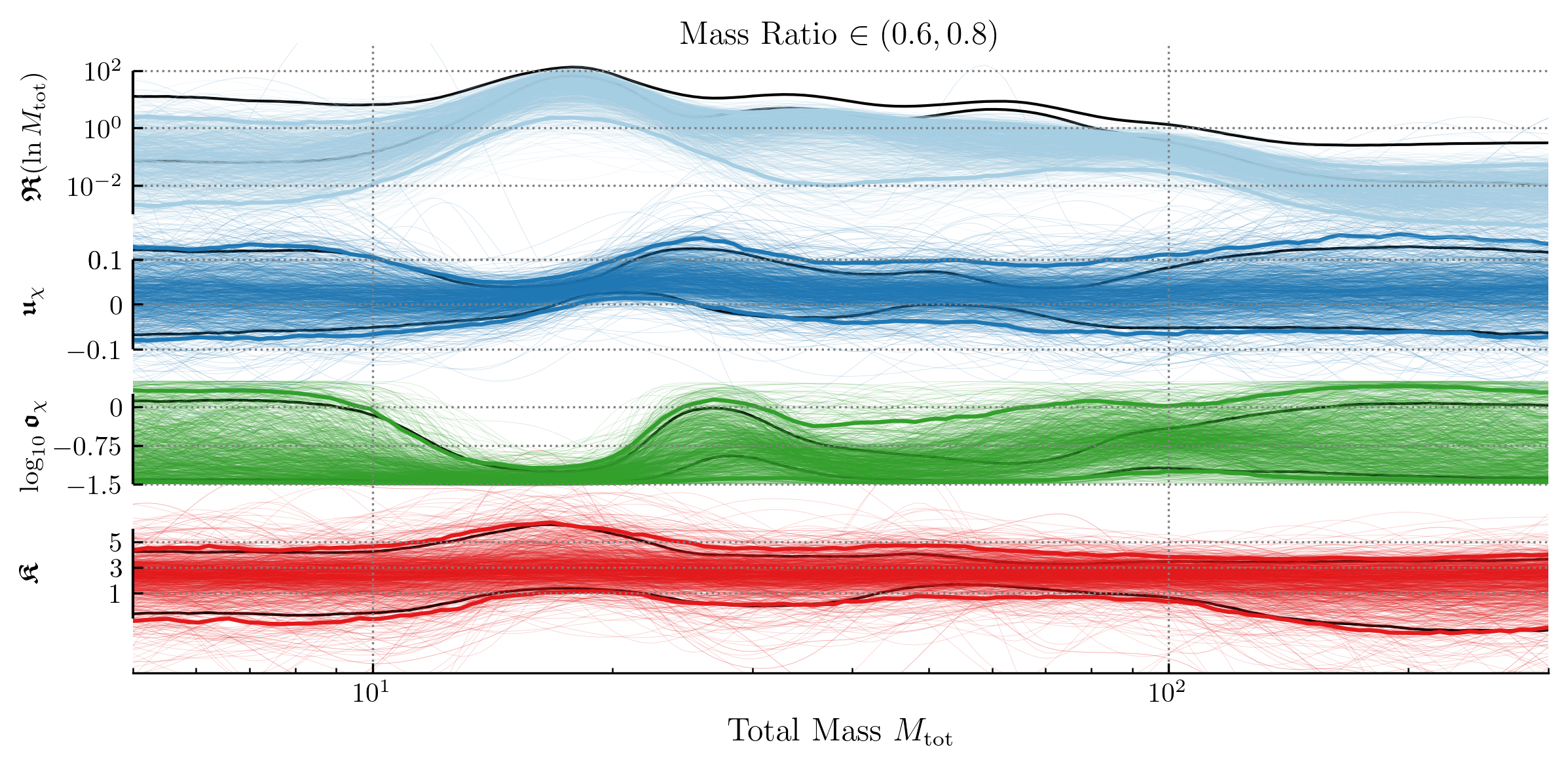}
    \caption{
    As in Fig.~\ref{fig:qA}, but integrated/averaged across the mass ratio range $0.6 \leq q \leq 0.8$.
    }
    \label{fig:qB}
\end{figure*}
\begin{figure*}
    \centering
    \includegraphics[width=0.95\textwidth]{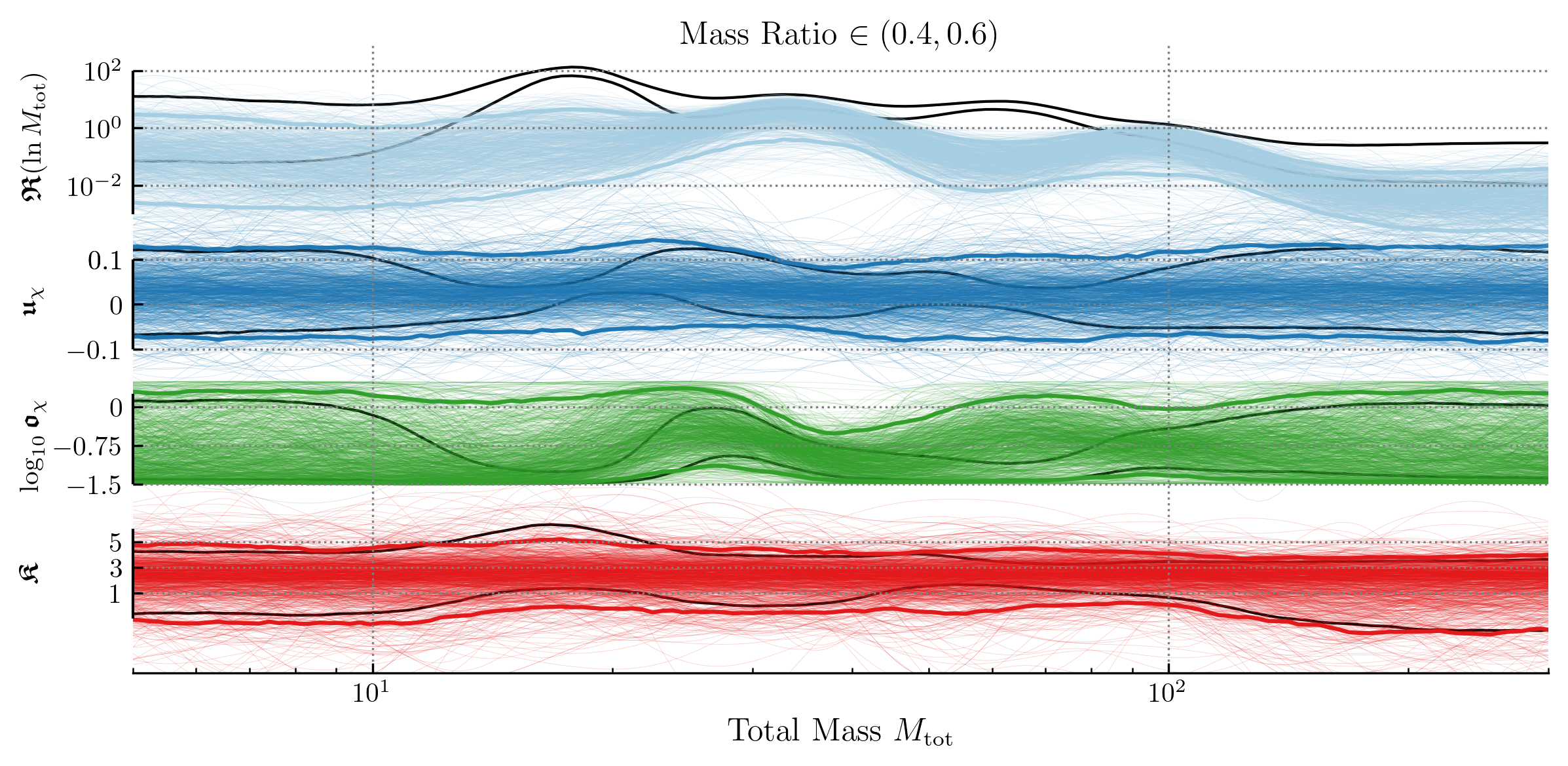}
    \caption{
    As in Fig.~\ref{fig:qA}, but integrated/averaged across the mass ratio range $0.4 \leq q \leq 0.6$.
    In this mass ratio range, we now predominantly see peaks in the merger rate at $M_\mathrm{tot} \approx 30\,M_\odot$ and $100\,M_\odot$, corresponding to the unequal mass ``mixed sequence'' visible in Fig~\ref{fig:mtot_q_2d}.
    These are accompanied by a statistically significant broadening in the effective spin distribution; also see Fig.~\ref{fig:qD} below.
    }
    \label{fig:qC}
\end{figure*}
\begin{figure*}
    \centering
    \includegraphics[width=0.95\textwidth]{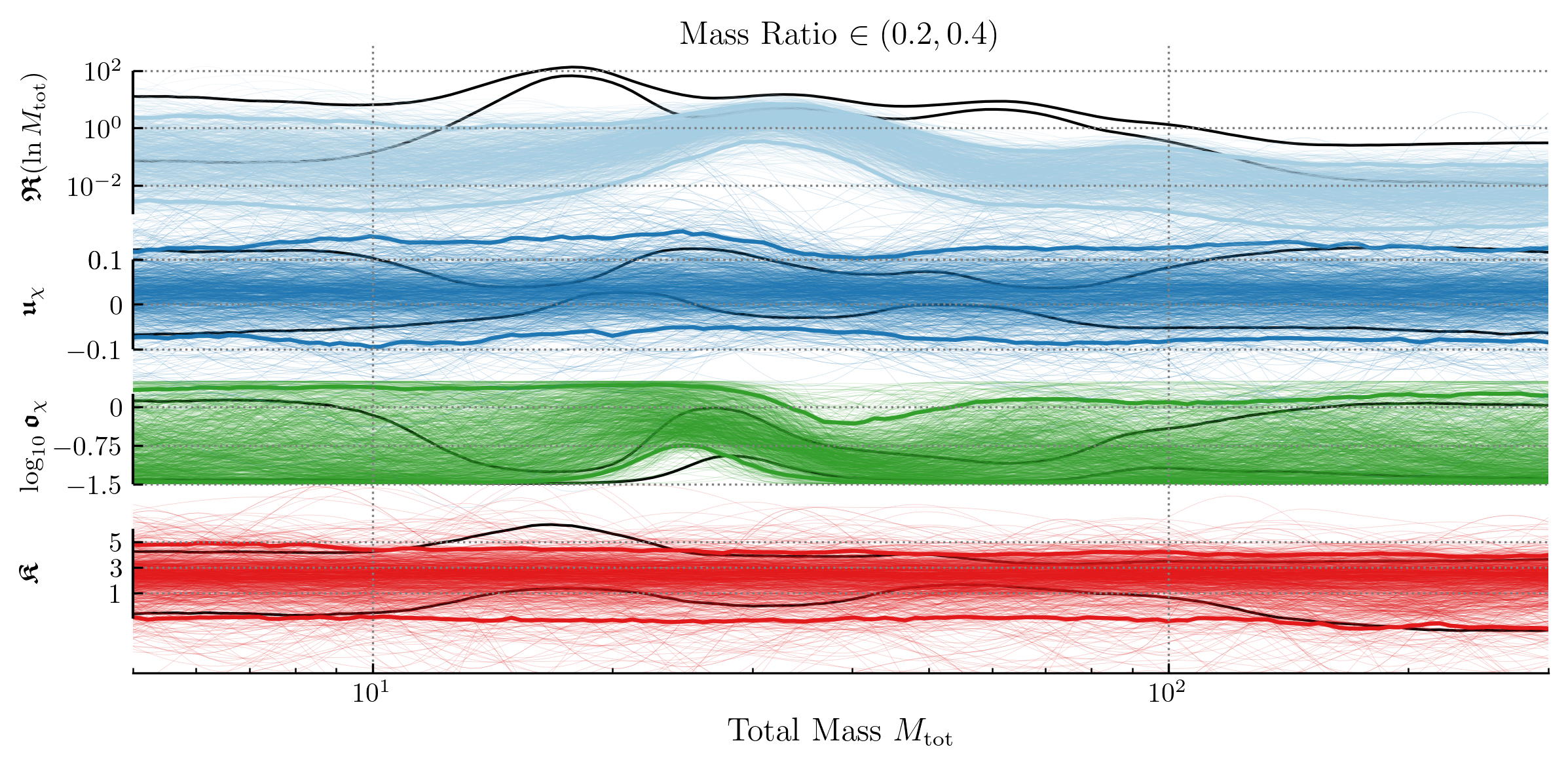}
    \caption{
    As in Fig.~\ref{fig:qA}, but integrated/averaged across the mass ratio range $0.2 \leq q \leq 0.4$.
    }
    \label{fig:qD}
\end{figure*}
\begin{figure*}
    \centering
    \includegraphics[width=0.95\textwidth]{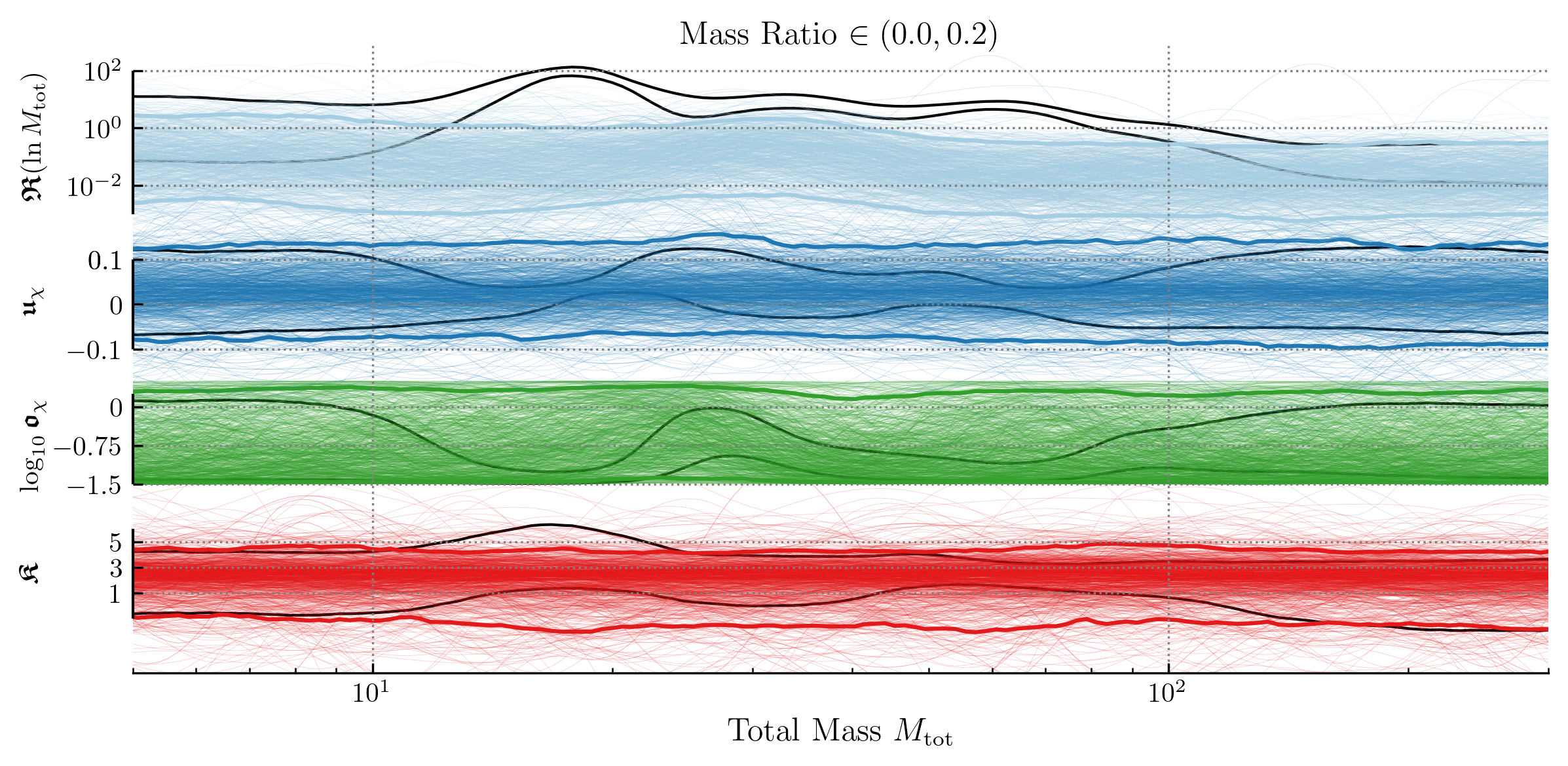}
    \caption{
    As in Fig.~\ref{fig:qA}, but integrated/averaged across the mass ratio range $q\leq 0.2$.
    Results in this mass ratio range are almost entirely prior-dominated.
    }
    \label{fig:qE}
\end{figure*}

Because fairly little posterior information is available for low mass binaries (i.e. the lowest-mass features in the twin and mixed sequences), where observational selection effects are strongest, here we restrict only to the bulk binary black hole population, showing results obtained after having removed eight events identified as binary neutron stars, neutron star-black hole binaries, or population outliers; see Sect.~\ref{sec:rff-methods:data} for an exact list.
Neglecting these events does not notably affect conclusions below, and allows us to zoom in and more closely inspect well-measured features of interest among the bulk black hole population.

Figures~\ref{fig:qA} through \ref{fig:qE} show $\Rgp$,  $\ugp_\chi$, $\log_{10}\ogp_\chi$, and $\Kgp$ as a function of total mass $M_\mathrm{tot}$, broken down across five distinct mass ratio bins spanning $0 \leq q \leq 1$.
In each figure, the binary merger rate is integrated across the mass ratio bin of interest:
    \begin{equation}
    \Rgp(\ln M_\mathrm{tot})
        = \int_{q_\mathrm{min}}^{q_\mathrm{max}}\Rgp(\ln M_\mathrm{tot}, q)\,dq.
    \end{equation}
For the three remaining hyperparameters, we show a merger rate-weighted average of that parameter across the given mass ratio bin.
For example, in the second row of each figure we plot
    \begin{equation}
    \langle \ugp_\chi (\ln M_\mathrm{tot})\rangle
        = \frac{\int_{q_\mathrm{min}}^{q_\mathrm{max}}
        \ugp_\chi (\ln M_\mathrm{tot}, q)\,\Rgp(\ln M_\mathrm{tot}, q)\, dq}
        {\int_{q_\mathrm{min}}^{q_\mathrm{max}}
        \Rgp(\ln M_\mathrm{tot}, q')\, dq'}.
    \label{eq:rate-weighting}
    \end{equation} 
In all figures, thin colored traces show results from individual posterior draws, while thick colored lines bound the central $90\%$ credible uncertainty on each parameter at the given total mass.
For reference, black lines show $90\%$ credible constraints on the hyperparameters \textit{fully integrated} over all mass ratios.

The upper rows of Figs.~\ref{fig:qA}--\ref{fig:qE} show our posterior on the integrated binary black hole merger rate as a function of total mass.
Three broad maxima can be seen in the fully-integrated merger rate, illustrating the various known or conjectured features in the black hole mass distribution, including overdensities at $m_1 \approx 10\,M_\odot$ and $35\,M_\odot$ (total masses of $20\,M_\odot$ and $60\,M_\odot$; \citealt{gwtc2-rnp,Sadiq2021,Edelman2022,Payne2022,Farah2023,Callister2024,gwtc3-rnp, gwtc4-rnp}) and the sometimes-reported tertiary ``bump'' at intermediate masses between these peaks~\citep{Tiwari2020,gwtc4-rnp,Toubiana2023,Legred2026}.
As one moves through Figs.~\ref{fig:qA}--\ref{fig:qE}, we clearly see that this structure in the marginal rate is arising from overdensities in the twin and mixed sequences that trade prominence at different mass ratios.
At $q\geq 0.8$, only the two well-studied peaks in the black hole mass spectrum are visible.
Moving down towards $0.4\leq q \leq 0.6$, however, these vanish and are instead replaced with possible maxima at $M_\mathrm{tot} \approx 30\,M_\odot$ and $100\,M_\odot$ -- the features identified as defining the mixed sequence of Fig.~\ref{fig:mtot_q_2d}.

The locations of features in the merger rate can be directly compared with those of transitions in $\ugp_\chi$ and $\ogp_\chi$.
Figure~\ref{fig:qA} illustrates that effective spins within the $\sim60\,M_\odot$ peak are tightly distributed about zero:
at $M_\mathrm{tot} = 60\,M_\odot$, we have $\ugp_\chi = \MuChiSixtyMedian^{+\MuChiSixtyUpperError}_{-\MuChiSixtyLowerError}$ and $\ogp_\chi \leq \SigChiSixtyUpperLim$ at $90\%$ credibility.
Near the $M_\mathrm{tot}\sim 20\,M_\odot$ peak, the effective spin distribution is again constrained to be narrow but, in contrast, confidently and preferentially positive.
At $M_\mathrm{tot} = 20\,M_\odot$, for example, we have $\ogp_\chi \leq \SigChiTwentyUpperLim$ and $\ugp_\chi = \MuChiTwentyMedian^{+\MuChiTwentyUpperError}_{-\MuChiTwentyLowerError}$.
Fig.~\ref{fig:qA} also suggests that mean effective spins rise \textit{within and across} this low mass peak, as reported by~\citet{Sadiq2025}.
A least squares fit to the slope of $\ugp_\chi$ between $15\,M_\odot \leq M_\mathrm{tot} \leq 25\,M_\odot$ yields a positive slope $\MuChiProbPositiveSlope\%$ of the time, suggesting that this trend is favored but not necessarily required.

As we move to increasingly unequal mass ratios in Figs.~\ref{fig:qB}, \ref{fig:qC}, and \ref{fig:qD}, the features at $M_\mathrm{tot} \approx20\,M_\odot$ and $60\,M_\odot$ largely vanish.
Within Fig.~\ref{fig:qC}, at mass ratios $0.4 \leq q \leq 0.6$, we instead see the emergence of the $M_\mathrm{tot} \approx 30\,M_\odot$ and $100\,M_\odot$ peaks associated with the mixed sequence.
In these regions, posteriors on the mean effective spins have become broad and somewhat uninformative between $-0.1 \leq \ugp_\chi \leq 0.1$.
Instead, it is the \textit{width} of the spin distribution that is better constrained away from zero, as seen most prominently in Fig.~\ref{fig:qD}.
Several recent studies have identified broadening of the binary black hole effective spin distribution at moderately ($20\,M_\odot \lesssim M_\mathrm{tot} \lesssim 40\,M_\odot$) and high  ($M_\mathrm{tot}\approx 80\,M_\odot$) masses~\citep{Tong2025,Antonini2025b,Antonini2025,Sadiq2025,Flanagan2026a, Flanagan2026b,Plunkett2026}.
Our results show that this behavior can be concretely attributed to the mixed sequence of black hole mergers becoming dominant in these intervals.

The largest lower limit on the width of the effective spin distribution does not occur directly at $M_\mathrm{tot} \approx 30\,M_\odot$, where the merger rate possibly peaks.
Instead, in Fig.~\ref{fig:qD} the best bound occurs at $M_\mathrm{tot} = \SigChiThirtyLowerLimLocation\,M_\odot$, where we infer $\ogp_\chi\geq \SigChiThirtyLowerLim$ at $90\%$ credibility.
Whether the width of the effective spin distribution and the merger rate truly peak at different mass scales, or if this purely reflects persisting measurement uncertainty, remains to be determined.

The final row in each of Figs.~\ref{fig:qA}-\ref{fig:qE} shows posterior constraints on the redshift evolution index $\Kgp$ in each respective mass ratio range.
Consistent with Fig.~\ref{fig:kappa_mtot_q_2d}, we see no indication of systematic variability of this parameter, across either mass or mass ratio; in each figure, a horizontal line (no evolution) is permitted by the posterior.
The main feature we instead see is varying levels of precision across different masses and mass ratios, with the tightest constraints coinciding with the $M_\mathrm{tot} \approx 60\,M_\odot$ peak near mass ratios of unity (Fig.~\ref{fig:qA}).

\section{Overdensities and underdensities?}
\label{sec:blobs}

\begin{figure*}
    \centering
    \includegraphics[width=0.85\textwidth]{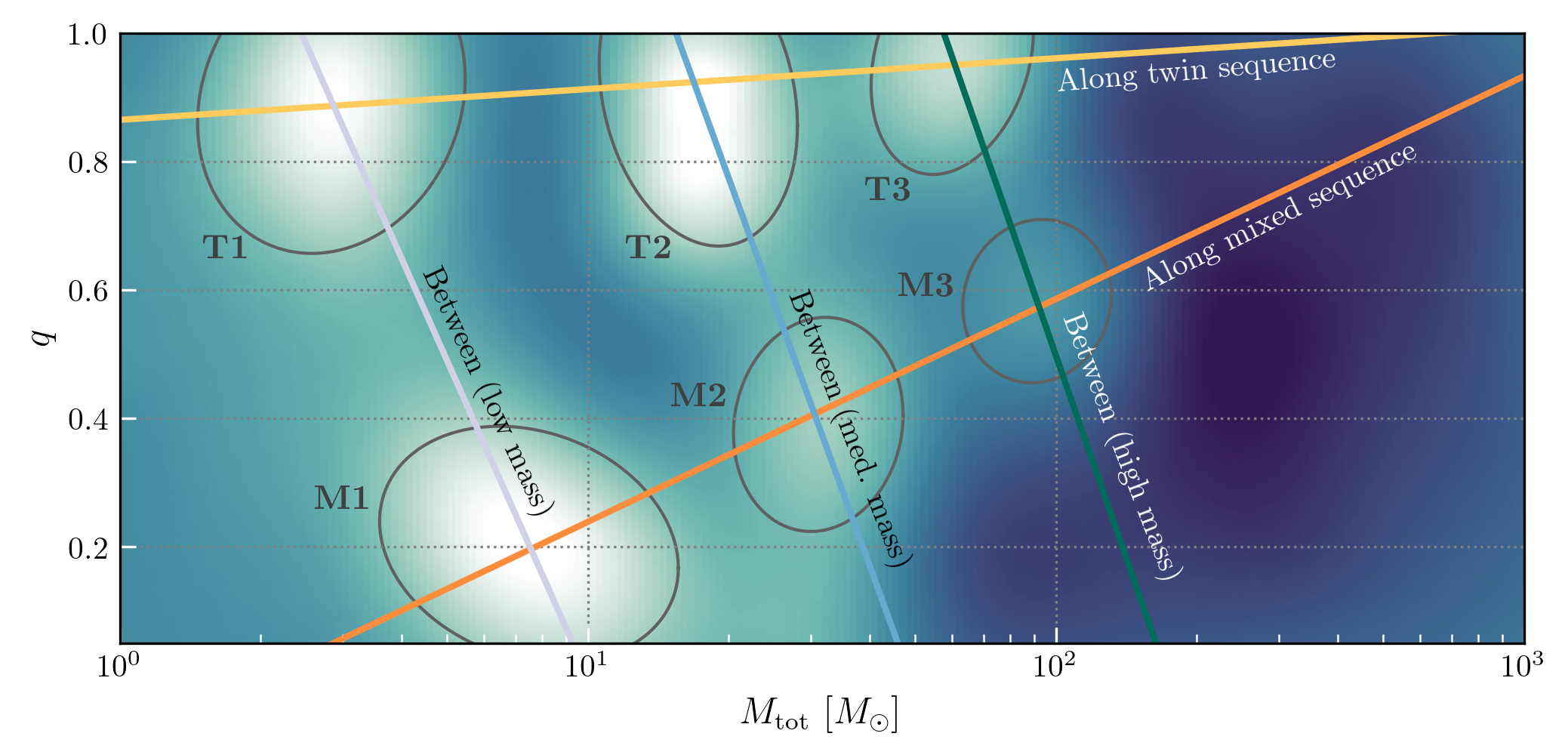}
    \caption{
    Schematic illustrating the specific regions of interest along the twin and mixed sequences, in which Fig.~\ref{fig:mtot_q_2d} is suggestive of overdensities or other features in the binary merger rate.
    Posteriors on the merger rate along each line are shown in Fig.~\ref{fig:rates-lines}, while posteriors describing the effective spin and redshift distributions of each region are shown in Figs.~\ref{fig:blob_xeff} and \ref{fig:blob_kappa}.
    }
    \label{fig:blob_names}
\end{figure*}

Thus far, we have globally examined the mass- and mass-ratio dependent rates, spins, and redshifts of compact binary mergers, both by global inspection of these parameters (Sect.~\ref{sec:results-alltypes}) or via ``tomography'' -- scanning through posteriors integrated across different mass ratio intervals (Sect.~\ref{sec:bbh-tomography}).
These efforts visually suggest the presence of six overdensities in the mass plane: three along the twin sequence and three along the mixed sequence.
In Fig.~\ref{fig:blob_names}, we show six elliptical contours tracing each possible overdensity.
The centers of each ellipse correspond to the local maxima in the median inferred rate $\Rgp(\ln M_\mathrm{tot}, q)$, and their shapes are obtained by numerically calculating the variance and covariance of $\ln M_\mathrm{tot}$ and $q$ about each maximum (precise definitions are given in App.~\ref{app:blob-definitions}).
For brevity, we refer to the three possible overdensities along the twin sequence as regions ``T1,'' ``T2,'' and ``T3'' and those along the mixed sequence as ``M1,'' ``M2,'' and ``M3.''
Regions T2 and T3 correspond to the ``low-mass'' and ``diagonal'' components of~\citet{Guttman2026}, respectively, while regions M2 and M3 correspond to their ``horizontal'' and ``high-mass'' components.

\subsection{Overdensities along the twin and mixed sequences}
\label{sec:blobs:overdensities}

\begin{figure*}
    \centering
    \includegraphics[width=0.95\textwidth]{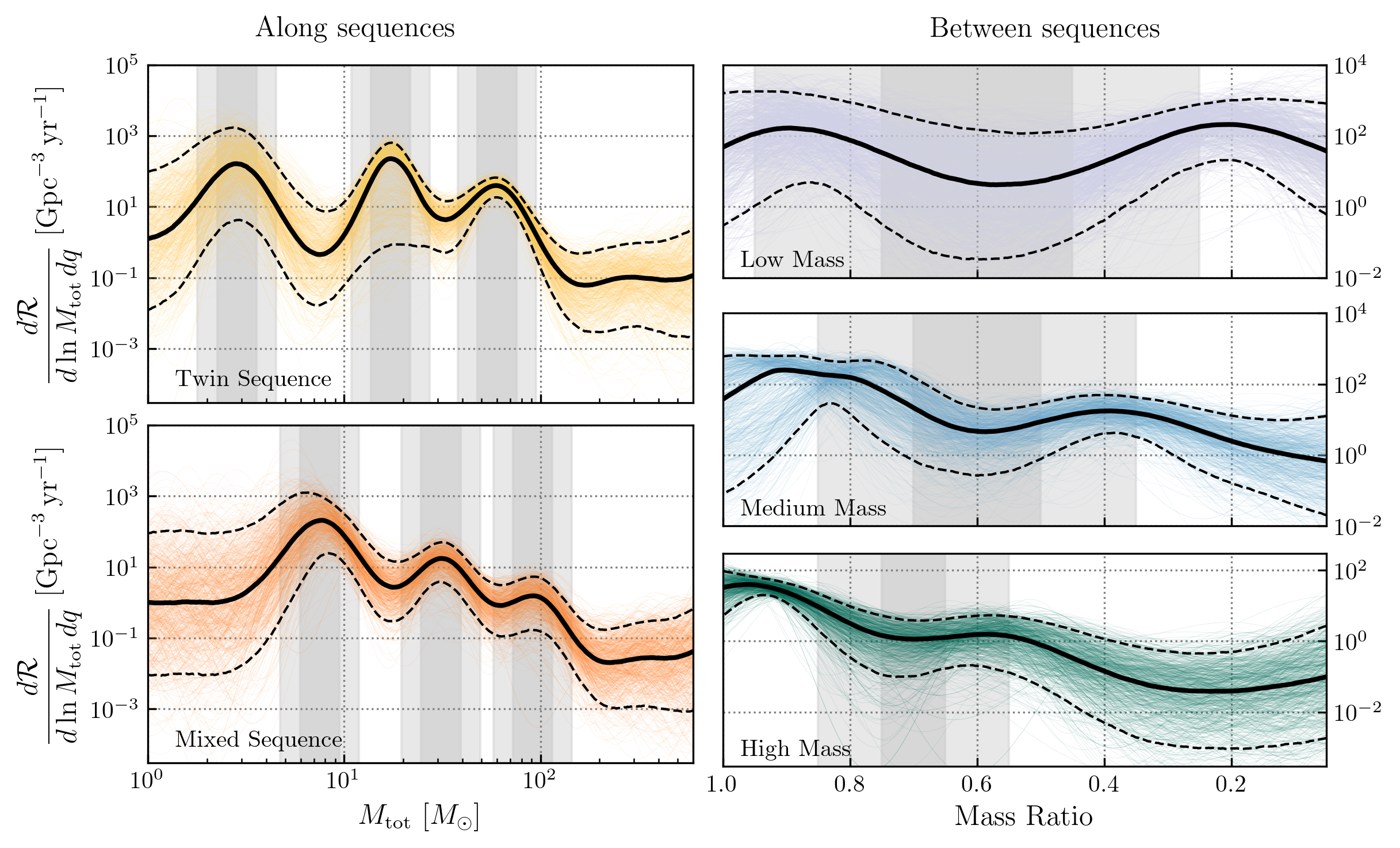}
    \caption{
    Posteriors on the compact binary merger rates along the lines defined in Fig.~\ref{fig:blob_names} above.
    In all cases, colored traces show results from individual posterior draws, solid black lines show posterior medians, and dashed black lines denote $90\%$ credible bounds.
    Vertical gray bands mark the regions over which we compare averaged merger rates in order to assess evidence for local minima or maxima in the merger rate.
    The left-hand column illustrates the merger rate taken along the twin and mixed sequences; the significances of visible overdensities are discussed in Sect.~\ref{sec:blobs:overdensities}.
    The right-hand column, in contrast, shows the merger rate along lines \textit{between} the twin and mixed sequences.
    Evidence for possible underdensities along these lines is discussed in Sect.~\ref{sec:blobs:underdensities}.
    }
    \label{fig:rates-lines}
\end{figure*}

\begin{table*}[]
    \setlength{\tabcolsep}{4pt}
    \renewcommand{\arraystretch}{1}
    \centering
    \caption{
    Summary statistics used to assess evidence for local maxima in the merger rates along the twin and mixed sequences; see the left-hand column of Fig.~\ref{fig:rates-lines}.
    As discussed in Sect.~\ref{sec:blobs:overdensities}, significances of possible maxima are assessed by comparing merger rates averaged across three windows surrounding each location of interest.
    The second through fourth columns define these windows.
    Window boundaries are chosen such that central windows about regions T1 and M1 have identically logarithmic width, as do windows about T2/T3 and M2/M3.
    Flanking windows each are half as wide (on a logarithmic scale) as their respective central windows.
    The final three columns show the fraction of posterior samples in which averaged merger rates are higher in the central window than in the lower-mass window [$P(\mathrm{Falling\,below})$], higher in the central window than in the higher-mass window [$P(\mathrm{Falling\,above})$], and higher in the central window than in \textit{both} flanking windows [$P(\mathrm{Local\,maximum})$].
    }
    \begin{tabular}{r | c c c | c c c}
    \hline \hline
    Region
        & Window Below
        & Central Window
        & Window Above
        & $P(\mathrm{Dropping\,left})$
        & $P(\mathrm{Local\,maximum})$
        & $P(\mathrm{Dropping\,right})$\\
    \hline
    T1
        & $\TOneWindowA$--$\TOneWindowB\,M_\odot$
        & $\TOneWindowB$--$\TOneWindowC\,M_\odot$
        & $\TOneWindowC$--$\TOneWindowD\,M_\odot$
        & $\TOneProbRising\%$
        & $\TOneProbPeak\%$
        & $\TOneProbFalling\%$
        \\
    T2
        & $\TTwoWindowA$--$\TTwoWindowB\,M_\odot$
        & $\TTwoWindowB$--$\TTwoWindowC\,M_\odot$
        & $\TTwoWindowC$--$\TTwoWindowD\,M_\odot$
        & $\TTwoProbRising\%$
        & $\TTwoProbPeak\%$
        & $\TTwoProbFalling\%$
        \\
    T3
        & $\TThreeWindowA$--$\TThreeWindowB\,M_\odot$
        & $\TThreeWindowB$--$\TThreeWindowC\,M_\odot$
        & $\TThreeWindowC$--$\TThreeWindowD\,M_\odot$
        & $\TThreeProbRising\%$
        & $\TThreeProbPeak\%$
        & $>99\%$
        \\
    \hline
    M1
        & $\MOneWindowA$--$\MOneWindowB\,M_\odot$
        & $\MOneWindowB$--$\MOneWindowC\,M_\odot$
        & $\MOneWindowC$--$\MOneWindowD\,M_\odot$
        & $\MOneProbRising\%$
        & $\MOneProbPeak\%$
        & $\MOneProbFalling\%$
        \\
    M2
        & $\MTwoWindowA$--$\MTwoWindowB\,M_\odot$
        & $\MTwoWindowB$--$\MTwoWindowC\,M_\odot$
        & $\MTwoWindowC$--$\MTwoWindowD\,M_\odot$
        & $\MTwoProbRising\%$
        & $\MTwoProbPeak\%$
        & $\MTwoProbFalling\%$
        \\
    M3
        & $\MThreeWindowA$--$\MThreeWindowB\,M_\odot$
        & $\MThreeWindowB$--$\MThreeWindowC\,M_\odot$
        & $\MThreeWindowC$--$\MThreeWindowD\,M_\odot$
        & $\MThreeProbRising\%$
        & $\MThreeProbPeak\%$
        & $\MThreeProbFalling\%$
        \\
    \hline
    \hline
    \end{tabular}
    \label{tab:p-peaks}
\end{table*}

\begin{table*}[]
    \setlength{\tabcolsep}{4pt}
    \renewcommand{\arraystretch}{1}
    \centering
    \caption{
    As in Table~\ref{tab:p-peaks}, but now showing summary statistics used to assess evidence for local minima along lines \textit{between} the twin and mixed sequences.
    The second through fourth columns define shaded mass ratio intervals shown in the right-hand side of Fig.~\ref{fig:rates-lines}.
    The final three columns show the fraction of posterior samples in which averaged rates are smaller in the central mass ratio bin than lower-$q$ window [$P(\mathrm{Rising\,below})$], smaller in the central bin than in the higher-$q$ window [$P(\mathrm{Rising\,above})$], and smaller in the central bin than in \textit{both} adjacent bins [$P(\mathrm{Local\,minimum})$].
    When comparing to Fig.~\ref{fig:rates-lines}, note that the mass ratio axes of this figure are defined backwards, in order to match the orientation of Fig.~\ref{fig:blob_names}.
    }
    \begin{tabular}{r | c c c | c c c}
    \hline \hline
    Region
        & Lower-$q$ Window
        & Central Window
        & Higher-$q$ Window
        & $P(\mathrm{Rising\,below})$
        & $P(\mathrm{Local\,minimum})$
        & $P(\mathrm{Rising\,above})$\\
    \hline
    T1 to M1
        & $\GapOneWindowA$--$\GapOneWindowB$
        & $\GapOneWindowB$--$\GapOneWindowC$
        & $\GapOneWindowC$--$\GapOneWindowD$
        & $\GapOneProbFalling\%$
        & $\GapOneProbMin\%$
        & $\GapOneProbRising\%$
        \\
    T2 to M2
        & $\GapTwoWindowA$--$\GapTwoWindowB$
        & $\GapTwoWindowB$--$\GapTwoWindowC$
        & $\GapTwoWindowC$--$\GapTwoWindowD$
        & $\GapTwoProbFalling\%$
        & $\GapTwoProbMin\%$
        & $\GapTwoProbRising\%$
        \\
    T3 to M3
        & $\GapThreeWindowA$--$\GapThreeWindowB$
        & $\GapThreeWindowB$--$\GapThreeWindowC$
        & $\GapThreeWindowC$--$\GapThreeWindowD$
        & $\GapThreeProbFalling\%$
        & $\GapThreeProbMin\%$
        & $\GapThreeProbRising\%$
        \\
    \hline
    \hline
    \end{tabular}
    \label{tab:p-min}
\end{table*}

To what extent do the data actually support localized overdensities in these six regions?
To quantify this, we study our posterior on the merger rate calculated along the five lines in Fig.~\ref{fig:blob_names}.
Two lines are drawn along the twin and mixed sequences, fit to the three maxima of each, while three lines are drawn \textit{between} sequences to assess the degree of relative underdensities between these two structures.

The left-hand column of Fig.~\ref{fig:rates-lines} shows our posterior on the compact binary merger rate \textit{along} the twin and mixed sequences.
Individual colored traces show individual posterior draws.
The solid black lines indicate the median measured rate as a function of mass, while dashed curves show $90\%$ credible bounds.
To quantitatively assess evidence for local maxima, we compute and compare averaged merger rates across three intervals: one window centered at a possible peak location (dark grey vertical bands) and two windows on either side (light grey bands).
Precise definitions of all windows are given in Table~\ref{tab:p-peaks}.
All central windows have equal width (on a logarithmic scale), and flanking windows are each half as wide as their respective central windows.

We regard the data as indicating a local maximum when the averaged merger rate in the central window exceeds the averaged merger rate on either side.
The fraction of samples obeying this condition in each region is listed in Table~\ref{tab:p-peaks}.
Also listed are the probabilities that the merger rate drops to the left and/or right of each possible peak.
These are computed by demanding that averaged merger rates in central windows exceed that in the relevant adjacent window.

Along the twin sequence, region T3 (the traditional $m_1\approx 35\,M_\odot$ peak) is likely a legitimate local maximum, with $P(\mathrm{Local\,maximum}) = \TThreeProbPeak\%$.
The precise morphology of the merger rate around T1 and T2 is somewhat less clear.
The data favor a merger rate that decreases on either side of these possible features, but do not conclusively identify them as localized peaks.
At the lowest masses, below $M_\mathrm{tot} \approx 2\,M_\odot$,
$\TOneProbRising\%$ of samples show a merger rate that falls as we approach $1\,M_\odot$, but this may be due to the RFF GP prior returning to its mean in very low-mass regions with little data.
Our conclusions here run counter to recent work finidng diminished evidence for a maximum in the merger rate near $m_1\approx35\,M_\odot$~\citep{gwtc5-rnp}.
As discussed further in Sect.~\ref{sec:conclusions}, we attribute such diminished evidence to mismodeling of the fundamentally two-dimensional binary mass distribution. 

Along the mixed sequence, it is not clear if regions M1, M2, and M3 are best regarded as local maxima or as a sequence of descending ``steps'' towards lower merger rates.
We find posterior probabilities of $\MOneProbFalling\%$, $\MTwoProbFalling\%$, and $\MThreeProbFalling\%$ that the merger rate drops in the mass windows above regions M1, M2, and M3, respectively.
There is a $\MTwoProbPeak\%$ probability that region M2 is a proper local maximum, favored but not necessarily required by current data.
Local maxima in regions M1 and M3 are identified for $\MOneProbPeak\%$ and $\MThreeProbPeak\%$ of samples, respectively, leaving the natures of these features ambiguous.

\subsection{Underdensities between the twin and mixed sequences}
\label{sec:blobs:underdensities}

Figure~\ref{fig:mtot_q_2d} tentatively suggests that the twin and mixed sequences are separated by regions of relative underdensity.
To better assess whether or not this is the case, the right-hand column of Fig.~\ref{fig:rates-lines} shows our posterior on the merger rate along the three lines in Fig.~\ref{fig:blob_names} connecting \textit{between} the two sequences.
Merger rates are plotted as a function of mass ratio along each line; note that horizontal axes are reversed (high mass ratios on the left, small on the right) in order to match the line orientation in Fig.~\ref{fig:blob_names}.

We assess probabilities for gaps or underdensities by comparing averaged merger rates in sequential bins, similar to the method in Sect.~\ref{sec:blobs:overdensities} above.
We consider a posterior sample to exhibit a local minima or underdensity when the average merger rate across a central window is less than the averaged merger rate in both flanking windows.
The percentage of samples indicating local minima are quoted in Table~\ref{tab:p-min}, along with precise window definitions.
We also quote the percentage of samples in which the averaged merger rate rises as we move towards lower and/or higher values of $q$.

In all cases, we do not find significant evidence for local minima in the merger rate between the twin and mixed sequences.
In each region, the merger rate likely rises with increasing $q$ (toward the left in Fig.~\ref{fig:rates-lines}, but does not necessarily rise also with decreasing $q$ (toward the right).
It is therefore not clear whether we can confidently identify features along the mixed sequence with a set of distinct peaks at unequal mass ratios, or if they are better described as plateaus or inflection points.

\subsection{Spin \& redshift distributions along the twin and mixed sequences}

\begin{figure*}
    \centering
    \includegraphics[width=0.95\textwidth]{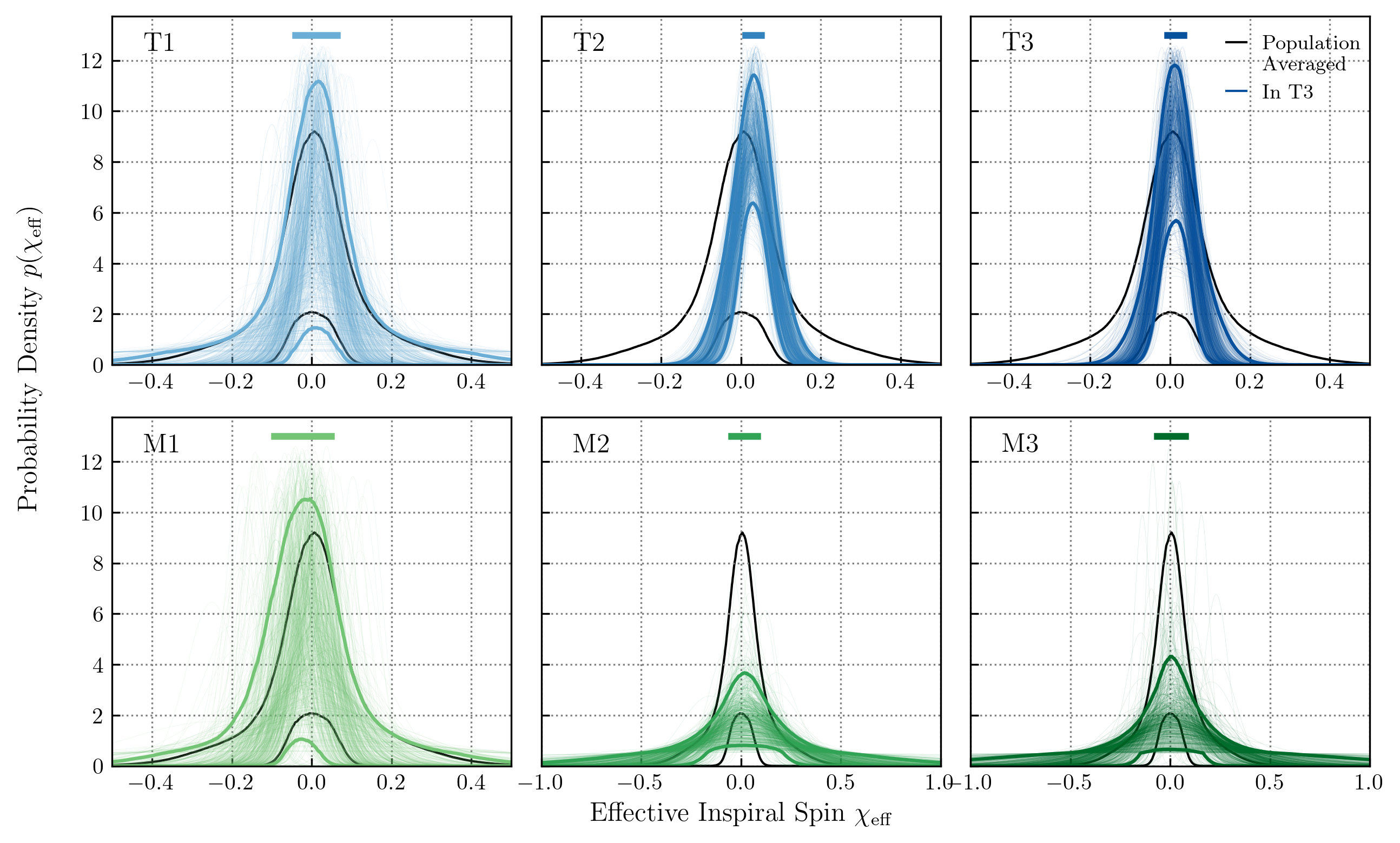}
    \caption{
    Posteriors on the distribution of effective inspiral spins integrated across each named region in Fig.~\ref{fig:blob_names}.
    In all panels, colored traces show individual posterior draws on $p(\chi_\mathrm{eff})$, while thick colored lines indicate $90\%$ credible bounds on this distribution.
    For reference, the black lines show $90\%$ credible bounds obtained when $p(\chi_\mathrm{eff})$ is fully averaged across all masses and mass ratios.
    The thick horizontal line segment above each distribution indicates our $90\%$ credible constraint on the \textit{mean} ($\ugp_\chi$) of each distribution.
    This mean is confidently non-zero when averaged across region T2, but consistent with zero for all other overdense regions.
    Note that the ``M2'' and ``M3'' spin distributions are plotted on a different horizontal scale than other panels, to accommodate their increased width.
    }
    \label{fig:blob_xeff}
\end{figure*}

\begin{figure}
    \centering
    \includegraphics[width=0.43\textwidth]{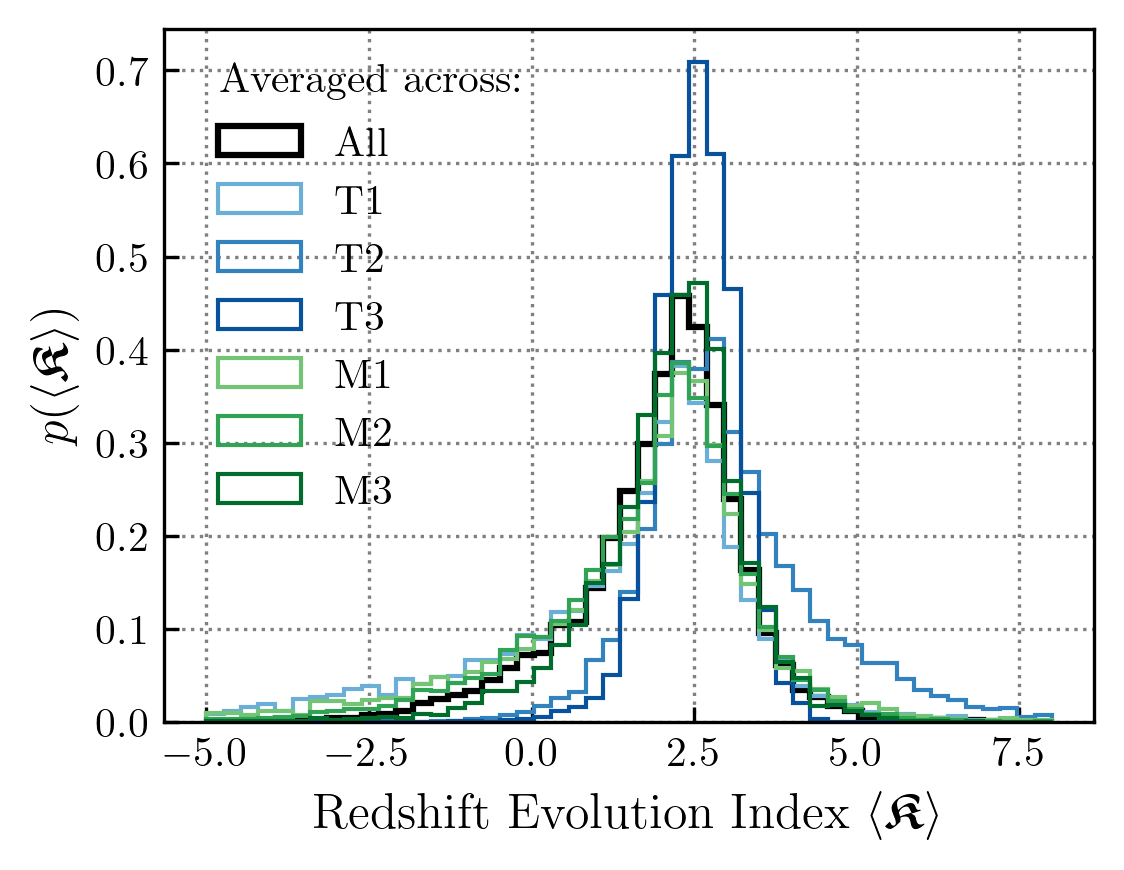}
    \caption{
    Posteriors on the redshift evolution index $\Kgp$ when averaged across every named region in Fig.~\ref{fig:blob_names}.
    Shown in black is the posterior on $\Kgp$ when averaged across \textit{all} masses and mass ratios.
    All posteriors are strongly overlapping, with no evidence that the rates of binary mergers in different overdensities evolve distinctly as a function of redshift.
    }
    \label{fig:blob_kappa}
\end{figure}

From Sect.~\ref{sec:blobs:underdensities}, it remains unclear whether the twin and mixed sequences can be cleanly separated as distinct overdensities in the two-dimensional mass plane, as assessed using merger rates alone.
These sequences are, however, strongly distinguished from one another when we additionally consider the character of binary spins; see Figs.~\ref{fig:muChi_mtot_q_2d} and \ref{fig:logsigChi_mtot_q_2d} in Sect.~\ref{sec:results-alltypes} and discussion throughout Sect.~\ref{sec:bbh-tomography}.
Accordingly, we can more closely inspect the spin and redshift distributions of binaries falling within regions T1, T2, and T3 along the twin sequence and regions M1, M2, and M3 along the mixed sequence.

\begin{table}[]
    \setlength{\tabcolsep}{4pt}
    \renewcommand{\arraystretch}{1.05}
    \centering
    \caption{
    Mean and width of the effective spin distributions measured within each named region in Fig.~\ref{fig:blob_names}.
    Measurements quote medians and central $90\%$ credible intervals.
    For cases where only upper limits can be quoted on standard deviation parameters, we quote $90\%$ credible upper limits.
    }
    \begin{tabular}{r | c c}
    \hline \hline
    Region
        & Mean Effective Spin
        & Standard Deviation \\
    \hline
    T1
        & $\ClusterTOneMeanMMedian^{+\ClusterTOneMeanMHighError}_{-\ClusterTOneMeanMLowError}$
        & $\leq \ClusterTOneSigmaUpperLimit$ \\
    T2
        & $\ClusterTTwoMeanMMedian^{+\ClusterTTwoMeanMHighError}_{-\ClusterTTwoMeanMLowError}$
        & $\leq \ClusterTTwoSigmaUpperLimit$ \\
    T3
        & $\ClusterTThreeMeanMMedian^{+\ClusterTThreeMeanMHighError}_{-\ClusterTThreeMeanMLowError}$
        & $\leq \ClusterTThreeSigmaUpperLimit$ \\
    M1
        & $\ClusterMOneMeanMMedian^{+\ClusterMOneMeanMHighError}_{-\ClusterMOneMeanMLowError}$
        & $\leq \ClusterMOneSigmaUpperLimit$ \\
    M2
        & $\ClusterMTwoMeanMMedian^{+\ClusterMTwoMeanMHighError}_{-\ClusterMTwoMeanMLowError}$
        & $\ClusterMTwoSigMMedian^{+\ClusterMTwoSigMHighError}_{-\ClusterMTwoSigMLowError}$ \\
    M3
        & $\ClusterMThreeMeanMMedian^{+\ClusterMThreeMeanMHighError}_{-\ClusterMThreeMeanMLowError}$
        & $\ClusterMThreeSigMMedian^{+\ClusterMThreeSigMHighError}_{-\ClusterMThreeSigMLowError}$ \\
    \hline
    \hline
    \end{tabular}
    \label{tab:blob-spins}
\end{table}

In Fig.~\ref{fig:blob_xeff}, we show inferred posteriors on the effective spin distributions averaged across each of the six elliptical regions in Fig.~\ref{fig:rates-lines}.
Each colored trace corresponds to a single draw from our posterior; for every such draw, the effective spin distribution is defined using a rate-weighted mean $\langle \ugp_\chi\rangle$ and standard deviation $\langle \ogp_\chi\rangle$ (as in Eq.~\eqref{eq:rate-weighting}), averaged across the region of interest.
Above each effective spin distribution is a colored horizontal bar.
This bar indicates our $90\%$ credible bounds on the location of the distribution's mean value, in order to help assess whether each distribution is consistent with isotropy ($\langle \ugp_\chi\rangle = 0$) or not ($\langle \ugp_\chi\rangle \ne 0$).
For reference, $90\%$ credible bounds on the effective spin distribution when integrated across \textit{all} compact binaries are shown via solid black curves.
This fully-integrated effective spin distribution closely matches the spin distribution from region T1 alone.
This is expected, since the merger rate in region T1 is high and thus dominates the overall rate-weighted integration.

Each resulting effective spin distribution adheres to one of three different morphologies:
    \begin{enumerate}
    \item \textit{Narrow and possibly centered at $\chi_\mathrm{eff} = 0$}.
        This describes the effective spin morphologies in regions T1, T3, and M1.
        $90\%$ credible bounds on the mean spins in these regions are listed in Table~\ref{tab:blob-spins}, together with $90\%$ credible upper limits on the standard deviations of the effective spin distributions.
        For all three regions, our posterior on $\ogp_\chi$ peaks strongly at the lower bound on our prior, such that these spin distributions are statistically indistinguishable from delta functions at $\chi_\mathrm{eff} =0$.
    \item \textit{Narrow but centered at $\chi_\mathrm{eff} > 0$.}
        Region T2 has a very narrow effective spin distribution, again statistically indistinguishable from a delta function.
        However, its mean is confidently shifted towards positive values, following the behavior previously seen in Fig.~\ref{fig:qA}.
    \item \textit{Broad and isotropic.}
        Regions M2 and M3, in contrast, are confidently inferred to have broad effective spin distributions, with widths bounded away from zero.
        These effective spin distributions are consistent with isotropy, with mean values that are consistent in both cases with zero.
    \end{enumerate}

Figure~\ref{fig:blob_kappa} shows, in turn, posteriors on the redshift evolution index $\Kgp$ averaged across each of the six overdensities of interest.
Although the precision of these measurements varies from region to region, all posteriors are strongly overlapping and offer no evidence that different regions exhibit different redshift dependence in their merger rates.
This follows from the results seen in Secs.~\ref{sec:results-alltypes} and \ref{sec:bbh-tomography}, in which we found no sign that $\Kgp$ is required to vary across the plane of compact binary masses.

\section{Associations with Gravitational-Wave Events}
\label{sec:events}

Having defined the characteristic mass regions in Fig.~\ref{fig:blob_names}, we can ask which specific gravitational-wave events are most strongly associated with these different features.
For every observed compact binary, we compute the probabilities that it arose from each of these six regions, marginalizing over both the uncertain properties of the binary and our posterior uncertainties on the inferred population itself; see App.~\ref{app:blob-definitions} for further details.
This process is informed not just by the masses of a given binary, but additionally by its measured spin and redshift and their consistency with the spin and redshift distributions inferred within each region.

A significant majority of compact binary detections are strongly associated with regions T2 and T3 along the twin sequence; these regions house now-``vanilla'' black holes like GW150914.
Of the 267 total events comprising the dataset analyzed, $\ClusterTTwoCounts$ and $\ClusterTThreeCounts$ have membership probabilities for regions T2 and T3, respectively, that exceed $50\%$.
Among these, a subset of $\ClusterTTwoCountsStrong$ and $\ClusterTThreeCountsStrong$ events have membership probabilities exceeding $90\%$ for T2 and T3, respectively.
Here, we instead focus on highlighting which events fall \textit{outside} of these two heavily represented regions.
Table~\ref{tab:TM-members} provide lists of events strongly associated with regions T1, M1, M2, and M3.
We show all events whose membership probabilities for these regions exceed $50\%$; those whose membership probabilities exceed $90\%$ are further highlighted via bold text.

\begin{table}[]
    \setlength{\tabcolsep}{6pt}
    \renewcommand{\arraystretch}{1}
    \centering
    \caption{
    Gravitational-wave detections strongly associated with the mass regions T1, M1, M2, and M3 in Fig.~\ref{fig:blob_names}.
    We list all events whose probability of arising in these regions exceeds $50\%$.
    Events whose membership probabilities exceed $90\%$ are bolded.
    }
    \begin{tabular}{r | l}
    \hline \hline
    Event
        & Probability \\
    \hline
    \multicolumn{2}{c}{\textit{Region T1}} \\
    \hline
    \textbf{\ClusterTOneEventAName} & \textbf{\ClusterTOneEventAProb} \\
    \ClusterTOneEventBName & \ClusterTOneEventBProb \\
    \hline
    \multicolumn{2}{c}{\textit{Region M1}} \\
    \hline
    \textbf{\ClusterMOneEventAName} & \textbf{\ClusterMOneEventAProb} \\
    \textbf{\ClusterMOneEventBName} & \textbf{\ClusterMOneEventBProb} \\
    \textbf{\ClusterMOneEventCName} & \textbf{\ClusterMOneEventCProb} \\
    \textbf{\ClusterMOneEventDName} & \textbf{\ClusterMOneEventDProb} \\
    \ClusterMOneEventEName & \ClusterMOneEventEProb \\
    \hline
    \multicolumn{2}{c}{\textit{Region M2}} \\
    \hline
    \textbf{\ClusterMTwoEventAName} & \textbf{\ClusterMTwoEventAProb} \\
    \ClusterMTwoEventBName & \ClusterMTwoEventBProb \\
    \ClusterMTwoEventCName & \ClusterMTwoEventCProb \\
    \ClusterMTwoEventDName & \ClusterMTwoEventDProb \\
    \ClusterMTwoEventEName & \ClusterMTwoEventEProb \\
    \ClusterMTwoEventFName & \ClusterMTwoEventFProb \\
    \ClusterMTwoEventGName & \ClusterMTwoEventGProb \\
    \ClusterMTwoEventHName & \ClusterMTwoEventHProb \\
    \ClusterMTwoEventIName & \ClusterMTwoEventIProb \\
    \textbf{\ClusterMTwoEventJName} & \textbf{\ClusterMTwoEventJProb} \\
    \textbf{\ClusterMTwoEventKName} & \textbf{\ClusterMTwoEventKProb} \\
    \ClusterMTwoEventLName & \ClusterMTwoEventLProb \\
    \hline
    \multicolumn{2}{c}{\textit{Region M3}} \\
    \hline
    \ClusterMThreeEventAName & \ClusterMThreeEventAProb \\
    \ClusterMThreeEventBName & \ClusterMThreeEventBProb \\
    \ClusterMThreeEventCName & \ClusterMThreeEventCProb \\
    \ClusterMThreeEventDName & \ClusterMThreeEventDProb \\
    \ClusterMThreeEventEName & \ClusterMThreeEventEProb \\
    \ClusterMThreeEventFName & \ClusterMThreeEventFProb \\
    \ClusterMThreeEventGName & \ClusterMThreeEventGProb \\
    \hline
    \hline
    \end{tabular}
    \label{tab:TM-members}
\end{table}

\begin{table}[t]
    \setlength{\tabcolsep}{6pt}
    \renewcommand{\arraystretch}{1}
    \centering
    \caption{
    As in Table~\ref{tab:TM-members}, but for events with significant probabilities of lying \textit{outside} any of the six major regions identified along the twin and mixed sequences.
    Population-reweighted posteriors for a subset of such events, whose probabilities for lying outside the six overdensities meet or exceed $80\%$, are shown in Fig.~\ref{fig:blob_outliers}.
    }
    \begin{tabular}{r | l}
    \hline \hline
    Event
        & Outlier Probability \\
    \hline
    \ClusterNoneEventAName & \ClusterNoneEventAProb \\
    \ClusterNoneEventBName & \ClusterNoneEventBProb \\
    \textbf{\ClusterNoneEventCName} & \textbf{\ClusterNoneEventCProb} \\
    \ClusterNoneEventDName & \ClusterNoneEventDProb \\
    \ClusterNoneEventEName & \ClusterNoneEventEProb \\
    \ClusterNoneEventFName & \ClusterNoneEventFProb \\
    \textbf{\ClusterNoneEventGName} & \textbf{\ClusterNoneEventGProb} \\
    \ClusterNoneEventHName & \ClusterNoneEventHProb \\
    \ClusterNoneEventIName & \ClusterNoneEventIProb \\
    \ClusterNoneEventJName & \ClusterNoneEventJProb \\
    \ClusterNoneEventKName & \ClusterNoneEventKProb \\
    \ClusterNoneEventLName & \ClusterNoneEventLProb \\
    \ClusterNoneEventMName & \ClusterNoneEventMProb \\
    \ClusterNoneEventNName & \ClusterNoneEventNProb \\
    \textbf{\ClusterNoneEventOName} & \textbf{\ClusterNoneEventOProb} \\
    \ClusterNoneEventPName & \ClusterNoneEventPProb \\
    \ClusterNoneEventQName & \ClusterNoneEventQProb \\
    \textbf{\ClusterNoneEventRName} & \textbf{\ClusterNoneEventRProb} \\
    \ClusterNoneEventSName & \ClusterNoneEventSProb \\
    \ClusterNoneEventTName & \ClusterNoneEventTProb \\
    \ClusterNoneEventUName & \ClusterNoneEventUProb \\
    \ClusterNoneEventVName & \ClusterNoneEventVProb \\
    \textbf{\ClusterNoneEventWName} & \textbf{\ClusterNoneEventWProb} \\
    \ClusterNoneEventXName & \ClusterNoneEventXProb \\
    \ClusterNoneEventYName & \ClusterNoneEventYProb \\
    \ClusterNoneEventZName & \ClusterNoneEventZProb \\
    \ClusterNoneEventAAName & \ClusterNoneEventAAProb \\
    \ClusterNoneEventBBName & \ClusterNoneEventBBProb \\
    \ClusterNoneEventCCName & \ClusterNoneEventCCProb \\
    \ClusterNoneEventDDName & \ClusterNoneEventAAProb \\
    \hline
    \hline
    \end{tabular}
    \label{tab:none-members}
\end{table}

\begin{figure*}
    \centering
    \includegraphics[width=0.9\textwidth]{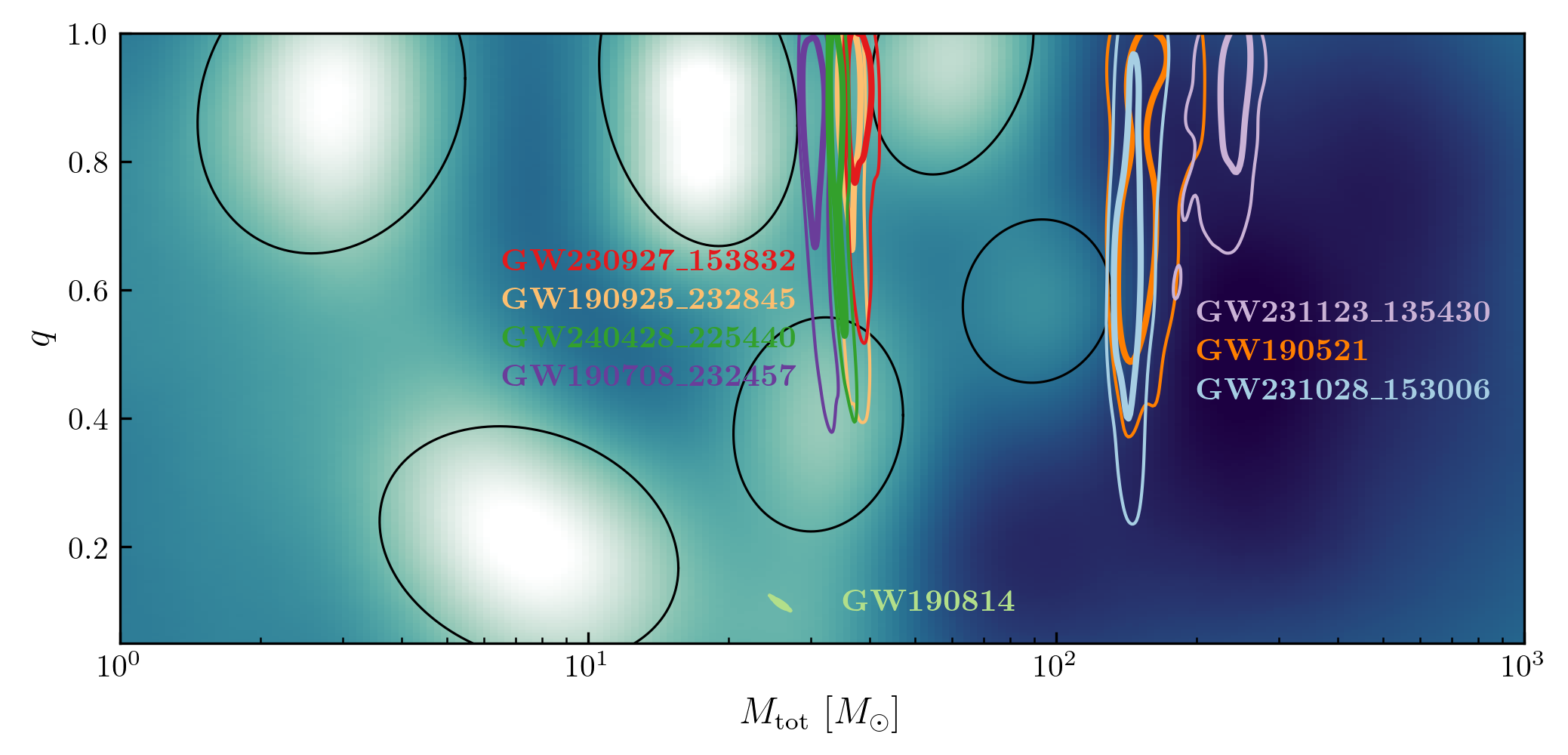}
    \caption{
    A subset of gravitational-wave detections whose sources are statistically unlikely to be situated within any of the possible overdensities along the twin or mixed sequences.
    We specifically show the subset of events in Table~\ref{tab:none-members} whose probabilities from arising outside the six identified regions is greater than or equal to $0.8$.
    Event posteriors have been reweighted to a population-informed prior according to our hierarchical inference using Eq.~\eqref{eq:merger-rate-rffs}; thin and thick contours show $90\%$ and $50\%$ credible posterior bounds, respectively, on each event's total mass and mass ratio.
    We see that a collection of high-mass outliers sits above the highest-mass features in the twin and mixed sequences.
    GW190814~\citep{gw190814} exhibits an anomalously low mass ratio,
    while several events are likely situated in  intermediate locations between possible features.
    }
    \label{fig:blob_outliers}
\end{figure*}

As expected, regions T1 and M1 contain events strongly associated with binary neutron stars and neutron star-black hole binaries, respectively.
Region M1 is also inferred to likely house the mass gap event GW230529\_181500~\citep{gw230529}, whose primary mass is of unknown physical nature.
Region M2 is associated with binary black hole events noted for their highly unequal mass ratios and often large or misaligned spins; well-known detections associated with this region include GW190412 and GW241011\_233834 and, at lesser confidence, GW241110\_124123~\citep{gw190412, gw241011}.
Although we find no events that are individually localized to region M3 with greater than $90\%$ credibility, a fair number are associated with this region at lesser degrees of confidence.
The strongest association occurs for GW190519\_153544~\citep{gwtc2}.
This event and many others in region M3 are identified as possible candidates for a hierarchical merger origin~\citep{Kimball2021,Li2023,Li2025}.
Also included in the list of possible associations is GW191109\_010717, a massive binary black hole that may possess a negative effective spin, but one whose ultimate interpretation is clouded by data quality issues~\citep{gwtc3,Udall2025,Kumar2026}.

Of particular interest are events that \textit{cannot} be strongly associated with any specific feature along the twin or mixed sequences.
Just as we can compute posterior probabilities that a given event lies inside a bounded region in Fig.~\ref{fig:blob_names}, we can analogously compute probabilities that an event lies \textit{outside} every one of these regions.
Table~\ref{tab:none-members} lists all events with a greater than $50\%$ probability of lying outside all six regions.
Events with greater than $90\%$ probability of lying outside are further highlighted in bold text.

In Fig.~\ref{fig:blob_outliers} we plot posteriors for a subset of these events in the total mass and mass ratio plane, in order to illustrate where in parameter space these events occur.
Events' posteriors have been reweighted from a default prior adopted in parameter estimation to one informed by our population inference; see \citet{Callister2021b} for further details.
Nominal outlier events are not clustered in one region of the binary mass plane, but instead appear in a number of different locations.
Some are very massive binary black holes -- GW190521~\citep{gw190521a, gw190521b}, GW231028\_153006~\citep{gwtc4}, and GW231123\_135430~\citep{gw231123} -- situated at or past the apparent termination points of both the twin and mixed sequences.
Others are situated in the interior of the mass plane, but  \textit{between} the six features we have focused on.
Finally, GW190814~\citep{gw190814} is situated by itself near the edge of the mass plane, at a categorically more unequal mass ratio than any other binary of comparable total mass~\citep{Landry2021, Essick2021}.

\section{Discussion \& Conclusions}
\label{sec:conclusions}

In this paper, we have presented and explored the global structure of the merging compact binary population, employing a new method (efficient generation of Gaussian processes via Random Fourier Features) to flexibly measure binary merger rates, effective spins, and degree of redshift evolution across the two-dimensional plane of binary masses.
We find a complex landscape, one that may exhibit up to six local maxima in the binary merger rate and a variety of spin morphologies at different binary masses and mass ratios.

We conceptually oriented ourselves within this landscape by dividing the binary mass plane into two domains: a ``\textit{twin sequence}'' comprising binary mergers with mass ratios near unity, and a ``\textit{mixed sequence}'' of binary mergers with unequal masses.
The twin sequence, named for the nearly identical component masses among its constituent binaries, includes binary neutron stars and the known excesses of binary black holes with $10\,M_\odot$ and $35\,M_\odot$ primaries.
The mixed sequence comprises neutron star-black hole binaries as well as two additional possible excesses of binary black holes: one featuring binary black holes of total mass $\sim30\,M_\odot$ and mass ratios of $\sim 0.4$, and the second with total masses $\sim100\,M_\odot$ and mass ratios of $\sim 0.6$.
Features along the twin and mixed sequences are further distinguished by confidently and categorically different effective spin distributions at different binary masses.

Our results corroborate and extend the similar structure reported by \citet{Guttman2026}.
In their targeted study of the binary black hole population, they identify four features situated throughout the two dimensional mass plane: two near equal masses (our twin sequence) and two with preferential unequal masses (along our mixed sequence).
They, too, identify similar spin morphologies to those we report here.
At low black hole masses and equal mass ratios (their ``low-mass'' subpopulation, our T2 in Sect.~\ref{sec:blobs}), \citet{Guttman2026} find spins that are small and preferentially aligned, while at larger masses (their ``diagonal'' subpopulation, our T3) evidence for alignment diminishes.
At unequal masses, black holes in their ``horizontal'' and ``high-mass'' populations (our M2 and M3 regions) exhibit possibly larger and more isotropic spins.
Results from \citet{Guttman2026} are motivated by an agnostic maximum-likelihood population analysis, but ultimately obtained using strongly parametric models.
In this work, we identify consistent features in the same locations using weakly-parametrized Gaussian process models for compact binary rates, spins, and redshifts.
We have furthermore considered not only binary black hole mergers, but the broader landscape of \textit{all} confident gravitational-wave detections, including binaries containing neutron stars and population outliers of unknown natures.

Our global measurement of the compact binary population helps to unify into a coherent picture a variety of disparate conclusions drawn throughout recent literature.

\textit{Variation in mass ratio with primary black hole mass}.
Several studies have reported that binary black holes of different primary masses appear to have systematically different mass ratios.
\citet{Flanagan2026b} modeled the conditional distribution of black hole mass ratios as $p(q|m_1) \propto q^\beta$, finding that $\beta$ alternates between values that are large and positive (near $m_1 \sim 10\,M_\odot$ and $40\,M_\odot$) and values near zero (at $m_1\sim 25\,M_\odot$ and above $60\,M_\odot$).
\citet{Banagiri2026}, modeling $p(q|m_1)$ variously as a power law or a Gaussian, finds mass ratio distributions that are initially broad, then peaked at unity, and finally peaked at $q\approx 0.5$ as one moves upwards in primary mass.
Other studies have similarly found elevated preference for mass ratios near unity among black hole binaries with primary masses near $m_1\sim 10\,M_\odot$ and/or $35\,M_\odot$~\citep{Godfrey2023,gwtc4-rnp, gwtc5-rnp, Ray2026}.
\textbf{This trend can be interpreted as the twin and mixed sequences alternating in prominence as a function of primary mass.}

\textit{Correlations between the effective spins and mass ratios of black holes.}
A variety of studies have consistently found that either the mean and/or standard deviation of the effective spin distribution increases with decreasing binary mass ratios, with more recent data favoring the latter effect~\citep{Callister2021, Adamcewicz2022, Adamcewicz2023, gwtc3-rnp, Heinzel2024, Heinzel2025, Li2025b, gwtc4-rnp, gwtc5-rnp, Vijaykumar2026}.
\textbf{
This trend is a manifestation of the twin and mixed sequences trading prominence at different mass ratios.}
The twin sequence, operating along equal mass ratios, possesses a very narrow spin distribution, while the binary black hole portion of the mixed sequence, dominant at unequal masses, exhibits systematically broader effective spins; see Fig.~\ref{fig:logsigChi_mtot_q_2d}.

\textit{Correlations between effective spins and black hole masses.}
Similarly, recent data have strongly supported a correlation between the width of the effective spin distribution and primary mass, with the spin distribution locally broadening near $m_1\sim 15\,M_\odot$ and again for $m_1\gtrsim 50\,M_\odot$~\citep{Biscoveanu2022,Li2023,Heinzel2024,Pierra2024,Antonini2025,Guttman2025,Li2025b, Plunkett2026, Flanagan2026a, Flanagan2026b, Hussain2026a, Tong2025, AlvarezLopez2026, gwtc4-rnp, gwtc5-rnp, Cheng2026, Galaudage2026, Banagiri2026, Farah2026}.
\textbf{
The global spin-mass and spin-mass ratio correlations are two different projections of the same underlying structure:}  preferentially larger masses and smaller mass ratios among the mixed sequence, relative to the twin sequence.
Localized mass intervals in which the spin distribution broadens are locations in which the mixed sequence is dominant.

\textit{Debate about the $m_1\sim 35\,M_\odot$ peak}.
Since GWTC-2.0~\citep{gwtc2-rnp}, observational data have supported the existence of an overdensity in the black hole primary mass spectrum near $35\,M_\odot$.
More recent analyses with expanded datasets, however, have called into question whether this feature is actually a local maximum in the black hole merger rate, or simply a steepening~\citep{gwtc4-rnp, gwtc5-rnp}.
We find that data are still supportive of a local maximum in the black hole merger rate near $m_1\sim 35\,M_\odot$ or $M_\mathrm{tot}\sim 60\,M_\odot$.
\textbf{
This overdensity only exists at high mass ratios, however, and so may be incorrectly suppressed if mass ratios are mismodeled.
}

\textit{Debate about the prevalence of zero-spin black holes}.
Using different datasets and different methods, various studies have presented evidence for and against the notion that binary black holes predominantly have vanishing spin~\citep{Galaudage2021, Callister2022, Tong2022}.
\textbf{Both conclusions may be correct in different regions of the mass plane.}
Certain portions of the black hole population (e.g. region T3) appear consistent with vanishing spins, other portions with narrow yet positive spins, and others with broad spin distributions.
Past debate might therefore be due to model misspecification: 
attempts to fit one-dimensional models to the fundamentally higher-dimensional distribution of black hole masses and spins.

At the same time, there are some observational claims that we do not see here, or that we cannot accommodate in this approach.
\citealt{Cheng2026} reports that the rate of binary black holes with $m_1\approx 10\,M_\odot$ grows more rapidly with redshift than does the rate of $m_1\approx 30\,M_\odot$ binaries.
Conversely, \citealt{Farah2026} argues that the merger rate of \textit{higher mass} black holes grows more sharply with redshift than that of low-mass black holes.
We do not see evidence for either result here, consistent with several other works reporting similar null results~\citep{Lalleman2025,Gennari2025, Liu2026, Sadiq2025b, Heinzel2025}.
Evidence has also been reported for a correlation between effective spins and binary \textit{redshifts}, with more distant binary black holes exhibiting a broadening effective spin distribution~\citep{Biscoveanu2022, Heinzel2024, Heinzel2025, Farah2026, gwtc4-rnp, gwtc5-rnp}.
Although our analysis in this paper allows both effective spins and redshifts to correlate with binary masses, we do not explicitly allow for correlation directly between spins and redshifts themselves.
We therefore cannot comment on this result.

In parallel with our work in this paper, two other studies similarly employed weakly-parametrized methods to identify and explore many of the same features in the binary black hole population~\citep{AlvarezLopez2026b, Heinzel2026}.
\citet{AlvarezLopez2026b} employ two different flexible, one-dimensional models~\citep{Heinzel2024a, Edelman2023} to measure the distribution of black hole primary masses, while
\citet{Heinzel2026} use a higher-dimensional variant of one such model.
Both studies obtain binary black hole mass distributions nearly identical to that in our Fig.~\ref{fig:mtot_q_2d}, exhibiting four overdensities at alternating mass ratios~\citep[see, e.g. Fig.~1 of][]{Heinzel2026}.
Each study also identifies mass-dependent spin distributions consistent with our own measurements.

\citet{AlvarezLopez2026b} and \citet{Heinzel2026} do, however, find stronger evidence than we do that the new mixed-sequence features are proper local maxima in the black hole merger rate.
This difference may occur for two reasons.
First, the narrow mass windows with which we assess evidence for local maxima or minima may yield conservative results.
Second, \citet{AlvarezLopez2026b} and \cite{Heinzel2026} adopt a slightly different baseline with which to identify excesses in the merger rate.
Specifically, they test for upward excesses with respect to a local power law or parametric reference model, whereas we are implicitly quantifying excesses with respect to the horizontal.

Another contemporaneous work by~\citet{Dent2026} leverages a KDE-based method to similarly measure the binary black hole as a function of component masses and effective spins.
They too recover some of the features discussed here, including an excess of black holes with $m_1\sim 30\,M_\odot$ primaries and $m_2\sim 10\,M_\odot$ secondaries (our M2 region) and spin distributions that categorically vary across the mass plane.
They do not identify a possible overdensity coinciding with our M3 region, but do note a possible steepening of the primary mass spectrum at this location.
This difference may be due to the fact that \citet{Dent2026} model the merger rate as a function of $m_2$, rather than $q$, which has the effect of strongly compressing regions T3 and M3 together (compare our Figs.~\ref{fig:m1-m2-plane} and \ref{fig:m1-q-plane-rate}). 

Despite its flexibility, our approach in this paper is not free from modeling assumptions.
Although our measurement is based upon a set of flexible RFF Gaussian processes, these Gaussian processes are still interpreted through the context of a parametric model.
At every point in the two-dimensional mass plane, for example, we still assert that the effective spin distribution is well-described by a Gaussian distribution, although the mean and variance of that Gaussian are allowed to freely vary across different masses.
One advantage of this approach is clear physical interpretability of results.
Another advantage is that, when parametrized in such a fashion, we have heightened confidence in our measurements of a distribution's statistical moments~\citep{Miller2026}.
A disadvantage, though, is an underlying adherence to a model that may not be everywhere correct.

In ongoing work, we seek to overcome the above challenges via increasing the dimensionality of our RFF GP model.
Rather than modeling compact binary rates, spins, and redshifts as Gaussian processes over the two-dimensional mass plane, we seek to directly model the compact binary merger rate as a single Gaussian process,
    \begin{equation}
    \mathcal{R}(\ln M_\mathrm{tot}, q, \chi_\mathrm{eff} ; z) = \Rgp(\ln M_\mathrm{tot}, q, \chi_\mathrm{eff}, z),
    \end{equation}
defined across four dimensions.
Doing so will allow for generic correlations between any and all of these compact binary parameters, and further diminish structural assumptions about the form of the compact binary population.

\begin{acknowledgements}
We are grateful to Simona Miller, Christopher Berry, and N. V. Krishnendu for their valuable thoughts and feedback on this draft, as well as to Amanda Farah, Ben Farr, Jack Heinzel, Ivan Juarez-Reyes, Matthew Mould, Salvatore Vitale, Sofia Alvarez-Lopez for generously sharing and discussing their contemporaneous work in progress.
This material is based upon work supported by NSF's LIGO Laboratory which is a major facility fully funded by the National Science Foundation.
\end{acknowledgements}

\textit{\large Data \& Code Availability:}
The code used to prepare these results is available at \url{https://github.com/Williams-GW-Group/global-cbc-population-2D-rff}, and data necessary to reproduce our analyses and figures can be accessed at \url{https://zenodo.org/records/24910907}.

\facilities{LIGO~\citep{aasi_advanced_2015}, Virgo~\citep{acernese_advanced_2015}, KAGRA~\citep{akutsu_overview_2021}}

\software{
{\tt arviz}~\citep{arviz},
{\tt astropy}~\citep{astropy1,astropy2},
{\tt h5py}~\citep{h5py},
{\tt jax}~\citep{jax},
{\tt matplotlib}~\citep{Hunter:2007},
{\tt numpy}~\citep{numpy},
{\tt numpyro}~\citep{numpyro1,numpyro2},
{\tt scipy}~\citep{scipy}.}

\newpage
\appendix

\section{Random Fourier Features}
\label{app:rff}

In this Appendix, we describe in more detail the Random Fourier Feature approach outlined in Sect.~\ref{sec:rff-methods}.
As discussed in the main body, the RFF approach hinges on the fact that any stationary Gaussian process can be arbitrarily well-approximated by a sum of sines and cosines of randomized amplitudes.

Consider a Gaussian process with kernel $\bm\Sigma(\mathbf{x},\mathbf{x}')$.
For a stationary process, the kernel must depend only on the distance $\Delta\bm{x} = \mathbf{x} - \mathbf{x}'$ between points, such that $\bm\Sigma \equiv \bm\Sigma(\Delta\bm{x})$.
In this case, the kernel can be represented as the Fourier transform of a \textit{spectral density} $S(\bm{k})$~\citep{Rasmussen2006}:
    \begin{equation}
    \bm\Sigma(\Delta\bm{x}) = \int S(\bm{k}) e^{i \bm{k}\cdot\Delta\bm{x}} d\bm{k}.
    \label{eq:bochner}
    \end{equation}
This result is known as Bochner's Theorem~\citep{Bochner1955}, but is effectively identical to the Wiener-Khinchin theorem~\citep{Wiener1930, Khintchine1934}, widely known in gravitational-wave astronomy, which states that a time series' autocorrelation function is equivalent to the Fourier transform of its power-spectral density.
The RFF ``trick'' is to recognize that, rather than the Fourier transform of $S(\bm{k})$, Eq.~\eqref{eq:bochner} can instead be interpreted as a weighted expectation over $e^{i \bm{k}\cdot\Delta\bm{x}}$~\citep{Rahimi2007}.
Defining $\sigma^2 = \bm\Sigma(\bm{0})$ and $p(\bm{k}) = S(\bm{k})/\sigma^2$, we can write
    \begin{equation}
    \bm\Sigma(\Delta\bm{x}) = \sigma^2 \int p(\bm{k}) e^{i \bm{k}\cdot\Delta\bm{x}}  d\bm{k}.
    \label{eq:bochner2}
    \end{equation}
Note that $p(\bm{k})$ is a properly-normalized probability density; this can be verified by setting $\Delta\bm{x} = \bm{0}$ in Eq.~\eqref{eq:bochner2}.
Now consider a discrete set of wavevectors $\{\bm{k}\}$ drawn from $p(\bm{k})$.
Equation~\eqref{eq:bochner2} can be approximated as a Monte Carlo expectation value over these wavevectors:
    \begin{equation}
    \bm\Sigma(\Delta\bm{x}) \approx \sigma^2 \Big\langle e^{i \bm{k}\cdot\Delta\bm{x}} \Big\rangle_{\bm{k}\sim p(\bm{k})}.
    \end{equation}
For a real-valued $\bm\Sigma(\Delta\bm{x})$, the imaginary components must cancel, leaving only
    \begin{equation}
    \bm\Sigma(\Delta\bm{x}) \approx \sigma^2 \Big\langle \cos(\bm{k} \cdot \Delta\bm{x}) \Big\rangle_{\bm{k}\sim p(\bm{k})}.
    \label{eq:rff-average}
    \end{equation}

The recasting of a Gaussian process kernel as a Monte Carlo average over sinusoids allows for very inexpensive generation of, and inference over, a Gaussian process with kernel $\bm\Sigma(\Delta\bm{x})$.
Consider a Gaussian process we want to sample at $N$ locations, $\{\mathbf{x}_i\}_{i=1}^N$.
The standard prescription involves constructing a covariance matrix $\Sigma_{ij} = \bm\Sigma(\mathbf{x}_i - \mathbf{x}_j)$ between every sample pair, constructing a Cholesky decomposition of $\Sigma_{ij}$, and then rescaling $N$ random variates.
This process has complexity $\mathcal{O}(N^3)$.
Using Eq.~\eqref{eq:rff-average}, we can replace this process with a simple identical and independent draw of $M$ random wavevectors $\{\bm{k}_i\}_{i=1}^M$, yielding an operation whose overall complexity is only $\mathcal{O}(M N d)$, where $d$ is the dimensionality of our data and wavevectors.

Under the RFF approximation, a Gaussian process is specifically sampled as follows~\citep{Rahimi2007}:
    \begin{enumerate}
    \item Randomly draw $M$ wavevectors, $\{\bm{k}_i\}_{i=1}^M$ from $p(\bm{k})$. This step occurs only once.
    \item Randomly draw $M$ scalar coefficients $\{a_i\}_{i=1}^M \sim N(0,1)$ and $\{b_i\}_{i=1}^M \sim N(0,1)$ from unit normal distributions.
    \item Construct 
        \begin{equation}
        f(\mathbf{x}) = \frac{\sigma}{\sqrt{M}}\sum_i \left[ a_i \cos(\bm{k}_i\cdot \mathbf{x})
            + b_i \sin(\bm{k}_i\cdot \mathbf{x})\right].
        \label{eq:rff-prescription-appendix}
        \end{equation}
        The function $f(\mathbf{x})$, for fixed wavevectors $\{\bm k\}$ is a draw from a zero-mean Gaussian process.
    \item Repeat Steps 2 and 3 to generate repeated samples from the Gaussian process.
    \end{enumerate}

In this work, we employ RFF Gaussian processes designed to approximate the covariance structure of a squared exponential kernel.
In one dimension, a squared exponential kernel with variance $\sigma^2$ and autocorrelation length $\ell$ has a spectral density~\citep{Rasmussen2006}
    \begin{equation}
    S(k) = \frac{\sigma^2}{\sqrt{2\pi/\ell^2}} \,
        \mathrm{exp}\left[
        -\frac{k^2}{2/\ell^2}
        \right],
    \end{equation}
such that $p(k)$ is a Gaussian of mean zero and variance $\ell^{-2}$.

In the generic case, we can check that the mean and covariance of $f(\mathbf{x})$ behave as intended.
First, since $a_i$ and $b_i$ have zero mean, the expectation value of $f(\mathbf{x})$ is trivially zero.
Next, calculate the covariance between $f(\mathbf{x})$ and $f(\mathbf{x}')$ for fixed $\{\bm{k}_i\}$:
    \begin{equation}
    \begin{aligned}
        \mathrm{Cov}(f(\mathbf{x}), f(\mathbf{x}'))
            &= \left\langle f(\mathbf{x}) f(\mathbf{x}') \right\rangle \\
            &= \left\langle  
                \left(\frac{\sigma}{\sqrt{M}}\sum_i \left[ a_i \cos(\bm{k}_i\cdot \mathbf{x})
            + b_i \sin(\bm{k}_i\cdot \mathbf{x})\right]\right)
            \left(\frac{\sigma}{\sqrt{M}}\sum_j \left[ a_j \cos(\bm{k}_j\cdot \mathbf{x}')
            + b_j \sin(\bm{k}_j\cdot \mathbf{x}')\right]\right)
                \right\rangle \\
            &= \frac{\sigma^2}{M}\sum_{i,j}
                \left[
                \left\langle a_i a_j\right\rangle
                    \cos(\bm{k}_i\cdot \mathbf{x})
                    \cos(\bm{k}_j\cdot \mathbf{x}')
                + \left\langle b_i b_j\right\rangle
                    \sin(\bm{k}_i\cdot \mathbf{x})
                    \sin(\bm{k}_j\cdot \mathbf{x}')
                \right],
    \end{aligned}
    \end{equation}
where we have used the facts that $f(\mathbf{x})$ has zero mean and that $\{a_i\}$ and $\{b_i\}$ are uncorrelated. 
Since $\{a_i\}$ and $\{b_i\}$ are independently drawn from unit normals, we have $ \left\langle a_i a_j\right\rangle =  \left\langle b_i b_j\right\rangle = \delta_{ij}$, where $\delta_{ij}$ is the Kronecker delta, and
    \begin{equation}
    \begin{aligned}
        \mathrm{Cov}(f(\mathbf{x}), f(\mathbf{x}'))
            &= \frac{\sigma^2}{M}\sum_i \left[    
                    \cos(\bm{k}_i\cdot \mathbf{x})
                    \cos(\bm{k}_i\cdot \mathbf{x}')
                    + \sin(\bm{k}_i\cdot \mathbf{x})
                    \sin(\bm{k}_i\cdot \mathbf{x}')
                    \right] \\
            &= \frac{\sigma^2}{M} \sum_i \cos(\bm{k}_i\cdot (\mathbf{x}-\mathbf{x}')) \\
            &\equiv \hat{\bm\Sigma}(\Delta\bm{x}).
    \end{aligned}
    \end{equation}
This is just a Monte Carlo estimate of Eq.~\eqref{eq:rff-average} and thus an estimate of the original target kernel $\bm\Sigma(\Delta\bm{x})$.
In the limit $M\to \infty$ of a large number of Monte Carlo samples, we have $\hat{\bm\Sigma}(\Delta\bm{x}) \to \bm\Sigma(\Delta\bm{x})$.

How quickly does the RFF construction asymptote towards the target Gaussian kernel as a function of $M$?
First, note that $\hat{\bm\Sigma}(\Delta\bm{x})$ is unbiased:
    \begin{equation}
    \begin{aligned}
    \langle \hat{\bm\Sigma}(\Delta\bm{x})\rangle
        &= \frac{\sigma^2}{M} \sum_i \left\langle
            \cos(\bm{k}_i \cdot \Delta\bm{x})
            \right\rangle \\
        &= \frac{\sigma^2}{M} \sum_i \mathrm{Re}
            \left\langle
            \,e^{i \bm{k}_i \cdot \Delta\bm{x}}
            \right\rangle \\
        &= \frac{\sigma^2}{M}\sum_i \frac{\bm\Sigma(\Delta\bm{x})}{\sigma^2} \\
        &= \bm\Sigma(\Delta\bm{x}),
    \end{aligned}
    \label{eq:k-tau-mean}
    \end{equation}
where the expectation value is taken over possible draws of $\{\bm{k}_i\}$; the penultimate line follows from Eq.~\eqref{eq:bochner2} together with the fact that $\bm\Sigma(\Delta\bm{x})$ is real.
The variance of $\hat{\bm\Sigma}(\Delta\bm{x})$ is
    \begin{equation}
    \begin{aligned}
    \mathrm{Var}(\hat{\bm\Sigma})
        &= \left\langle \hat{\bm\Sigma}(\Delta\bm{x})^2\right\rangle
                - \left\langle \hat{\bm\Sigma}(\Delta\bm{x})\right\rangle^2 \\
        &= \left\langle \frac{\sigma^4}{M^2} 
                \sum_{i,j} \cos(\bm{k}_i \cdot \Delta\bm{x})
                    \cos(\bm{k}_j \cdot \Delta\bm{x})
                \right\rangle
                - \bm\Sigma(\Delta\bm{x})^2.
    \end{aligned}
    \end{equation}
Splitting the summation into terms in which $i=j$ and those in which $i\ne j$ and using the fact that different $\bm{k}_i$ and $\bm{k}_j$ are independent,
    \begin{equation}
    \begin{aligned}
    \mathrm{Var}(\hat{\bm\Sigma})
        &= \frac{\sigma^4}{M^2} \left[
            \sum_{i\ne j} 
                \langle\cos(\bm{k}_i \cdot \Delta\bm{x})
                \cos(\bm{k}_j \cdot \Delta\bm{x}) \rangle
            + \sum_{i}
                \langle\cos^2(\bm{k}_i \cdot \Delta\bm{x})\rangle
            \right]
            - \bm\Sigma(\Delta\bm{x})^2 \\
        &= \frac{\sigma^4}{M^2} \left[
            \sum_{i\ne j} 
                \langle\cos(\bm{k}_i \cdot \Delta\bm{x})\rangle
                \langle\cos(\bm{k}_j \cdot \Delta\bm{x}) \rangle
            + \sum_i \frac{1}{2}
                \left(1 + \langle\cos(2\bm{k}_i\cdot \Delta\bm{x})\rangle\right)
            \right]
            - \bm\Sigma(\Delta\bm{x})^2 \\
        &= \frac{\sigma^4}{M^2} \left[
            (M^2 - M) \langle\cos(\bm{k} \cdot \Delta\bm{x})\rangle^2
                + \frac{M}{2}\left( 1 + \langle \cos(2\bm{k}\cdot\Delta\bm{x})\rangle\right)
            \right]
            - \bm\Sigma(\Delta\bm{x})^2.
    \end{aligned}
    \end{equation}
From Eq.~\eqref{eq:k-tau-mean}, $\langle\cos(\bm{k} \cdot \Delta\bm{x})\rangle = \bm\Sigma(\Delta\bm{x})/\sigma^2$.
By the same argument, $\langle\cos(2\bm{k} \cdot \Delta\bm{x})\rangle = \bm\Sigma(2\Delta\bm{x})/\sigma^2$.
Together,
    \begin{equation}
    \begin{aligned}
    \mathrm{Var}(\hat{\bm\Sigma})
        &= \frac{\sigma^4}{M^2} \left[
            M(M-1) \frac{\bm\Sigma(\Delta\bm{x})^2}{\sigma^4}
            + \frac{M}{2}\left(1 + \frac{\bm\Sigma(2\Delta\bm{x})}{\sigma^2}\right)
            \right]
            - \bm\Sigma(\Delta\bm{x})^2 \\
        &= \frac{M-1}{M} \bm\Sigma(\Delta\bm{x})^2
            + \frac{\sigma^4}{2M}
            + \frac{\sigma^2}{2M} \bm\Sigma(2\Delta\bm{x}) - \bm\Sigma(\Delta\bm{x})^2 \\
        &= \frac{\sigma^4}{2M} \left[
                1 + \frac{\bm\Sigma(2\Delta\bm{x})}{\sigma^2}
                - \frac{2 \bm\Sigma(\Delta\bm{x})^2}{\sigma^4}
                \right].
    \end{aligned}
    \end{equation}
At short ranges, as $\Delta\bm{x}\to \bm{0}$, $\bm\Sigma(\Delta\bm{x})\to \sigma^2$ and the variance of the RFF kernel is
    \begin{equation}
    \lim_{\Delta\bm{x}\to \bm{0}}\mathrm{Var}(\hat{\bm\Sigma}) \to 0.
    \end{equation}
What about at long ranges?
For kernels that vanish as $\Delta\bm{x}\to \bm{\infty}$ (like the squared exponential), the RFF kernel variance becomes
    \begin{equation}
    \lim_{\Delta\bm{x}\to \bm{\infty}}\mathrm{Var}(\hat{\bm\Sigma}) \to \frac{\sigma^4}{2M}.
    \label{eq:long-range-var}
    \end{equation}
The effect of finite $M$ is therefore to introduce spurious long range correlations of order $\sim \sigma^2/\sqrt{M}$.

\begin{figure*}
    \centering
    \includegraphics[width=\textwidth]{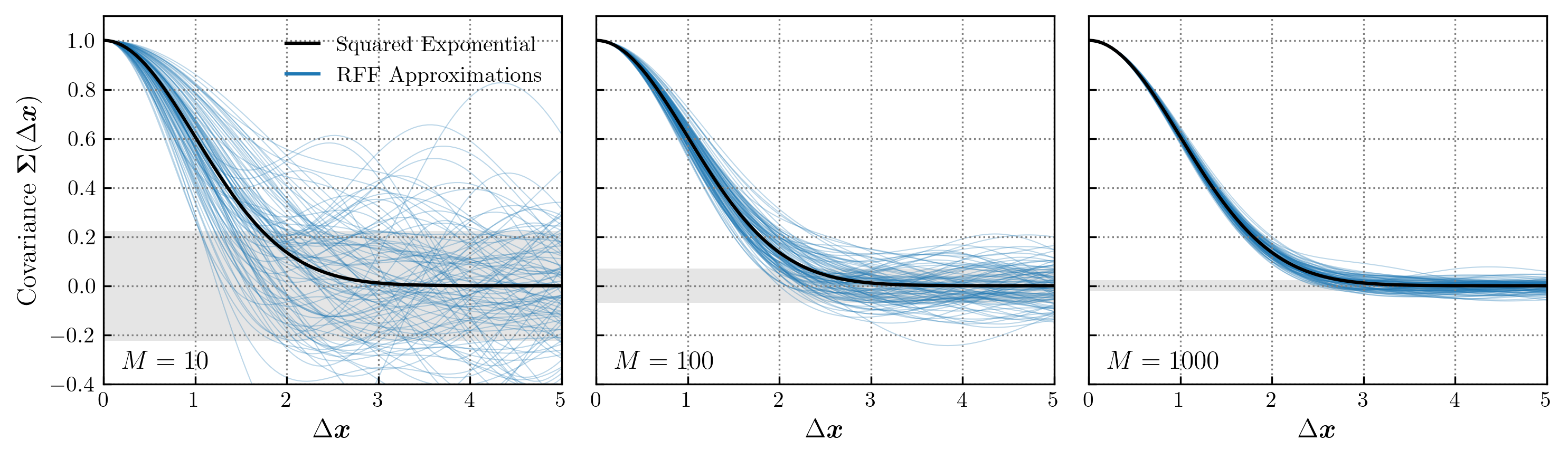}
    \caption{
    Convergence of the covariance structure of an RFF GP towards a target kernel with increasing feature count.
    In each panel, the black curve shows the exact covariance arising from a squared exponential Gaussian process kernel (with an autocorrelation length and variance each of unity), as a function of distance $\Delta x$ between two points of interest.
    Blue traces show the covariance, Eq.~\eqref{eq:rff-average}, of an ensemble of RFF GPs, each with an independent realization of feature wavevectors $\{\mathbf{k}\}$.
    The left, center, and right panels correspond to RFF GPs generated with $M=10$, $100$, and $1000$ wavevectors, respectively.
    For comparison, the shaded horizontal band shows $\pm 1/\sqrt{2M}$, the square root of the variance in $\hat{\bm\Sigma}$ expected due to finite $M$ (see Eq.~\eqref{eq:long-range-var} when $\sigma=1$).
    }
    \label{fig:kernel-approx}
\end{figure*}

The behavior of finite $M$ is illustrated in Fig.~\ref{fig:kernel-approx}.
Black curves illustrate a squared exponential kernel with $\sigma =1 $ and $\ell = 1$, while blue traces show repeated realizations of $\hat{\bm\Sigma}(\Delta\bm{x})$ generated using $M=10$ (left), $100$ (center), and $1000$ (right) sample frequencies.
In each panel, the shaded bands illustrate the expected long-range variance as given by Eq.~\eqref{eq:long-range-var}.
Taken as an ensemble, the RFF kernels are centered about the squared exponential but with a spread at large $\Delta\bm x$ consistent with the expected variance.
This variance vanishes as $M$ becomes large.

Note that the choice of $M$ is unrelated to the RFF's status as a Gaussian process.
The RFF construction \textit{is}, by definition, a Gaussian process at any $M$: The resulting function values $f(\mathbf{x})$ (with fixed wavevectors $\{\bm k\}$) are jointly distributed according to a multivariate Gaussian.
For small $M$, though, we might realize a Gaussian process that has a different covariance structure than our target kernel $\bm\Sigma(\Delta\bm{x})$.

\section{Hierarchical Inference Details}
\label{app:inference}

In this Appendix, we summarize the standard methodology for performing hierarchical gravitational-wave inference of the compact binary population and provide additional details regarding the exact data used for this study.

\subsection{Hierarchical Inference Methodology}

Our goal is to measure the merger rate density of compact binaries, $\mathcal{R}(\lambda; z)$ (see Eq.~\eqref{eq:merger-rate-first}), using a collection of $N_\mathrm{obs}$ gravitational-wave detections with data $\{d\}$.
Here, $\lambda$ is used as short-hand for the space of all parameters used to characterize a compact binary besides redshift $z$.
For brevity, also define $\overline \lambda = \{\lambda, z\}$ as the set of compact binary parameters inclusive of $z$.
Given a model $\Lambda$ that offers a description of the compact binary population, the posterior on $\Lambda$ is (see \citealt{Mandel2018,Vitale2020, Callister2024b} for full derivations)
    \begin{equation}
    \begin{aligned}
    p(\Lambda|\{d\})
        & \propto p(\Lambda)\,
            e^{-N_\mathrm{exp}({\Lambda})}
            \prod_{i=1}^{N_\mathrm{obs}} \int d\overline\lambda_i\,p(d_i|\overline\lambda_i) \frac{dN}{d\overline\lambda}(\overline \lambda_i).
    \end{aligned}
    \label{eq:hierarchical-likelihood-1}
    \end{equation}
Here, $dN$ is the mean number of gravitational-wave events occurring during our observational survey in a given volume $d\overline\lambda$ of binary parameter space.
This can be related to the comoving merger rate density via
    \begin{equation}
    \begin{aligned}
    \frac{dN}{d\overline\lambda}
        &= \mathcal{R}(\lambda; z)\frac{T_\mathrm{obs}}{1+z}  \frac{dV_c}{dz}.
    \end{aligned}
    \end{equation}
The factor $(1+z)^{-1}$ converts from a detector-frame rate to a source-frame rate, while the differential comoving volume $dV_c/dz$ translates from a volumetric density to one over redshift.
$T_\mathrm{obs}$ is the total observation time.
In practice, we interact with gravitational-wave data indirectly via samples $\{\lambda_{i,j}\}$ drawn from posteriors $p(\lambda_i|d_i)$ on events' properties.
In this case, Eq.~\eqref{eq:hierarchical-likelihood-1} may be approximated via the Monte Carlo average
    \begin{equation}
    p(\Lambda|\{d\}) \propto p(\Lambda)\,
            e^{-N_\mathrm{exp}({\Lambda})}
            \prod_{i=1}^{N_\mathrm{obs}}
            \left\langle
            \frac{dN/d\overline\lambda(\lambda_{i,j})}{p_\mathrm{pe}(\lambda_{i,j})}
            \right\rangle_{\lambda_{i,j}\sim p(\lambda_i|d_i)},
    \label{eq:hierarchical-likelihood-2}
    \end{equation}
where $p_\mathrm{pe}(\lambda)$ is the prior under which the posterior samples were originally drawn.

Observational selection effects are corrected for in Eq.~\eqref{eq:hierarchical-likelihood-2} via the inclusion of $N_\mathrm{exp}(\Lambda)$, the expected number of \textit{successful detections} given the population $\Lambda$.
This is given by
    \begin{equation}
    N_\mathrm{exp}(\Lambda)
        = \int d\overline\lambda\,P_\mathrm{det}(\overline\lambda) \frac{dN}{d\overline\lambda}(\overline\lambda),
    \label{eq:Nexp}
    \end{equation}
where $P_\mathrm{det}(\overline\lambda)$ is the probability of successfully detecting a given compact binary merger.
In practice, this integral too is approximated via a Monte Carlo average.
Consider an ensemble of simulated gravitational-wave signals, with source parameters $\{\overline\lambda_{\mathrm{inj},i}\}$,  artificially injected into and recovered from LIGO, Virgo, and KAGRA data.
Equation~\eqref{eq:Nexp} can then be estimated via~\citep{Essick2025}
    \begin{equation}
    N_\mathrm{exp}(\Lambda)
        \approx \frac{1}{N_\mathrm{inj}} \sum_{i\in\mathrm{Detected}} \frac{dN/d\overline\lambda(\overline\lambda_{\mathrm{inj},i})}{p_\mathrm{inj}(\overline\lambda_{\mathrm{inj},i})},
    \label{eq:nexp-mc}
    \end{equation}
where $p_\mathrm{inj}(\lambda)$ is the probability distribution from which injections were drawn, $N_\mathrm{inj}$ is the total number of injections attempted, and the sum is taken only over injections passing our chosen detection threshold.

\subsection{Datasets used}

We analyze all compact binaries with false alarm rates below $1\,\mathrm{yr}^{-1}$ detected up to and through GWTC-5.0~\citep{gwtc5-intro, gwtc5-observations, gwtc5-opendata}.
Parameter estimation data for each event are accessed through the Gravitational-Wave Open Science Center\footnote{https://www.gw-openscience.org/}~\citep[GWOSC;][]{losc,gwosc} or Zenodo.
\begin{itemize}
\item \textit{GWTC-1.0}.
    We access data for events first detected in GWTC-1.0~\citep{gwtc1} via GWOSC~\citep{gwtc1-pe-release}.
    We use the ``\texttt{Overall\_posterior}'' samples for every event except for the binary neutron star GW170817, for which we use ``\texttt{IMRPhenomPv2NRT\_lowSpin\_posterior}'' samples.
\item \textit{GWTC-2.0}.
    Data for events first detected in GWTC-2.0~\citep{gwtc2} are accessed via GWOSC~\citep{gwtc2-pe-release}.
    We use ``\texttt{PrecessingSpinIMRHM}'' samples for every event except GW190425, for which we use ``\texttt{PrecessingSpinIMRTidal\_HS}'' samples.
\item \textit{GWTC-2.1}.
    Data for events first detected in GWTC-2.1~\citep{gwtc2p1} is accessed from Zenodo~\citep{gwtc2p1-pe-release}.
    For all such events we use ``\texttt{C01:Mixed}'' samples.
\item \textit{GWTC-3.0}.
    For events first detected in GWTC-3.0~\citep{gwtc3}, we access data from Zenodo~\citep{gwtc3-pe-release} and use ``\texttt{C01:Mixed}'' posterior samples.
\item \textit{GWTC-4.0 \& GWTC-4.1}
    Data for events first detected in GWTC-4.0~\citep{gwtc4} and GWTC-4.1~\citep{gwtc5-observations} are accessed from Zenodo~\citep{gwtc4p1-pe-release}.
    We use ``\texttt{C00:NRSur7dq4}'' samples where available, and otherwise ``\texttt{C00:Mixed}'' samples, with two exceptions.
    For the binary neutron star candidate GW230529\_181500, we use ``\texttt{C00:Mixed:HighSpin}'' data.
    And for the binary black hole GW231113\_150041, for which none of the above samples are available, we use ``\texttt{C00:IMRPhenomXPHM-SpinTaylor}'' data.
\item \textit{GWTC-5.0}.
    Parameter estimation data from events first detected in GWTC-5.0~\citep{gwtc5-observations} are obtained from Zenodo~\citep{gwtc5-pe-release-part1, gwtc5-pe-release-part2}.
    For all events, we use ``\texttt{C00:NRSur7dq4}'' samples if available, and otherwise ``\texttt{C00:IMRPhenomXPHM-SpinTaylor}'' samples.
\end{itemize}

In correcting for observational selection effects, we use injections published to Zenodo~\citep{LVK2026_GWTC5_CumulativeSensitivity} covering all Advanced LIGO, Advanced Virgo, and KAGRA observing runs up to and through O4b~\citep{Essick2025}.
We consider an injection to have been successfully recovered if it is assigned a false-alarm rate below $1\,\mathrm{yr}^{-1}$ in at least one search pipeline.
Within this dataset, injections falling within the O1 and O2 observing runs have signal-to-noise ratios but not false alarm rates.
In this case, we regard an injection as successfully detected if its network signal-to-noise ratio (specifically, ``\texttt{semianalytic\_observed\_phase\_maximized\_snr\_net}'') exceeds $10$.

\subsection{Priors}

Our compact binary population model is defined by Eq.~\eqref{eq:merger-rate-rffs}, together with Eqs.~\eqref{eq:gp-R} through \eqref{eq:gp-K}.
The hyperparameters characterizing this model are the Fourier coefficients characterizing each RFF GP, a variance and a mean associated with each GP, and two autocorrelation lengthscales shared among GPs.
The priors on each of these parameters are listed in Table~\ref{tab:priors}.

Following the prescription for generation RFF GPs, Fourier coefficients are drawn from unit normal priors.
We place broad priors on the logarithms of the autocorrelation lengths, in order to flexibly allow for the autocorrelation lengths themselves to vary over orders of magnitude.
We follow the prescription in \citet{Callister2024} for choosing priors on $\ln \ell_{\ln M}$ and $\ln\ell_{q}$.
Across the interval $1$-$1000\,M_\odot$, $\ln (M_\mathrm{tot}/M_\odot)$ varies by $\Delta(\ln M/M_\odot) = \ln 1000$.
The prior mean on $\ln \ell_{\ln M}$ is chosen to be the logarithm of the midpoint: $\ln(\Delta(\ln M/M_\odot)/2) = 1.2$.
Similarly, mass ratio varies by $\Delta q = 1$ across the population, and so we choose a prior mean $\ln(\Delta q/2) = -0.7$.
The standard deviations of both priors are obtained by identifying the minimum expected distance between two events in $\ln M_\mathrm{tot}/M_\odot$ and $q$ when $267$ total events are placed randomly along each dimension.
This minimum expected separation should approximate the minimum length scale that is possible to constrain with current data.
We require that $\ell_{\ln M}$ and $\ell_q$ exceed this minimum $99\%$ of the time, yielding the standard deviations shown.
See~\citet{Callister2024} for full details of this derivation.
The prior on $\sigma^{\Rgp}$ is defined indirectly via the maximum change in $\ln \Rgp(\mathbf{m})$ we will tolerate across the mass plane~\citep{Callister2024}.
We assume that $\Rgp(\mathbf{m})$ will vary by no more than a factor of $10^5$ over the mass plane, yielding a standard deviation of $1.2$ for our half-normal prior on $\sigma^{\Rgp}$.
The mean of $\ln\Rgp(\mathbf{m})$ is assigned an extremely broad Gaussian prior that spans many orders of magnitude.

\begin{table*}[]
    \setlength{\tabcolsep}{6pt}
    \renewcommand{\arraystretch}{1}
    \centering
    \caption{
    Priors chosen on the hyperparameters defining our population model.
    For each hyperparameter, we offer a brief qualitative description as well as the equation in which it is defined.
    We use $\mathrm{N}(\mu,\sigma)$ to indicate a Gaussian distribution with mean $\mu$ and standard deviation $\sigma$, and $\mathrm{HN}(\sigma)$ to indicate a half-normal distribution: a Gaussian centered at zero with standard deviation $\sigma$ and truncated to positive values.
    }
    \begin{tabular}{l | l l l }
    \hline \hline
    Parameter
        & Description 
        & Defined in 
        & Prior \\
    \hline
    $\{a_i\}$ \& $\{b_i\}$
        & RFF Fourier coefficients
        & Eq.~\eqref{eq:intro-rff}, ~\eqref{eq:rff-prescription-appendix}
        & $\mathrm{N}(0,1)$ 
        \\
    $\ln\ell_{\ln M}$
        & Log of autocorrelation length in $\ln (M_\mathrm{tot}/M_\odot)$
        & Eqs.~\eqref{eq:gp-R}--\eqref{eq:gp-K}
        & $\mathrm{N}(\MeanLogEllLogM, \SigmaLogEllLogM)$
        \\
    $\ln\ell_{q}$
        & Log of autocorrelation length in $q$
        & Eqs.~\eqref{eq:gp-R}--\eqref{eq:gp-K}
        & $\mathrm{N}(\MeanLogEllQ, \SigmaLogEllQ)$
        \\
    $\sigma^{\Rgp}$
        & Root variance of $\ln\Rgp(\mathbf{m})$
        & Eq.~\eqref{eq:gp-R}
        & $\mathrm{HN}(\SigmaSig)$
        \\
    $\mu^{\Rgp}$
        & Mean of $\ln\Rgp(\mathbf{m})$
        & Eq.~\eqref{eq:gp-R}
        & $\mathrm{N}(0, 10)$
        \\
    $\sigma^{\ugp}$
        & Root variance associated with $\ugp_\chi(\mathbf{m})$
        & Eq.~\eqref{eq:gp-u}
        & $\mathrm{HN}(2)$
        \\
    $\mu^{\ugp}$
        & Mean associated with $\ugp_\chi(\mathbf{m})$
        & Eq.~\eqref{eq:gp-u}
        & $\mathrm{N}(0, 1)$
        \\
    $\sigma^{\ogp}$
        & Root variance associated with $\log_{10}\ogp_\chi(\mathbf{m})$
        & Eq.~\eqref{eq:gp-o}
        & $\mathrm{HN}(2)$
        \\
    $\mu^{\ogp}$
        & Mean associated with $\log_{10}\ogp_\chi(\mathbf{m})$
        & Eq.~\eqref{eq:gp-o}
        & $\mathrm{N}(0, 1)$
        \\
    $\sigma^{\Kgp}$
        & Root variance of $\Kgp(\mathbf{m})$
        & Eq.~\eqref{eq:gp-K}
        & $\mathrm{HN}(3)$
        \\
    $\mu^{\Kgp}$
        & Mean of $\Kgp(\mathbf{m})$
        & Eq.~\eqref{eq:gp-K}
        & $\mathrm{N}(0, 4)$
        \\
    \hline
    \hline
    \end{tabular}
    \label{tab:priors}
\end{table*}

\begin{figure*}
    \centering
    \includegraphics[width=\textwidth]{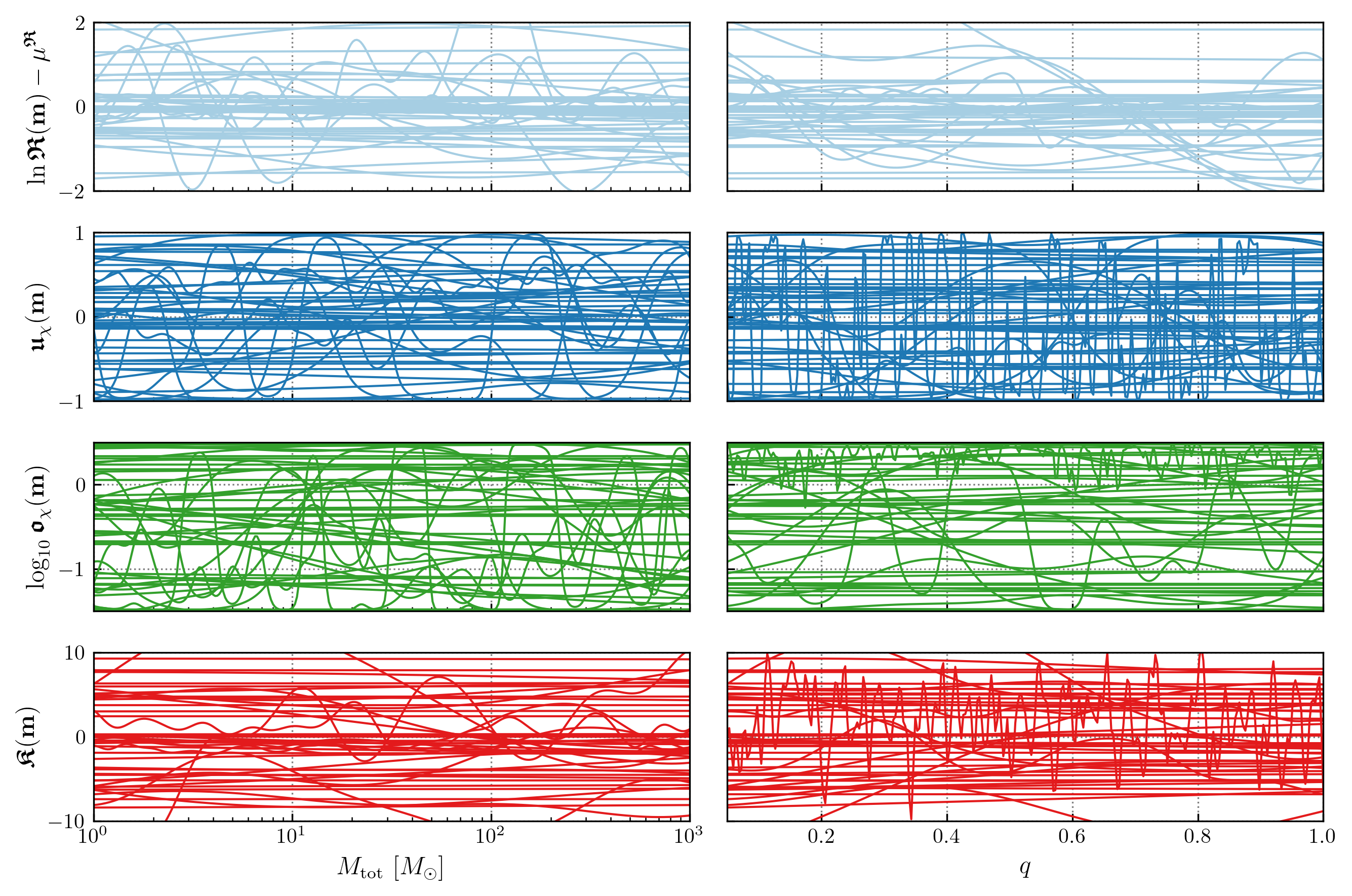}
    \caption{
    An ensemble of $50$ draws from our prior on $\ln\Rgp(\mathbf{m})$, $\ugp(\mathbf{m})$, $\log_{10}\ogp(\mathbf{m})$, and $\Kgp(\mathbf{m})$.
    Each draw is plotted along an arbitrary cross-section of constant mass ratio (left) and a cross-section of constant total mass (right).
    Note that we plot $\ln\Rgp(\mathbf{m}) - \mu^{\Rgp}$, having subtracted the GP mean to enable better inspection of the morphology of $\ln\Rgp(\mathbf{m})$ itself; the figure would otherwise be dominated by large random offsets due to non-zero $\mu^{\Rgp}$.
    }
    \label{fig:priors}
\end{figure*}

Flexible models like Gaussian processes can exhibit a runaway pathology in which the hierarchical likelihood can grow arbitrarily high as the merger rate density approaches a discrete set of delta functions~\citep{Callister2024, Adamcewicz2022}.
As the population model asymptotes towards delta functions, the convergence of the Monte Carlo averages in Eqs.~\eqref{eq:hierarchical-likelihood-2} and \eqref{eq:nexp-mc} fails.
The results of these averages will be entirely dominated by whichever single sample happens to lie closest to the delta function(s), and will therefore be poor estimates of the original integrals they were intended to approximate.
Inference becomes unstable to this failure mode in cases when the GP lengthscales, $\ell_{\ln M}$ and $\ell_q$, grow very small while the permitted variance in the merger rate, $\sigma^{\Rgp}$, becomes large.
To prevent this, we place an additional regularizing term on our hierarchical inference likelihood, penalizing proposed populations for which the \textit{ratios} $\sigma^{\Rgp}/\ell_{\ln M}$ and $\sigma^{\Rgp}/\ell_{q}$ are large:
    \begin{equation}
    p_\mathrm{penalty}(\sigma^{\Rgp}/\ell_{\ln M}, \sigma^{\Rgp}/\ell_q) \propto 
        \exp\left[-\frac{(\sigma^{\Rgp}/\ell_{\ln M})^2}{2\Sigma_{\ln M}^2}\right]
        \times \exp\left[-\frac{(\sigma^{\Rgp}/\ell_q)^2}{2\Sigma_{q}^2}\right].
    \label{eq:ratio-penalty}
    \end{equation}
Here, $\Sigma_{\ln M}$ and $\Sigma_q$ control the severity of the penalty, which can be considered as an additional prior placed jointly on these GP hyperparameters.
As in~\citet{Callister2024}, we derive $\Sigma_{\ln M}$ and $\Sigma_q$ by instead choosing the degree to which we allow the merger rate $\Rgp(\mathbf{m})$ to fluctuate between adjacent events.
We assert that, among the 267 signals analyzed, the merger rate should rise or fall by no more than a factor of $1.3$ between adjacent events in parameter space.
This factor is chosen to yield Monte Carlo averages with healthy effective sample sizes, following~\citet{Farr2019}, and yields $\Sigma_{\ln M} = \SigmaRatioLogM$ and $\Sigma_q = \SigmaRatioQ$.

\begin{figure*}
    \centering
    \includegraphics[width=0.495\textwidth]{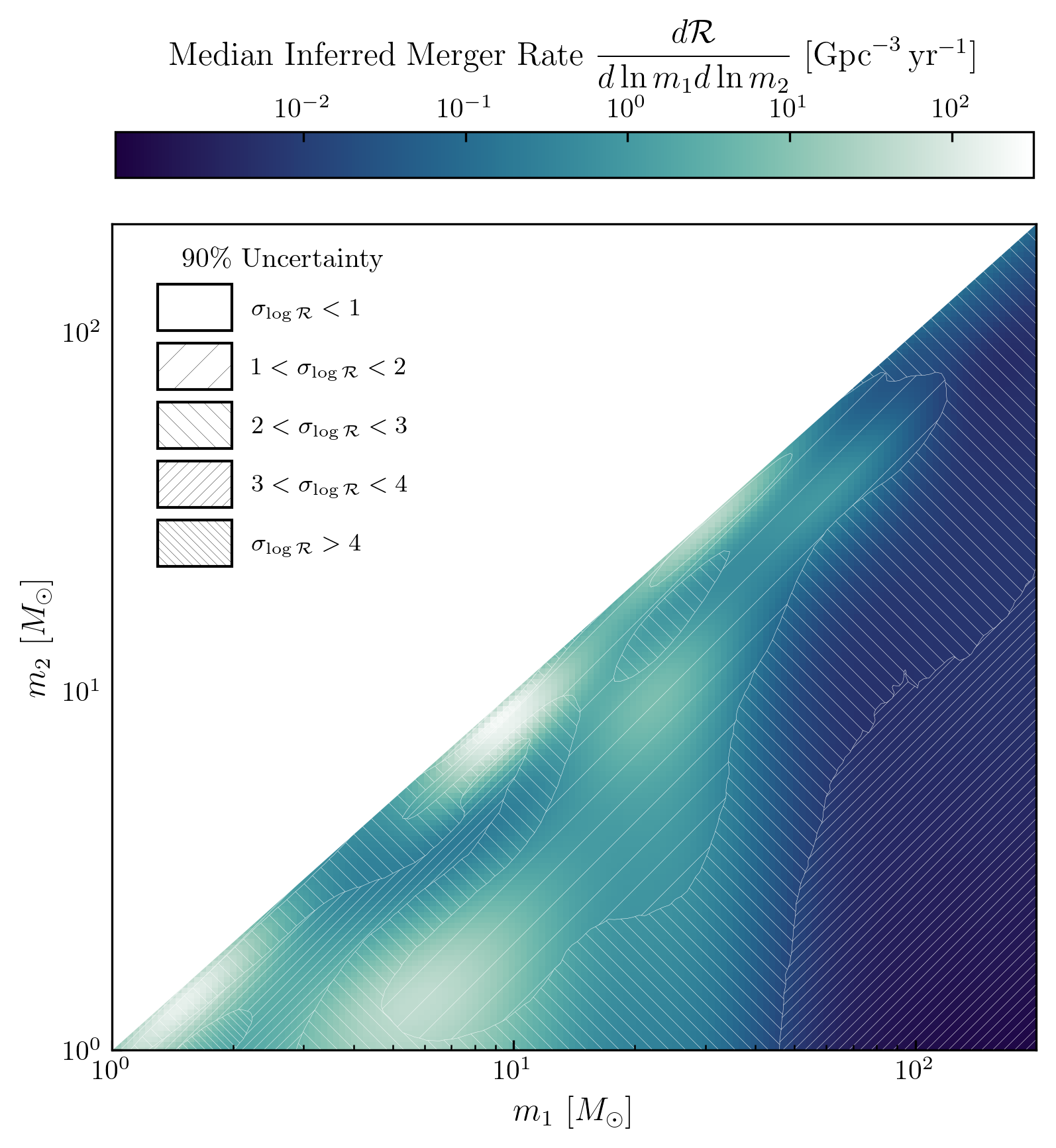}
    \includegraphics[width=0.495\textwidth]{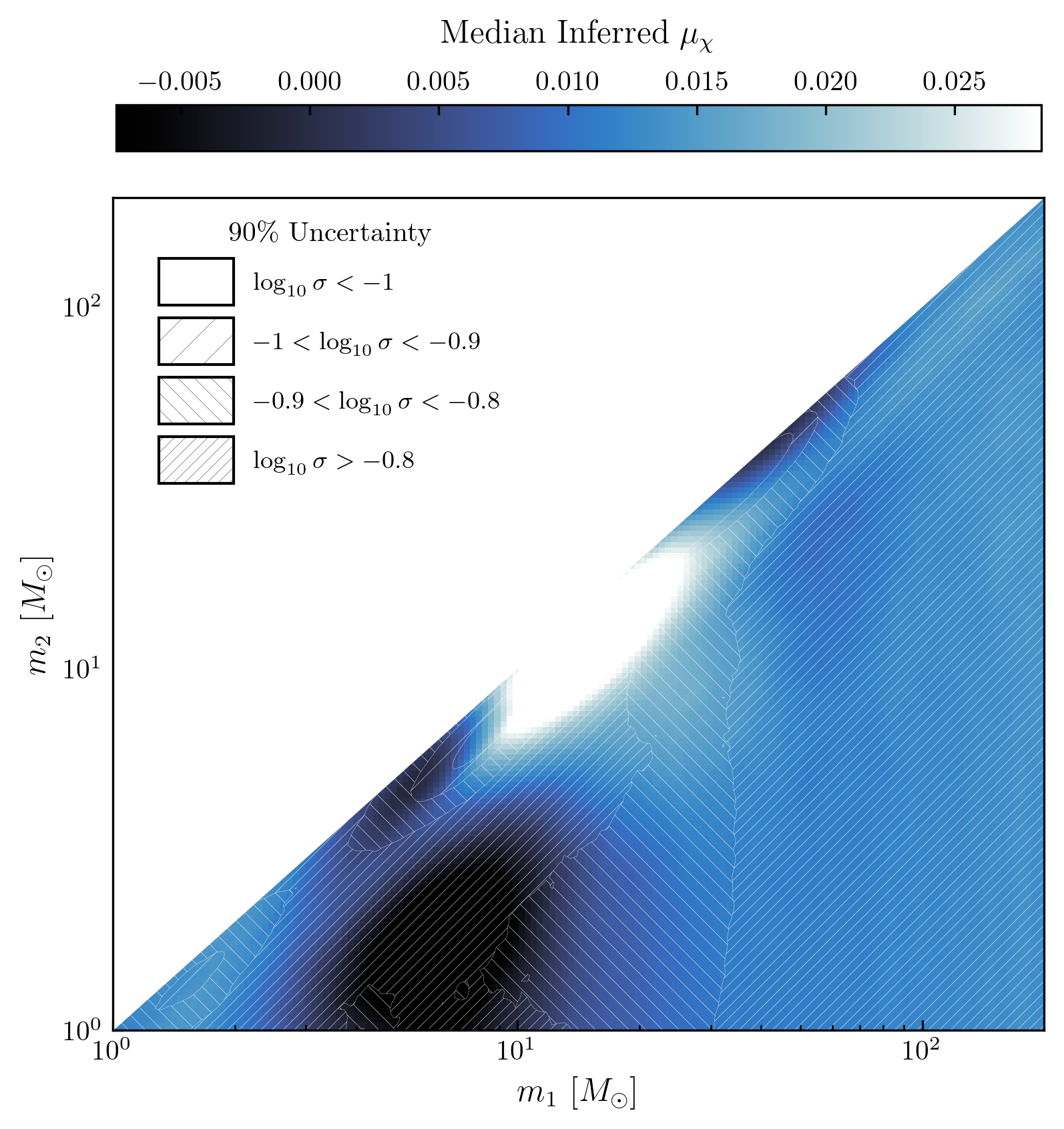} \\
    \includegraphics[width=0.495\textwidth]{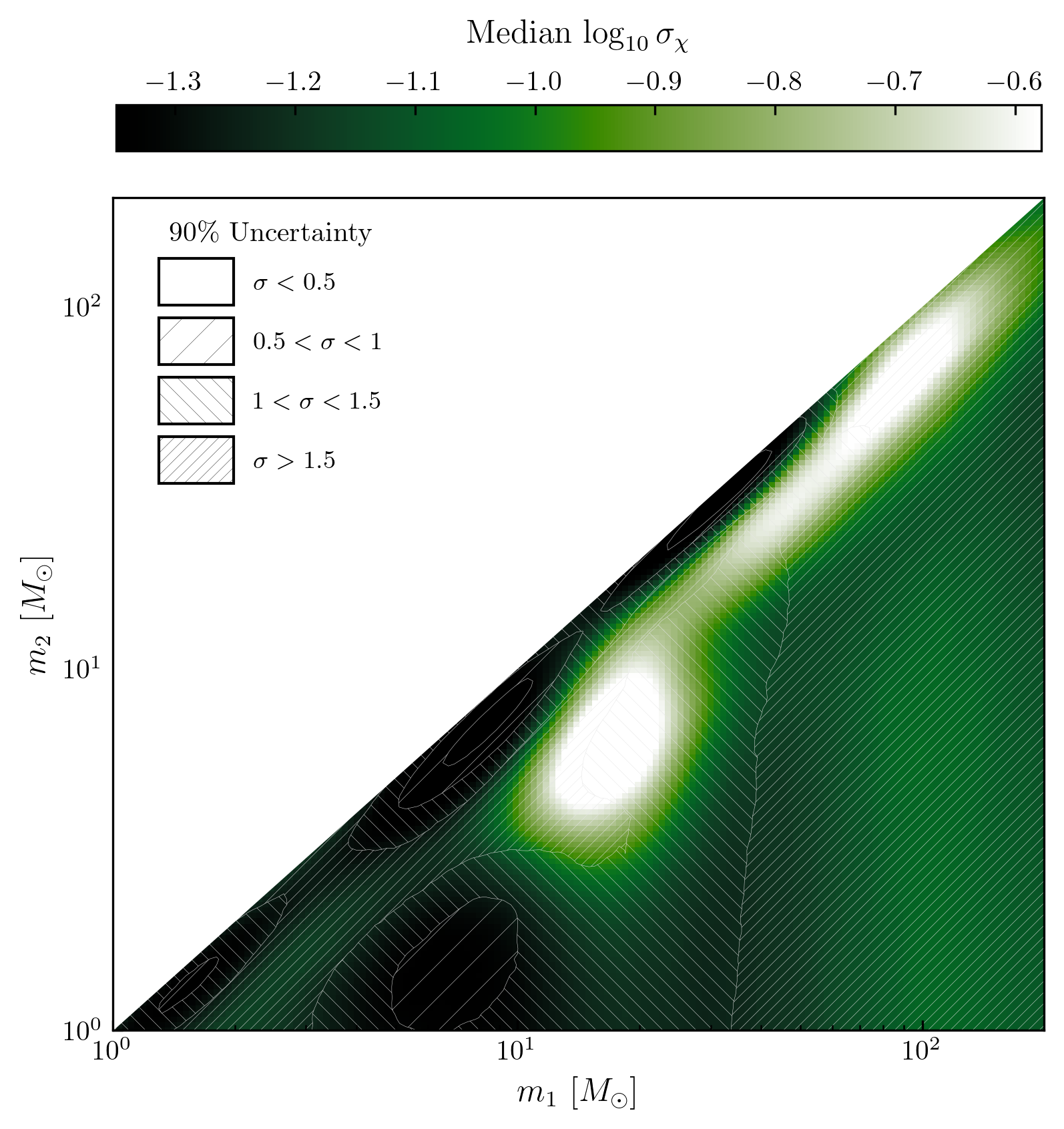}
    \includegraphics[width=0.495\textwidth]{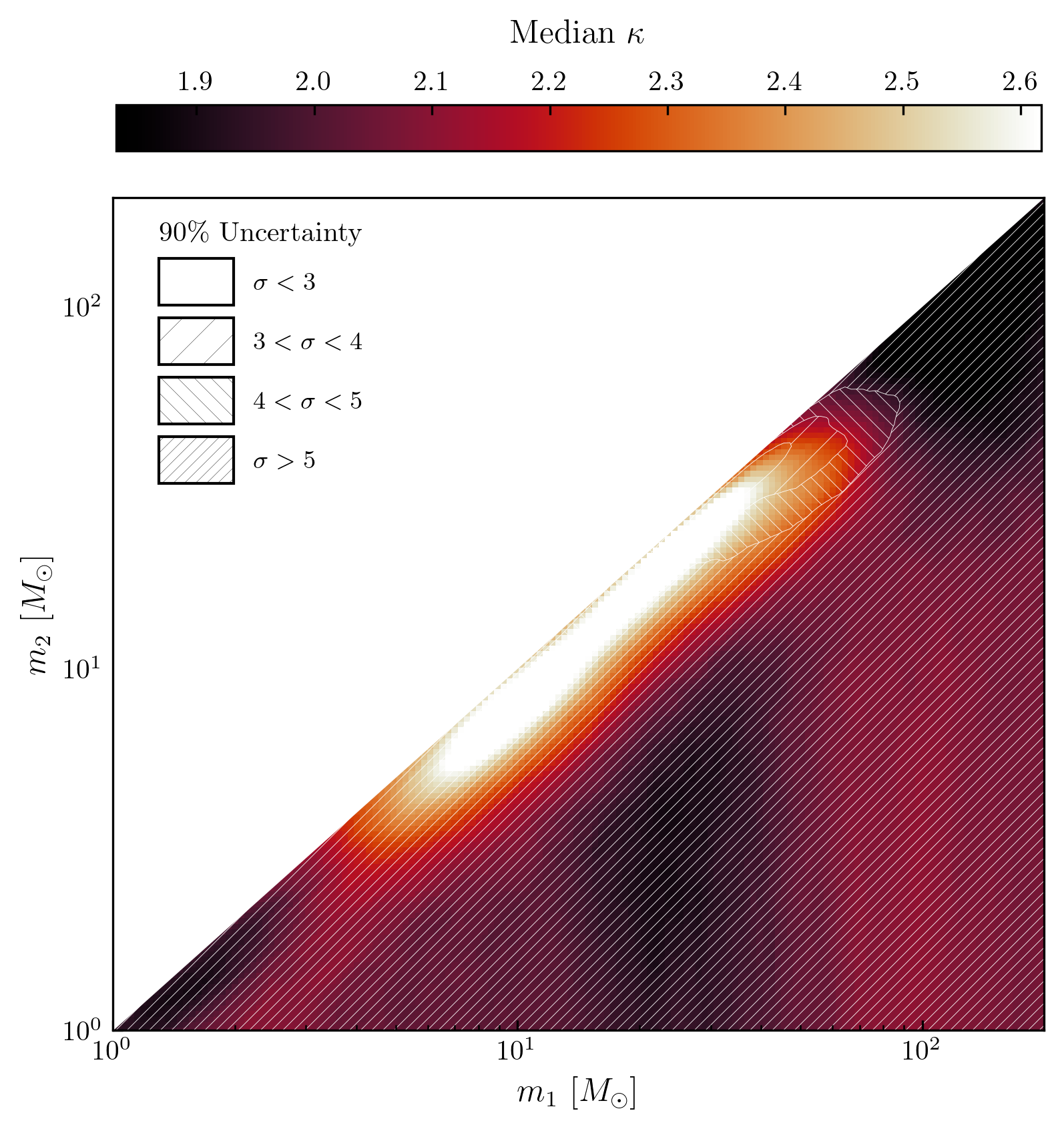}
    \caption{
    Analogs to Figs.~\ref{fig:mtot_q_2d}, \ref{fig:muChi_mtot_q_2d}, \ref{fig:logsigChi_mtot_q_2d}, and \ref{fig:kappa_mtot_q_2d}, but now showing the inferred binary merger rate (upper left), mean effective spin (upper right), standard deviation of effective spins (lower left), and redshift evolution index (lower right) as a function of binary component masses.
    In the upper left panel, the features we collectively call the ``twin sequence'' are situated tightly against the $m_1 \approx m_2$ diagonal.
    The second set of features shifted towards higher masses comprises what we refer to as the ``mixed sequence.''
    The same global structure described elsewhere in the main text is reflected in the other panels here, including small effective spins, a broadening of spins at unequal mass ratios, and consistent redshift evolution of the merger rate.
    }
    \label{fig:m1-m2-plane}
\end{figure*}

Within Eqs.~\eqref{eq:gp-u} and \eqref{eq:gp-o}, the RFF GPs governing the effective spin means and standard deviations are rescaled to the target regions of interest: $-1 \leq \ugp_\chi(\mathbf{m}) \leq 1$ and $-1.5 \leq \log_{10}\ogp_\chi(\mathbf{m}) \leq 0.5$.
In the case of $\ugp_\chi(\mathbf{m})$, boundaries reflect the physical domain over which effective spin is defined.
In the case of $\log_{10}\ogp_\chi(\mathbf{m})$, the upper boundary is chosen to allow a Gaussian effective spin distribution to approach a uniform distribution, if so preferred by the data.
The lower bound is chosen to correspond to a small but finite value to prevent failures of Monte Carlo convergence, as discussed above;
permitting $\log_{10}\ogp_\chi(\mathbf{m}) < -1.5$ can yield pathologically low effective sample counts.
To enable the $\mathrm{expit(x)}$ transform to reach our target minimum and maximum values, we simply have to allow the underlying RFF GPs to reach values of $\bm\Psi(\mathbf{m})\sim\,\mathrm{a\,few}$, achieved with the priors on $\mu^{\ugp}$, $\sigma^{\ugp}$, $\mu^{\ogp}$, $\sigma^{\ogp}$ listed in Table~\ref{tab:priors}.

In the case of $\Kgp(\mathbf{m})$, the underlying RFF GP is identified directly with this hyperparameter.
The priors chosen on the corresponding GP mean and standard deviation allow $\Kgp(\mathbf{m})$ to fluctuate by at least an order of magnitude across the mass plane.

Figure~\ref{fig:priors} illustrates 50 draws each from our priors $\ln\Rgp(\mathbf{m})$, $\ugp(\mathbf{m})$, $\log_{10}\ogp(\mathbf{m})$, and $\Kgp(\mathbf{m})$.
In the left-hand column, we plot arbitrary cross-sections taken at constant $q$; in the right we plot cross-sections at constant $M_\mathrm{tot}$.
The RFF GPs are stationary processes, and so the locations at which these cross-sections are taken does not change the character of the results.
These prior draws have additionally been rejection sampled to account for the additional prior effect of Eq.~\eqref{eq:ratio-penalty}.
In the upper panel, we plot the difference $\ln\Rgp(\mathbf{m}) - \mu^{\Rgp}$ rather than $\ln\Rgp(\mathbf{m})$ directly.
Subtracting off the mean (which can vary from $\sim -10$ to $10$) allows us to better illustrate the allowed morphologies of this function.

\section{Other Representations of the Mass Plane}
\label{app:m1-m2}

\begin{figure*}
    \centering
    \includegraphics[width=0.93\textwidth]{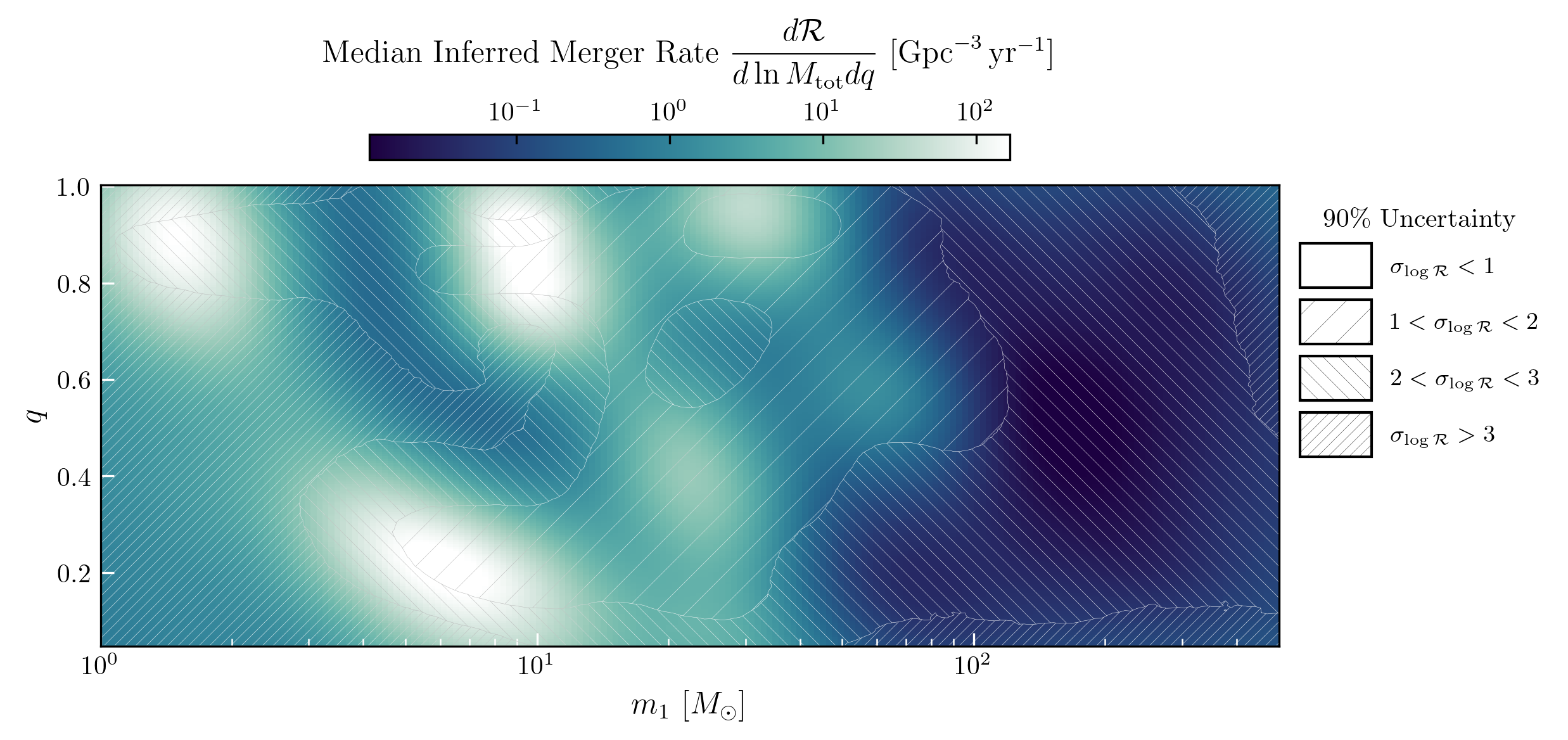}
    \caption{
    Analogous to Fig.~\ref{fig:mtot_q_2d}, but now showing the inferred binary merger rate in the primary mass vs. mass ratio plane.
    }
    \label{fig:m1-q-plane-rate}
\end{figure*}
\begin{figure*}
    \centering
    \includegraphics[width=0.93\textwidth]{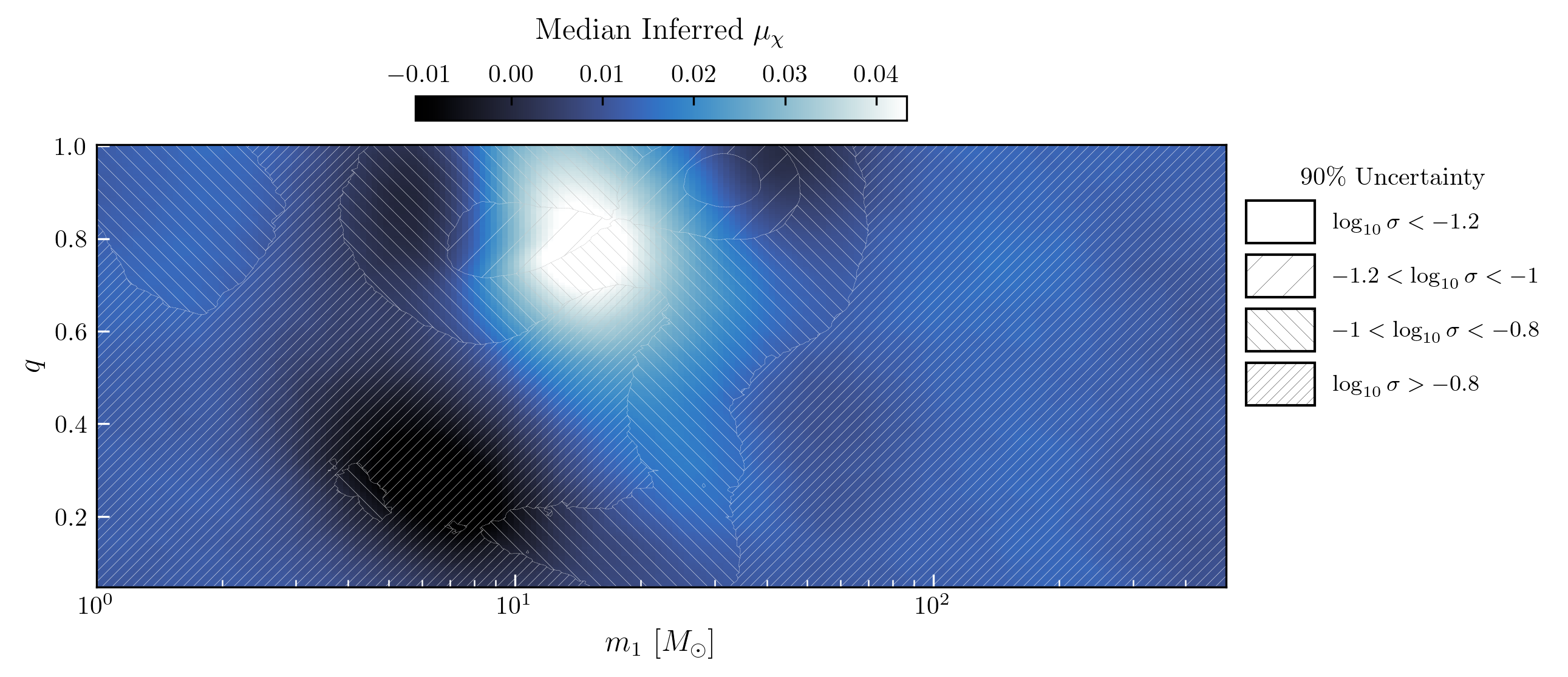}
    \caption{
    Analogous to Fig.~\ref{fig:muChi_mtot_q_2d}, but now showing mean effective spins in the primary mass vs. mass ratio plane.
    }
    \label{fig:m1-q-plane-muChi}
\end{figure*}
\begin{figure*}
    \centering
    \includegraphics[width=0.93\textwidth]{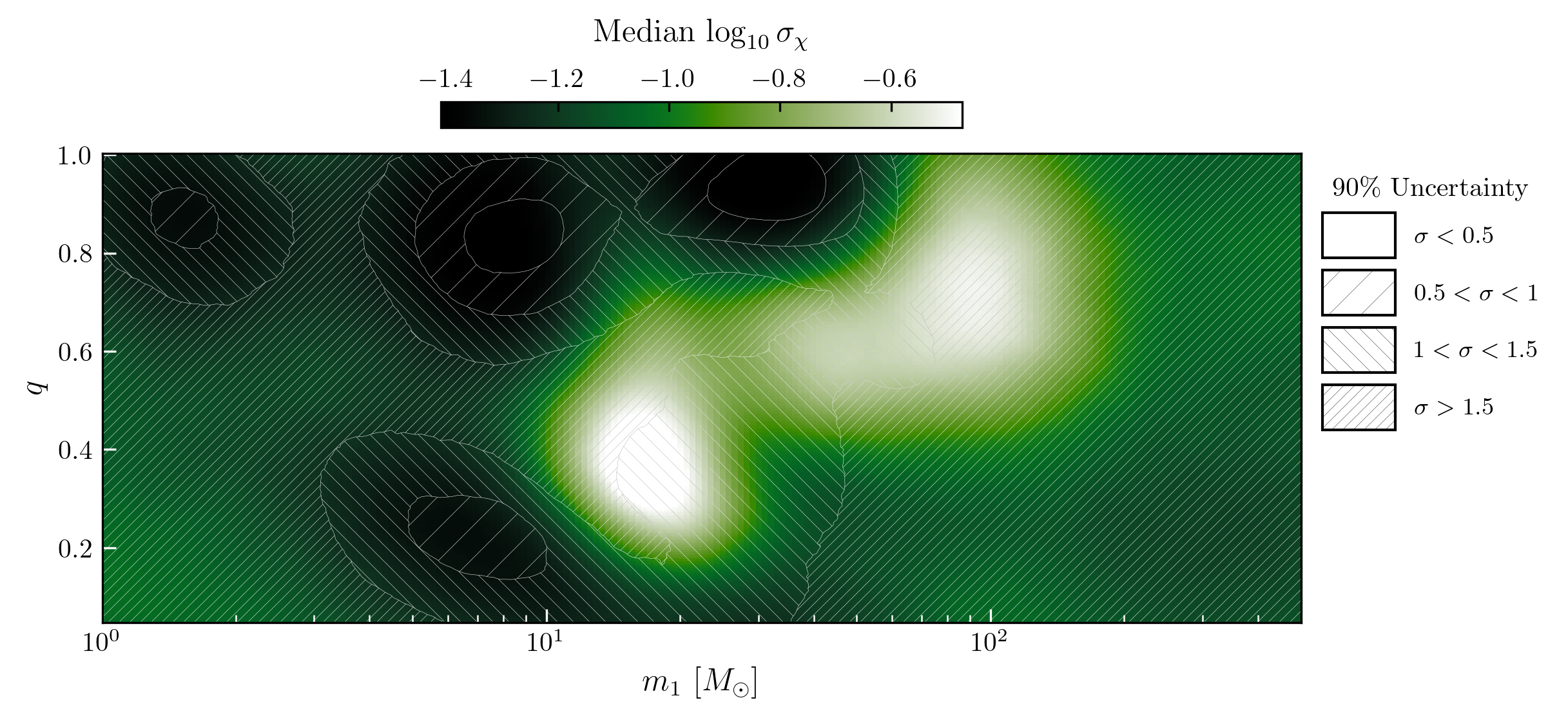}
    \caption{
    Analogous to Fig.~\ref{fig:logsigChi_mtot_q_2d}, but now showing the standard deviation of effective spins in the primary mass vs. mass ratio plane.
    }
    \label{fig:m1-q-plane-logsigChi}
\end{figure*}
\begin{figure*}
    \centering
    \includegraphics[width=0.93\textwidth]{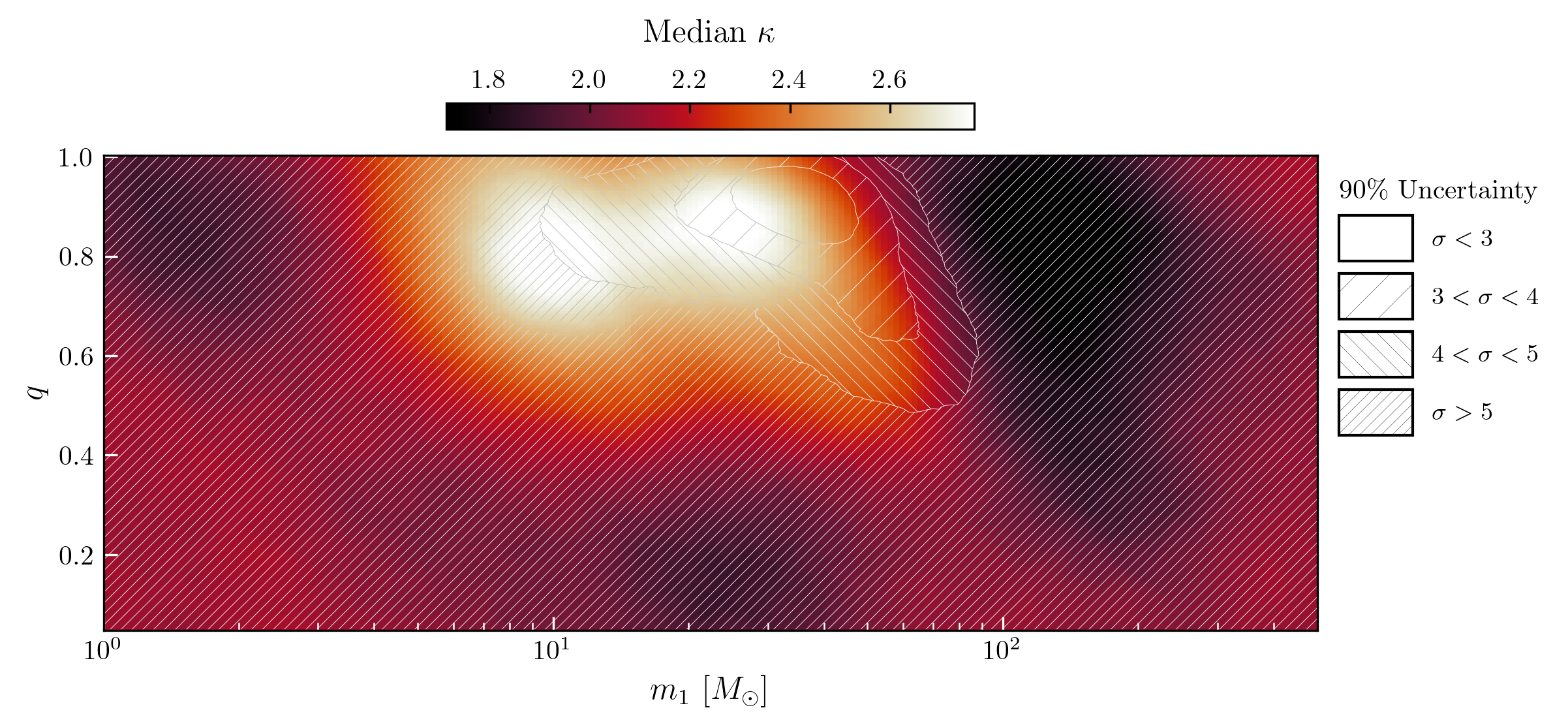}
    \caption{
    Analogous to Fig.~\ref{fig:kappa_mtot_q_2d}, but now showing the redshift evolution index in the primary mass vs. mass ratio plane.
    }
    \label{fig:m1-q-plane-kappa}
\end{figure*}

In the main text, we present constraints on the merger rate, spin properties, and redshift evolution of compact binaries as a function of binary total mass and mass ratio.
Here, we alternatively show these same results transformed into different mass coordinates.
Figure~\ref{fig:m1-m2-plane} shows the same results as in Figs.~\ref{fig:mtot_q_2d}, \ref{fig:muChi_mtot_q_2d}, \ref{fig:logsigChi_mtot_q_2d}, and \ref{fig:kappa_mtot_q_2d}, but transformed to the $m_1$-$m_2$ plane.
The same features discussed in the main text, including the twin and mixed sequences, are visible here, although are largely compressed towards the diagonal.
Due to this compression in the $m_1$-$m_2$ domain, we perform our inference in the $M_\mathrm{tot}$ and $q$ domain.

In Figs.~\ref{fig:m1-q-plane-rate}--\ref{fig:m1-q-plane-kappa}, we additionally show results in the $m_1$ and $q$ plane, which more clearly preserves the twin- and mixed-sequence structure while enabling more direct comparison to other results in the literature.

\section{Ellipse Details}
\label{app:blob-definitions}

In Sect.~\ref{sec:blobs}, we focus on the individual overdensities that comprise the twin and mixed sequences, exploring the population properties and event membership of these distinct regions in the compact binary mass plane.
For illustrative purposes, and as a means of calculating membership probabilities of observed gravitational-wave events, we adopt elliptical boundaries for each of these overdensities in $\log_{10} M_\mathrm{tot}$--$q$ space:
    \begin{equation}
    1 = \frac{1}{1-\rho^2}\left[
        \frac{(\log_{10} (M_\mathrm{tot}/M_\odot) - \mu_{\log M})^2}{\sigma_{\log M}^2}
            - \frac{2 \rho (\log_{10} (M_\mathrm{tot}/M_\odot) - \mu_{\log M})(q-\mu_q)}{\sigma_{\log M} \sigma_q}
            + \frac{(q - \mu_{q})^2}{\sigma_{q}^2}
        \right],
    \end{equation}
where $\mu_{\log M}$ and $\mu_q$ give the ellipses' centers, $\sigma_{\log M}$ and $\sigma_q$ their marginal widths, and $\rho$ the degree of correlation between axes.
Table~\ref{tab:blob-definitions} lists the parameter values chosen in this work.

Given these definitions, we can compute the posterior probability that any given event is situated within a given ellipse.
For concreteness, consider ellipse M1.
The true parameters of the event are denoted $\lambda$ while parameters of our population model (e.g., the exact set of RFF GPs describing merger rates, spins, and redshifts) are denoted $\Lambda$.
The probability that our given event arises from within region M1 is
    \begin{equation}
    \begin{aligned}
    p(\lambda \in \mathrm{M}1 | d, \Lambda)
        &= \int_{\lambda \in \mathrm{M}1} p(\lambda|d, \Lambda) d\lambda \\
        &= \int_{\lambda \in \mathrm{M}1} \frac{p(d|\lambda) p(\lambda|\Lambda)}{p(d|\Lambda)} d\lambda \\
        &= \int_{\lambda \in \mathrm{M}1} p_\mathrm{pe}(\lambda|d) \frac{p(\lambda|\Lambda)}{p_\mathrm{pe}(\lambda)} \frac{p_\mathrm{pe}(d)}{p(d|\Lambda)} d\lambda \\
        &= \frac{p_\mathrm{pe}(d)}{p(d|\Lambda)} \left \langle w(\lambda) \mathbbm{1}_{\lambda \in \mathrm{M}1}\right \rangle_{\lambda \sim p_\mathrm{pe}(\lambda|d)},
    \end{aligned}
    \label{eq:blob-membership-probabilities}
    \end{equation}
where $w(\lambda) = p(\lambda|\Lambda)/p_\mathrm{pe}(\lambda)$.
Note that, by definition, the probability that the given event arises \textit{anywhere} is $p(\lambda\in\mathrm{Anywhere})=1$.
Using Eq.~\eqref{eq:blob-membership-probabilities} and considering an integration domain spanning the full parameter space,
    \begin{equation}
    \begin{aligned}
    1 &= p(\lambda\in\mathrm{Anywhere}) \\
        &= \frac{p_\mathrm{pe}(d)}{p(d|\Lambda)} \langle w(\lambda) \rangle_{\lambda \sim p_\mathrm{pe}(\lambda|d)},
    \end{aligned}
    \end{equation}
where the indicator function is always unity in this case.
Then this normalization condition implies that $p(d|\Lambda)/p_\mathrm{pe}(d) = \langle w(\lambda) \rangle_{\lambda \sim p_\mathrm{pe}(\lambda|d)}$, and we can substitute into Eq.~\eqref{eq:blob-membership-probabilities} to obtain
    \begin{equation}
    p(\lambda \in \mathrm{M}1 | d, \Lambda)
        = \frac{\left \langle w(\lambda) \mathbbm{1}_{\lambda \in \mathrm{M}1}\right \rangle_{\lambda \sim p_\mathrm{pe}(\lambda|d)}}{\langle w(\lambda') \rangle_{\lambda' \sim p_\mathrm{pe}(\lambda'|d)}}.
    \label{eq:blob-membership-probabilities-final}
    \end{equation}

Note that the population $\Lambda$ itself is uncertain.
We must therefore also marginalize over our posterior on $\Lambda$, averaging Eq.~\eqref{eq:blob-membership-probabilities-final} across many posterior draws of possible $\Lambda$ values to obtain the marginal membership probabilities quoted in the main text.

\begin{table*}[]
    \setlength{\tabcolsep}{4pt}
    \renewcommand{\arraystretch}{1}
    \centering
    \caption{
    Definitions of the elliptical boundaries shown in Figs.~\ref{fig:blob_names} and \ref{fig:blob_outliers}.
    Means, widths, and correlations are fit numerically to local maxima in the median inferred merger rate and the covariance of $\ln M_\mathrm{tot}$ and $q$ about each maximum.
    }
    \begin{tabular}{r | c c c c c}
    \hline \hline
    Name
        & Center $M_\mathrm{tot}$ $[M_\odot]$
        & Width $\log_{10}(M_\mathrm{tot}/M_\odot)$
        & Mean $q$
        & Width $q$
        & Correlation Coefficient\\
    \hline
    T1
        & $\ClusterTOneMeanM$
        & $\ClusterTOneWidthLogM$
        & $\ClusterTOneMeanQ$
        & $\ClusterTOneWidthQ$
        & $\ClusterTOneCorrelation$ \\
    T2
        & $\ClusterTTwoMeanM$
        & $\ClusterTTwoWidthLogM$
        & $\ClusterTTwoMeanQ$
        & $\ClusterTTwoWidthQ$
        & $\ClusterTTwoCorrelation$ \\
    T3
        & $\ClusterTThreeMeanM$
        & $\ClusterTThreeWidthLogM$
        & $\ClusterTThreeMeanQ$
        & $\ClusterTThreeWidthQ$
        & $\ClusterTThreeCorrelation$ \\
    M1
        & $\ClusterMOneMeanM$
        & $\ClusterMOneWidthLogM$
        & $\ClusterMOneMeanQ$
        & $\ClusterMOneWidthQ$
        & $\ClusterMOneCorrelation$ \\
    M2
        & $\ClusterMTwoMeanM$
        & $\ClusterMTwoWidthLogM$
        & $\ClusterMTwoMeanQ$
        & $\ClusterMTwoWidthQ$
        & $\ClusterMTwoCorrelation$ \\
    M3
        & $\ClusterMThreeMeanM$
        & $\ClusterMThreeWidthLogM$
        & $\ClusterMThreeMeanQ$
        & $\ClusterMThreeWidthQ$
        & $\ClusterMThreeCorrelation$ \\
    \hline
    \hline
    \end{tabular}
    \label{tab:blob-definitions}
\end{table*}

\bibliography{sample701}{}
\bibliographystyle{aasjournalv7}



\end{document}